\documentclass[twocolumn]{aastex702}
\graphicspath{{figures/}}

\usepackage{amsmath}

\begin{document}


\title{A Comprehensive Early-Time Study of the Nearby Tidal Disruption Event 2025aarm}

\author[orcid=0009-0006-3400-9347]{Joshua Candanoza}
\affiliation{Department of Astronomy and Astrophysics, University of California, Santa Cruz, CA 95064, USA}
\email[show]{jcandano@ucsc.edu}

\author[orcid=0000-0002-1092-6806]{Kishore C. Patra}
\affiliation{Department of Astronomy and Astrophysics, University of California, Santa Cruz, CA 95064, USA}
\email{kcpatra@ucsc.edu}

\author[orcid=0000-0002-2445-5275]{Ryan J. Foley}
\affiliation{Department of Astronomy and Astrophysics, University of California, Santa Cruz, CA 95064, USA}
\email{foley@ucsc.edu}

\author[0000-0003-4703-7276]{Vivienne~F.~Baldassare}
\affiliation{Department of Physics \& Astronomy, Washington State University, Pullman, Washington 99164, USA}
\email{vivienne.baldassare@wsu.edu}

\author[0009-0006-5214-0736]{C. Tanner Murphey}
\affiliation{Department of Astronomy, University of Illinois at Urbana-Champaign, 1002 W. Green St., IL 61801, USA}
\affiliation{Center for Astrophysical Surveys, National Center for Supercomputing Applications, Urbana, IL, 61801, USA}
\email{murphey2@illinois.edu}

\author[0009-0000-7982-0869]{Allison~E.~Acosta}
\affiliation{Department of Physics \& Astronomy, Washington State University, Pullman, Washington 99164, USA}
\email{allison.acosta@wsu.edu}

\author[orcid=0000-0002-1481-4676]{Samaporn Tinyanont} 
\affiliation{National Astronomical Research Institute of Thailand, 260 Moo 4, Donkaew, Maerim, Chiang Mai, 50180, Thailand}
\email{samaporn@narit.or.th}

\author[0000-0002-5680-4660]{Kyle~W.~Davis}
\affiliation{Department of Astronomy and Astrophysics, University of California, Santa Cruz, CA 95064, USA}
\email{kywdavis@ucsc.edu}

\author[0000-0001-8738-6011]{Saurabh~W.~Jha}
\affiliation{Department of Physics and Astronomy, Rutgers, the State University of New Jersey, Piscataway, NJ 08854, USA}
\email{saurabh@physics.rutgers.edu}

\author[0009-0000-3122-8321]{Jenna~Karcheski}
\affiliation{Department of Astronomy and Astrophysics, University of California, Santa Cruz, CA 95064, USA}
\email{jkarches@ucsc.edu}

\author[0009-0005-1871-7856]{Ravjit~Kaur}
\affiliation{Department of Astronomy and Astrophysics, University of California, Santa Cruz, CA 95064, USA}
\email{ravkaur@ucsc.edu}

\author[0000-0002-2249-0595]{Natalie~LeBaron}
\affiliation{Department of Astronomy and Astrophysics, University of California, Berkeley, CA 94720, USA}
\affiliation{Berkeley Center for Multi-messenger Research on Astrophysical Transients and Outreach (Multi-RAPTOR), University of California, Berkeley, CA 94720-3411, USA}
\email{nlebaron@berkeley.edu}

\author[0000-0001-8023-4912]{Huei~Sears}
\affiliation{Department of Physics and Astronomy, Rutgers, the State University of New Jersey, Piscataway, NJ 08854, USA}
\email{huei.sears@rutgers.edu}

\author[orcid=0009-0002-6667-3294]{Camila~Angulo-Valdez}
\affiliation{Universidad Nacional Aut\'onoma de M\'exico, Instituto de Astronom\'ia, A.P. 70-264, 04510, Ciudad de M\'exico, M\'exico}
\email{camiangulo@astro.unam.mx}

\author[0000-0002-4449-9152]{Katie~Auchettl}
\affiliation{School of Physics, The University of Melbourne, VIC 3010, Australia}
\email{katie.auchettl@unimelb.edu.au}

\author[orcid=0000-0002-4235-7337]{K.~Decker~French}
\affiliation{Department of Astronomy, University of Illinois at Urbana-Champaign, 1002 W. Green St., IL 61801, USA}
\email{deckerkf@illinois.edu}

\author[0000-0002-7272-5129]{Chien-Cheng~Lin}
\affiliation{Institute for Astronomy, University of Hawaii, 2680 Woodlawn Drive, Honolulu, HI 96822, USA}
\email{cclin33@hawaii.edu}

\author[0000-0002-9438-3617]{Thomas Bernard Lowe}
\affiliation{Institute for Astronomy, University of Hawaii, 2680 Woodlawn Drive, Honolulu, HI 96822, USA}
\email{tlowe@hawaii.edu}

\author[0000-0001-5486-2747]{Thomas de Boer}
\affiliation{Institute for Astronomy, University of Hawaii, 2680 Woodlawn Drive, Honolulu, HI 96822, USA}
\email{tdeboer@hawaii.edu}

\author[]{Trinity~S.~Parascandola}
\affiliation{Institute for Astronomy, University of Hawaii, 2680 Woodlawn Drive, Honolulu, HI 96822, USA}
\email{tparasca@hawaii.edu}

\author[orcid=0000-0003-2558-3102]{Enrico~Ramirez-Ruiz}
\affiliation{Department of Astronomy and Astrophysics, University of California, Santa Cruz, CA 95064, USA}
\email{enrico@ucolick.org}

\author[0000-0002-4410-5387]{Armin~Rest}
\affiliation{Department of Physics and Astronomy, The Johns Hopkins University, Baltimore, MD 21218, USA}
\affiliation{Space Telescope Science Institute, Baltimore, MD 21218, USA}
\email{arest@stsci.edu}

\author[orcid=0009-0005-1158-1896]{Margaret~Shepherd}
\affiliation{Department of Astronomy, University of Illinois at Urbana-Champaign, 1002 W. Green St., IL 61801, USA}
\affiliation{Center for Astrophysical Surveys, National Center for Supercomputing Applications, Urbana, IL, 61801, USA}
\email{ms169@illinois.edu}

\author[orcid=0000-0003-1535-4277]{Margaret~E.~Verrico}
\affiliation{Department of Astronomy, University of Illinois at Urbana-Champaign, 1002 W. Green St., IL 61801, USA}
\affiliation{Center for Astrophysical Surveys, National Center for Supercomputing Applications, Urbana, IL, 61801, USA}
\email{verrico2@illinois.edu}

\author[orcid=0000-0002-1341-0952]{Richard~J.~Wainscoat}
\affiliation{Institute for Astronomy, University of Hawaii, 2680 Woodlawn Drive, Honolulu, HI 96822, USA}
\email{rjw@ifa.hawaii.edu}

\author[orcid=0000-0003-3986-9427]{Erik~J.~Wasleske}
\affiliation{Department of Astronomy, University of Illinois at Urbana-Champaign, 1002 W. Green St., IL 61801, USA}
\email{wasleske@illinois.edu}

\begin{abstract} 

We present multi-wavelength observations from ultraviolet (UV) to near-infrared (NIR) of the nearby tidal disruption event (TDE) 2025aarm at 59\,Mpc.  We perform a comprehensive analysis to test whether its UV/optical emission is reprocessed by an optically thick outflow or powered by shocks.
Broad H and He emission in the optical and NIR spectra confirms a TDE-H+He classification, and astrometry from Dark Energy Camera images places it within 33\,pc of the nucleus of its early-type host galaxy. 
The black-hole mass inferred from light-curve modeling, $\log(M_{\rm BH}/M_\odot)=6.72^{+0.12}_{-0.14}$, agrees with that from the bulge stellar velocity dispersion, $\log(M_{\rm BH}/M_\odot)=7.05\pm0.29$. Compared to other TDEs, it has a low peak luminosity, small blackbody radius, and relatively slow rise time. 
In our first spectrum at $-28$\,d, the H$\alpha$ profile has a blueshifted peak and an extended red wing, as expected from an optically thick outflow. During the light-curve bumps, our blackbody temperatures rise by less than ${\sim}1000$\,K, in contrast to the 5,000--10,000\,K increases previously attributed to stream collisions.  After $+70$\,d, the full width at half-maximum (FWHM) of H$\alpha$ narrows from ${\sim}17{,}000$ to ${\sim}10{,}000$\,km\,s$^{-1}$. Near peak optical brightness, the NIR emission is consistent with being an extension of the UV/optical blackbody, while at $+96$\,d we detect excess emission consistent with a ${\sim}560$\,K blackbody, possibly from a dust echo. Although the blackbody properties and line widths alone are consistent with both reprocessed and shock-powered emission, these results indicate an optically thick outflow that is present before optical peak and becomes less optically thick afterward, as expected for a reprocessing layer.
\end{abstract}




\section{Introduction}
\label{sec:introduction}
 
A tidal disruption event (TDE) occurs when a star passes close enough to a supermassive black hole (SMBH) so that the tidal forces of the black hole overcome the star's self-gravity and tear it apart \citep{Hills_1975, Rees_1988}. This happens near the tidal radius, $R_{\rm T} \approx R_\star (M_{\rm BH}/M_\star)^{1/3}$, where $R_\star$ and $M_\star$ are the radius and mass of the star and $M_{\rm BH}$ is the mass of the black hole. Whether the star is fully or partially disrupted depends on how close it passes and on its internal structure \citep{Guillochon2013}. Around half of the stellar debris remains gravitationally bound to the black hole and falls back toward it, powering a luminous flare. For black holes more massive than ${\sim}10^{8}\,M_\odot$, the tidal radius of a Sun-like star lies inside the event horizon, so the star is swallowed without producing a flare \citep{Hills_1975}. The first optically selected TDEs were found in archival Sloan Digital Sky Survey (SDSS) data and by the Panoramic Survey Telescope and Rapid Response System (Pan-STARRS; \citealt{ps1}), and wide-field surveys such as the All-Sky Automated Survey for Supernovae (ASAS-SN; \citealt{Shappee_etal_2014, 2017PASP..129j4502K}) and the Zwicky Transient Facility (ZTF; \citealt{Bellm_etal_2019}) have since increased the number of known TDEs to more than 150 \citep{vanvelzen_2021_TDEclass, Hammerstein_2023_TDE, Yao_Yuhan_2023_TDEs}. These events provide a way to study otherwise quiescent SMBHs \citep{Gezari_2021_tderev}.  

Despite this growing sample, the origin of the optical/UV emission in TDEs remains an open question. The blackbody radii inferred from optical and UV photometry are typically ${\sim}10^{14}$--$10^{15}$\,cm, which is much larger than expected for a compact accretion disk around a ${\sim}10^{6}$--$10^{7}\,M_\odot$ black hole \citep{Arcavi_2014, Hung_2017_tdelw, vanvelzen_2021_TDEclass, Hammerstein_2023_TDE}. Two broad models have been proposed to explain this emission. In reprocessing models, an accretion disk forms rapidly, and its high-energy emission is absorbed and re-emitted at optical and UV wavelengths by an optically thick envelope or outflow \citep{Loeb_Ulmer_1997, Strubbe_etal_2009, Guillochon_etal_2014, Roth_2016_TDEs, metzger16_reprocessing, Dai_etal_2018}. In shock-powered models, the optical/UV emission is produced by shocks in the stellar debris before an accretion disk has fully formed, either where the debris streams collide near the apocenter of the most bound debris \citep{Piran_etal_2015, Shiokawa_etal_2015, Jiang_etal_2016_stream_Stream, steinberg_and_stone_2024} or at the nozzle shock, where the returning stream is compressed near pericenter \citep{Bonnerot_Lu_2022}. However, the two models are not mutually exclusive: stream collisions can also launch outflows that reprocess the emission from the accretion flow \citep{Lu_Wenbin_2020}, and the relative importance of shocks and accretion could change as the event evolves.

These scenarios make different predictions for the photosphere and spectra of TDEs. The evolution of the blackbody temperature, radius, and luminosity traces the size and energetics of the emitting region. In reprocessing models, the photosphere is set by the optically thick outflow and evolves as the outflow expands and becomes less optically thick \citep{metzger16_reprocessing}, whereas in shock-powered models it is set by where the shocks dissipate energy \citep{Piran_etal_2015, steinberg_and_stone_2024}. Optical spectra provide further information. Broad emission lines, with widths of ${\sim}10^4$\,km\,s$^{-1}$, can be produced by electron scattering in an optically thick outflow \citep{Roth2018}, and blueshifted line peaks and absorption features can also trace outflowing material \citep{Nicholl2020}. Bowen fluorescence lines require a source of extreme-UV or X-ray photons and have been linked to reprocessing and viewing-angle effects \citep{Leloudas_etal_2019, vanvelzen_2021_TDEclass, Charalampopoulos2022}, while double-peaked line profiles have been interpreted as emission from a newly formed accretion disk \citep{Short_etal_2020}. Based on their broad lines, optical TDEs are divided into spectral classes: TDE-H events show only broad Balmer lines, TDE-H+He events show broad Balmer lines together with He\,\textsc{ii} and often Bowen N\,\textsc{iii}, TDE-He events show only broad He\,\textsc{ii}, and TDE-featureless events show no broad lines \citep{vanvelzen_2021_TDEclass, Hammerstein_2023_TDE}. The shape of the UV--optical--IR spectral energy distribution (SED) can reveal deviations from a single blackbody. Reprocessing through a dense outflow can produce a continuum that is shallower than the Rayleigh-Jeans tail of a blackbody, resulting in excess emission at near-infrared wavelengths \citep{Roth_2016_TDEs, Lu_Wenbin_2020, 2026arXiv260416093P}, while dust heated by the flare produces mid-infrared emission at later times \citep{vanvelzen_2016_TDedust}. Determining the roles of these mechanisms requires well-sampled, multi-wavelength observations that cover the full evolution of an event, which are rarely available because most TDEs are discovered at large distances and close to optical peak.
 
Photometry also constrains the properties of the disruption. The rise and decline timescales of TDE light curves correlate with the black-hole mass \citep{vanvelzen_2021_TDEclass, Hammerstein_2023_TDE, Yao_Yuhan_2023_TDEs}, and models that assume the luminosity follows the debris fallback rate, such as the Modular Open-Source Fitter for Transients (\texttt{MOSFiT}; \citealt{Guillochon2018, Mockler2019}), can be used to infer model-dependent masses of the black hole and the disrupted star.

Most TDEs occur at or near the center of their host galaxies, where the SMBH resides, but TDEs can also reveal massive black holes away from the nucleus. Such wandering black holes can be brought in by galaxy mergers \citep{Tremmel_2018_wandMBH, Ricarte_2021_wandBHA} or ejected from the nucleus \citep{Volonteri_Perna_2005_ejectMBH, Komossa_BHrecoil_2012, 2016MNRAS.456..961B}, and are otherwise very hard to detect. Several X-ray-selected events have been found away from the nuclei of their hosts \citep{2013MNRAS.435.1904M, Lin_2018_J215, Lin_2020_J215, Jin_2025_EP24}. AT\,2024tvd was the first optically selected off-nuclear TDE, lying ${\sim}0.8$\,kpc from the nucleus of its host, yet its UV/optical emission and spectra resembled those of nuclear TDEs \citep{Yao_Yuhan_2025_24tvd, patra2025jwstkeckobservationsoffnuclear}. Since then, further off-nuclear TDEs have been reported, including TDE~2023mfm \citep{2026RNAAS..10..153L, 2026arXiv260935998S} and TDE~2025abcr \citep{2026arXiv260210180S, 2026arXiv260416093P}. With surveys such as the Vera C. Rubin Observatory Legacy Survey of Space and Time (LSST; \citealt{2019ApJ...873..111I, 2020_Bricman, 2026arXiv260204947K}) expected to discover many more TDEs, off-nuclear events can be expected to become more common in TDE samples. The position of a TDE relative to its host nucleus therefore needs to be measured to distinguish nuclear from off-nuclear events. A complementary test is to compare the black-hole mass from the TDE light curve with the mass inferred from the host-galaxy velocity dispersion using the $M$--$\sigma$ relation \citep{McConnell_2013_Msigma, Kormendy_2013_Msigma}.

TDE~2025aarm provides an opportunity to investigate these questions in detail. It was first detected by the Gravitational-wave Optical Transient Observer (GOTO; \citealt{steeghs2022, oneill2025}) on 2025 October 1 and classified as a TDE-H+He at $z = 0.01368$ on 2025 October 30 \citep{Faris2025}, making it one of the nearest TDEs discovered to date, second only to TDE~2023clx \citep{charalampopoulos2024_clx}. It occurred in the nucleus of a massive and quiescent galaxy \citep{Hammerstein2026, Aamer2026, Baldini2026}. Its proximity has motivated extensive multi-wavelength follow-up. Its X-ray emission is among the faintest detected early from an optically selected TDE, and its X-ray spectrum evolved from a hard to a soft state \citep{Baldini2026}. The first pre-peak UV spectrum of a TDE, obtained 20~days before optical peak, showed broad absorption lines and an FUV--IR continuum that deviates significantly from a blackbody \citep{Hammerstein2026}. Its light curve shows multiple low-amplitude rebrightening episodes, and its H$\alpha$ profile evolves, with evidence for a disk-like component \citep{Aamer2026}. Radio emission has also been detected \citep{Christy2025}, and the early radio and X-ray emission has been modeled as originating from an outflow associated with the unbound debris \citep{matsumoto_and_piran2026}. The origin of the optical/UV emission remains debated for this event as well: \citet{Simongini2026} favored early emission powered by circularization shocks, and \citet{Aamer2026} suggested that the rebrightenings are powered by episodes of enhanced stream collisions, whereas \citet{Hammerstein2026} favored reprocessing because a fast outflow is already present before optical peak. 

In this work we present new observations of TDE~2025aarm from the Dark Energy Camera (DECam) on the Blanco 4-m telescope, the Kast spectrograph on the Shane 3-m telescope at Lick Observatory, the Robert Stobie Spectrograph on the Southern African Large Telescope (SALT), and the Near-Infrared Echellette Spectrometer (NIRES) and the Keck Cosmic Web Imager (KCWI) on the Keck telescopes, spanning the UV to the near-infrared. Our main goal is to test whether the UV/optical emission of TDE~2025aarm is reprocessed by an optically thick outflow or powered by shocks. We use these data to follow the evolution of the photosphere and the outflow, to test the signatures previously proposed for stream collisions, and to place a tighter limit on the offset of the transient from the nucleus. We summarize the signatures relevant to this work, and what we find for TDE~2025aarm, in Table~\ref{tab:models}. This paper is organized as follows: in Section~\ref{sec:observations} we describe the observations and data reduction. Then in Section~\ref{sec:analysis} we present the data analysis and modeling of the TDE and its host galaxy. In Section~\ref{sec:discussion} we discuss implications of our results and in Section~\ref{sec:conclusion} we summarize our conclusions. 

Throughout this work, we adopt a flat $\Lambda$CDM cosmology with $H_0=70$\,km\,s$^{-1}$\,Mpc$^{-1}$ and $\Omega_m=0.3$, corresponding to a luminosity distance of $d_L=59.2$\,Mpc at $z=0.01368$ for the host galaxy \citep{Huchra_2012}. All phases are given in rest-frame days relative to the $g$-band peak at MJD $61008.4 \pm 0.4$, determined from a weighted quadratic fit to the ZTF and DECam $g$-band photometry. All magnitudes are in the AB system and UT dates are used throughout. We correct all photometry for Milky Way extinction using $E(B-V)=0.0681$ mag \citep{Schlafly2011} and for host-galaxy extinction using $A_V = 0.084 \pm 0.021$\,mag \citep{Aamer2026}, both with the \citet{Fitzpatrick_1999} extinction law and $R_V=3.1$.


\section{Observations and data reduction}
\label{sec:observations}

\subsection{Ultraviolet Photometry}
\label{sec:uv_obs}
\begin{figure*}
    \centering
    \includegraphics[width=\textwidth]{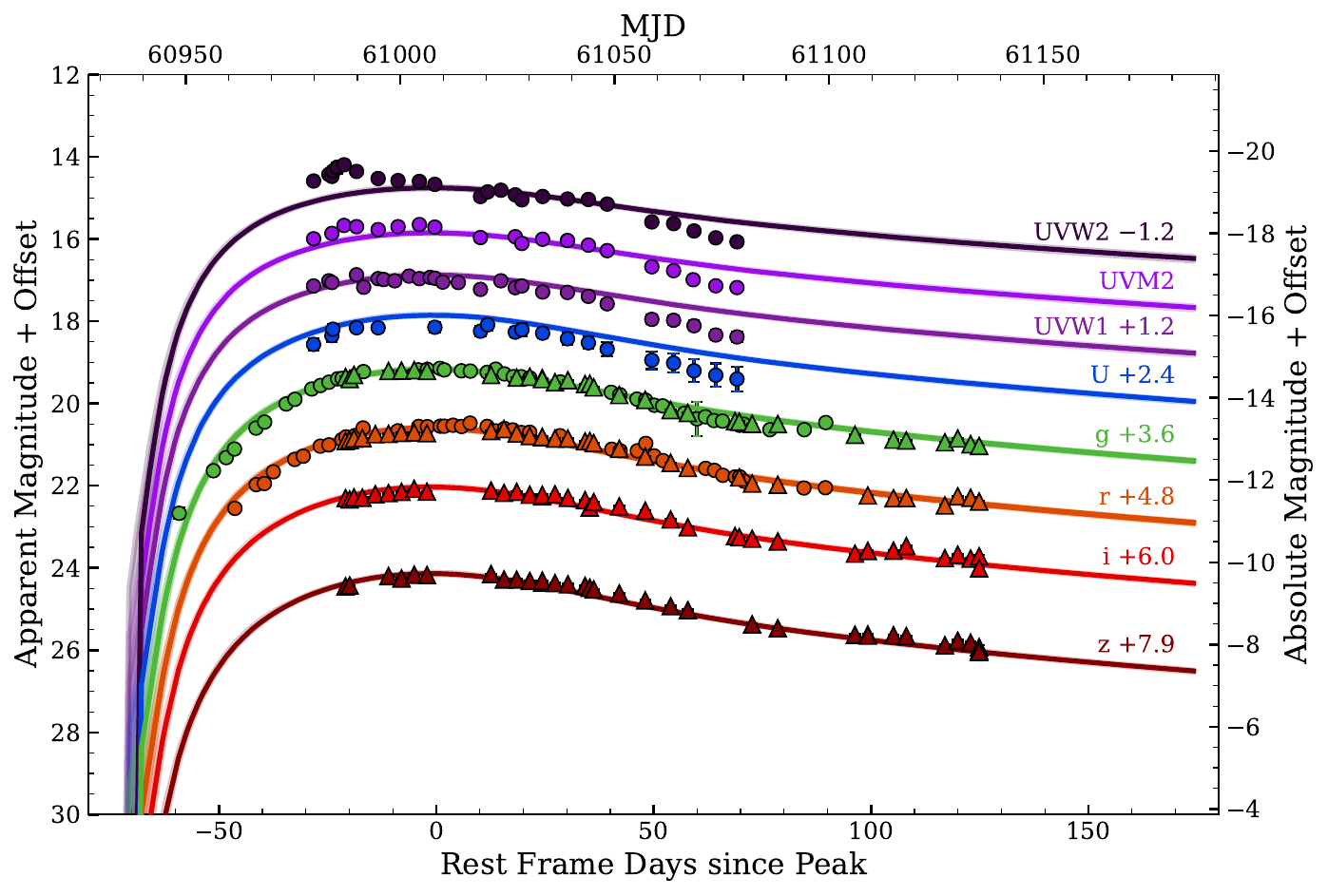}
    \caption{UV and optical light curve of TDE~2025aarm with the best-fit \texttt{MOSFiT} \texttt{tde} model. Circles show the \textit{Swift}/UVOT and ZTF photometry, and the larger triangles show the DECam photometry. Each band is offset in magnitude by the amount given in its label. Lines and shaded regions show the median model and its 16th--84th percentile range in each band. Magnitudes are in the AB system. The top axis gives the observed MJD, and the right axis gives the absolute magnitude using only the distance modulus. The model reproduces the optical light curve but not the UV bump near $-21$\,d, and it overpredicts the UV brightness after $\sim$40\,d.}
    \label{fig:lightcurve}
\end{figure*}

We obtained UV observations of TDE~2025aarm with the Ultraviolet/Optical Telescope (UVOT; \citealt{Roming_etal_2005}) on board the Neil Gehrels \textit{Swift} Observatory \citep{Gehrels_etal_2004} in the UVW2, UVM2, UVW1, and U bands (Figure~\ref{fig:lightcurve}). We reduced the publicly available TDE photometry with the standard \texttt{uvotsource} task, using a $5''$ source aperture and a larger nearby background region.

Because pre-flare \textit{Swift} UV photometry was not available in all four bands, we remove the host-galaxy light using a synthetic host SED. We fit the pre-flare photometry of the host with he Code Investigating GALaxy Emission (\texttt{CIGALE}; \citealp{Boquien2019}), using Pan-STARRS1 \citep{ps1}, Galaxy Evolution Explorer (GALEX; \citealt{martin2005,morrissey2007}) Far UV (FUV) and Near UV (NUV), and Wide-field Infrared Survey Explorer (WISE; \citealt{wrightetal2010}) W1--W4 photometry. The GALEX data were obtained from the Mikulski Archive for Space Telescopes (MAST) at the Space Telescope Science Institute, and the WISE photometry from the NASA/IPAC Infrared Science Archive (IRSA; \citealp{teplitz2018}). The best-fit SED gives the total host flux in each \textit{Swift} band, which we scale to the $5''$ UVOT source aperture using $5''$ aperture photometry of the pre-flare images and subtract from the observed \textit{Swift} photometry.

The \texttt{CIGALE} model includes a delayed star-formation history with an optional burst, \citet{bruzual_stellar_2003} stellar populations, nebular emission, a modified \citet{calzetti_dust_2000} attenuation law, \citet{draine_andromedas_2014} dust emission, and AGN torus (SKIRTOR; \citealt{stalevski_3d_2012,stalevski_dust_2016}) and X-ray \citep{yang_x-cigale_2020,yang_fitting_2022} components, so that a possible AGN contribution is allowed. We use the default parameter grids except for the following, which we expand: the e-folding time (0.5, 1, 3, 5, and 10\,Gyr) and age (1--5\,Gyr in steps of 1\,Gyr) of the main stellar population; the color excess of the nebular lines (0.05 and 0.1--0.6 in steps of 0.1); the SKIRTOR edge-on optical depth (3--9 in steps of 2), dust-density exponents $p$ and $q$ (0 and 0.5 each), inclination ($0^\circ$--$80^\circ$ in steps of $20^\circ$), and AGN fraction (0 and 0.1--0.9 in steps of 0.2); and the X-ray slope $\alpha_{\rm ox}$ ($-1.9$ to $-1.1$ in steps of 0.1).

\subsection{Optical}
\label{sec:optical_obs}

\subsubsection{Photometry}

We observed TDE~2025aarm 141 times over 34 nights in \textit{griz} with the DECam \citep{decam} between 2025 November 07 and 2026 April 04 as part of the Young Supernova Experiment (YSE; \citealt{yse2021}) DECam Survey (YSE DECam; propID 2024B-763968). Images were downloaded off of the NOIRLab Astro Data Archive onto the Illinois Campus Cluster and processed using the Photpipe difference imaging and forced photometry pipeline \citep{Rest05, Rest14}. Images were calibrated using the Pan-STARRS stellar reference catalog \citep{ps1, ps-db}, with the catalog magnitudes
transformed into the DECam natural system following \citet{supercal}. Reference images for the difference imaging were from the DECam Legacy Survey (DECaLS; \citealt{decals}) taken on 2019 January 02 (\textit{g}), 2017 November 12 (\textit{r}), and 2018 November 02 (\textit{z}). The reference image for the \textit{i}-band was taken by the DECam-eROSITA Survey (DeROSITAS; \citealt{zenteno25}) on 2020 February 11. 

Forced photometry of the difference images was performed on the mean of the DoPHOT detections (RA = 04:32:12.402, DEC = $-05$:22:39.59) \citep{Schechter_1993}. Quality cuts were then applied to the final photometry. Epochs where the difference image zeropoint \texttt{ZPTMAGAV} differed from the band median by more than 0.3~mag, where the difference image residuals exceeded the noise model (\texttt{X2NRM00} $> 5$), or where the image flux zeropoint rested on fewer than 10 calibration stars (\texttt{IZPTNSTA}$<10$), were all removed from the final photometry. The final tally of photometric data points is 32 \textit{g}-band, 34 \textit{r}, 37 \textit{i}, and 34 \textit{z}.

We used publicly available ZTF \citep{Bellm_etal_2019, Graham_2019, masci2019} $g$- and $r$-band photometry for the light curve (Figure~\ref{fig:lightcurve}) and in our \texttt{MOSFiT} (Section~\ref{sec:mosfit}) and blackbody (Section~\ref{sec:blackbody}) analyses.

\subsubsection{Kast and SALT Spectroscopy}

\begin{figure}[t!]
\centering
\includegraphics[width=\columnwidth]{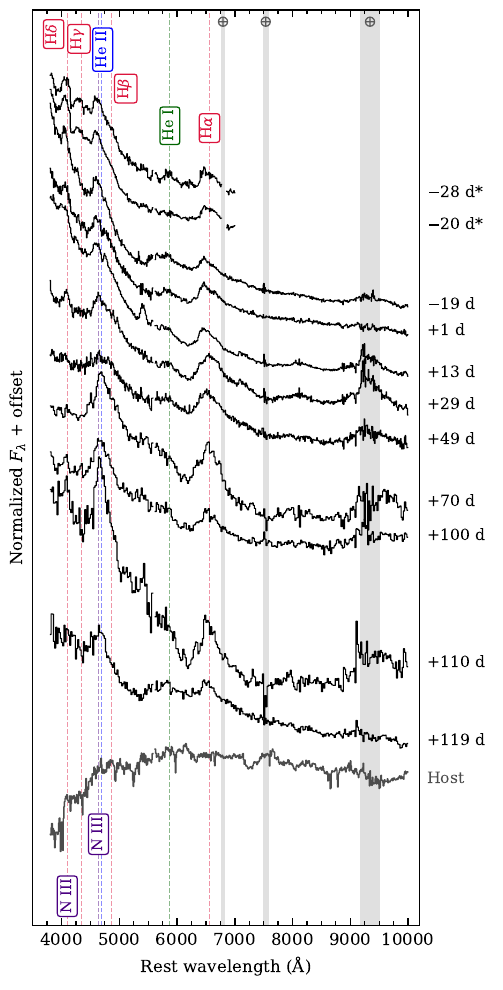}
\caption{Host-subtracted, rest-frame optical spectral sequence of TDE~2025aarm from Kast and SALT, with the host-galaxy template at the bottom (gray). SALT spectra are marked with an asterisk; all others are from Kast. Each spectrum is labeled with its rest-frame phase relative to optical maximum, divided by its median flux density at 6050--6200\,\AA, and shifted vertically for clarity. The host spectrum is stretched vertically by a factor of 3 for visibility. Spectra are inverse-variance binned to 10\,\AA\ (20\,\AA\ for the lower-S/N epochs). The region affected by the Kast dichroic (${\sim}$5575--5625\,\AA) is omitted, and gray bands marked with $\oplus$ show the telluric O$_2$ B, O$_2$ A, and H$_2$O absorption bands. Dashed lines mark the rest wavelengths of the labeled transitions. The SALT spectra cover only up to 7000\,\AA.}
\label{fig:spectral_evo}
\end{figure}

We observed TDE~2025aarm 9 times between 2025 November 10 and 2026 March 30 (rest-frame phases $-19$ to $+119$\,d) with the Kast Double Spectrograph \citep{MillerStone1994} mounted on the Shane 3-m telescope at the Lick Observatory (Figure~\ref{fig:spectral_evo}). We used a 2$\farcs$0-wide slit with a blue 452/3306 grism and a red 300/7500 grating. An observation log is provided in Table~\ref{tab:speclog} (Appendix~\ref{sec:tables_figs}). We used the \texttt{UCSC Spectral Reduction Pipeline} \citep{ucsc_spec_pipe}, which is a custom spectroscopic data reduction pipeline based on steps described by \citet{Foley_2003} and \citet{Silverman_2012}. The pipeline corrects the 2-D spectra with bias and dome-flat frames. Wavelength calibration was done using internal calibration-lamp spectra, and small linear shifts were applied to match the observed sky-lines with a master night-sky spectrum. The spectra were then flux calibrated and corrected for telluric absorption using standard stars observed at a similar airmass (difference $<0.5$) to the science observations. 

The SALT observed TDE~2025aarm on 2025 October 31 and November 9 (rest-frame phases $-28$ and $-20$\,d), using the Robert Stobie Spectrograph \citep[RSS;][]{2006SPIE.6269E..2AS}. The observations used a 1\farcs5-wide long slit and the PG0900 grating, tilted through four positions to cover the optical wavelength range without gaps. These data were reduced using a custom pipeline based on the \texttt{PySALT} package \citep{2010SPIE.7737E..25C}.


Host-galaxy contamination in both the Kast and SALT spectra was removed using a spectrum obtained on 2026 September 10 as a host-galaxy template. The template spectrum was obtained at rest-frame phase +281~days and extracted to include the full host-galaxy profile within the Kast and SALT slits, respectively. We estimate that residual TDE light contributes ${\sim}1\%$ of the extracted continuum. No TDE lines are discernible in the template spectrum. The host subtraction procedure is described in Appendix~\ref{sec:optical_host_subtraction}.

\subsubsection{KCWI Integral Field Spectroscopy}

We obtained optical integral-field unit (IFU) spectroscopy of the host galaxy of TDE~2025aarm with KCWI \citep{Morrissey_2018_KCWI} on 2026 October 15. The observations used the BM grating and medium image slicer with $2\times2$ detector binning, a central wavelength of $5100\,\text{\AA}$, and a total integration time of 1800~s. The nominal spectral resolving power was $R\simeq4000$ in the blue arm, corresponding to an instrumental Gaussian dispersion of $\sigma_{\rm inst}\simeq31.8~{\rm km\,s^{-1}}$. The constructed IFU cube has a spectral sampling of $0.5\,\text{\AA}$ pixel$^{-1}$ and spatial elements of approximately $0\farcs68\times0\farcs29$. The exposure was obtained at an airmass of 1.12 and an IFU position angle of $280^\circ$ to align the galaxy's apparent major axis with the long-axis of the IFU field of view.

\subsection{Near-Infrared Spectroscopy}
\label{sec:infrared}

\begin{figure*}[t!]
\centering
\includegraphics[width=\linewidth]{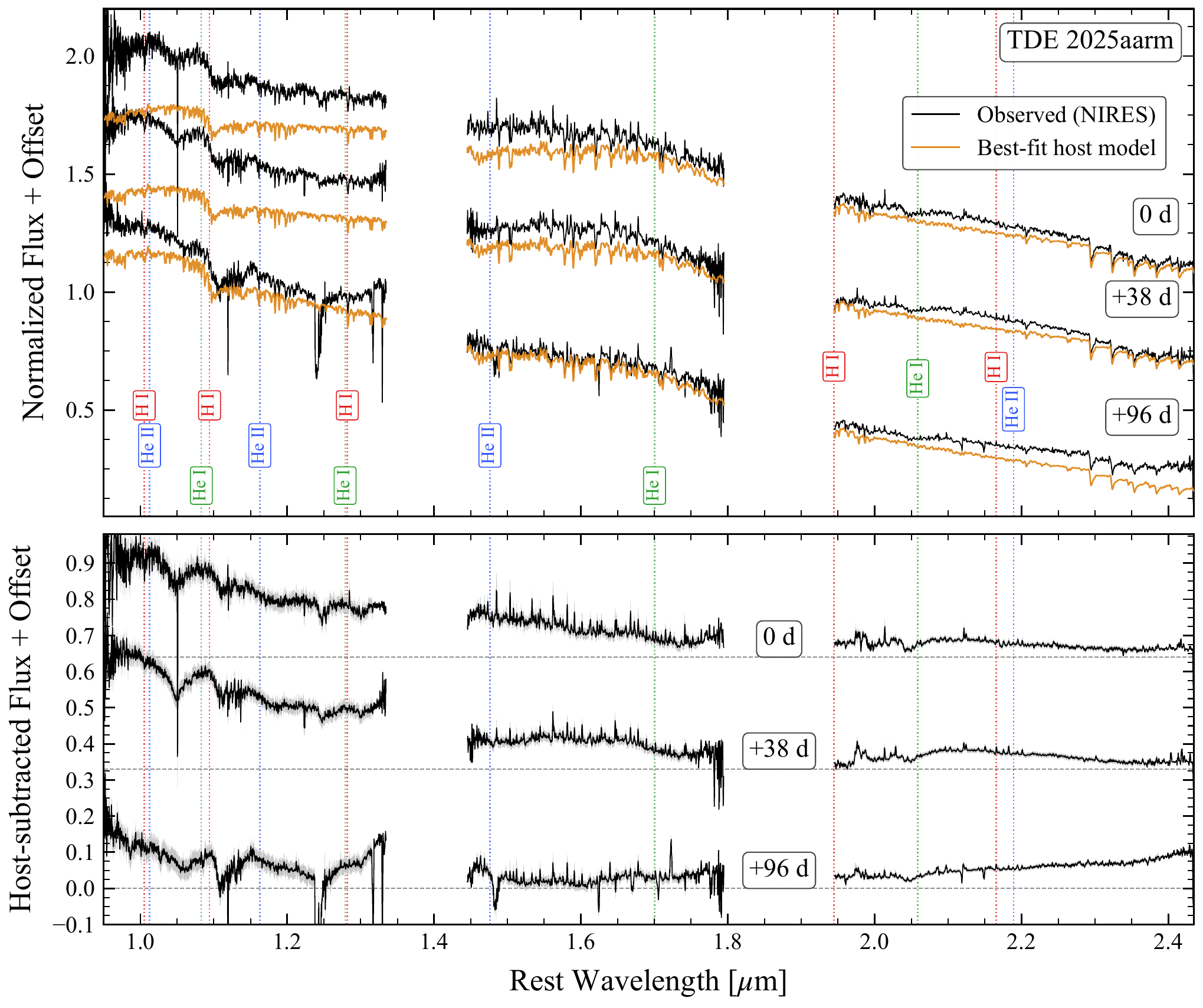}
\caption{Host-galaxy decomposition of the Keck/NIRES spectra of TDE~2025aarm.
  \emph{Top:} observed spectra (black) at rest-frame phases of $0$, $+38$ and $+96$\,d relative
  to the $g$-band peak, each overlaid with the best-fit host-galaxy model (orange). Each spectrum is normalized to its median observed flux at rest 1.20--1.24\,$\mu$m and shifted vertically for clarity. 
  \emph{Bottom:} host-subtracted TDE spectra in the same
  normalized units. 
  Vertical dotted lines mark H\,{\sc i} (red; Pa$\delta$, Pa$\gamma$, Pa$\beta$, Br$\delta$,
  Br$\gamma$), He\,{\sc i} (green; 1.0830, 1.2788, 1.7002, 2.0587\,$\mu$m) and He\,{\sc ii}
  (blue; 1.0124, 1.1626, 1.4760, 2.1891\,$\mu$m) at their rest wavelengths. The regions
  of strong telluric absorption (rest 1.335--1.445 and 1.795--1.945\,$\mu$m) are omitted.
  The host model reproduces the stellar absorption features at every epoch. The host-subtracted spectra at all epochs show
  broad H and He emission, notably He\,{\sc i}\,$\lambda10830$/Pa$\gamma$ and a broad
  Br$\gamma$/He\,{\sc ii}\,$\lambda21891$ complex, consistent with the TDE-H+He classification. 
  At $+96$\,d a featureless red continuum rises through the $K$ band. Narrow features near 1.24,
  1.32 and 1.48\,$\mu$m are residuals of the telluric correction.}
  \label{fig:nir_spectra}
\end{figure*}

We observed TDE~2025aarm on 2025 November 29, 2026 January 7, and 2026 March 6 (rest-frame phases 0, $+38$, and $+96$\,d) using the NIRES \citep{Wilson2004} instrument on the 10-m Keck~II telescope, primarily as part of the Keck Infrared Transient Survey (KITS; \citealp{Tinyanont2024}; Figure \ref{fig:nir_spectra}). NIRES has a $0\farcs55$ slit and covers 0.94--2.47\,$\mu$m at $R\approx2700$.
We reduced the spectra using \texttt{Pypeit} \citep{prochaska2020, pypeit:zenodo} following the procedure outlined by \citet{Tinyanont2024}.
The pipeline automatically performs flat-fielding, background subtraction, and source detection and extraction. 
The science spectra were then flux calibrated, coadded, and corrected for telluric absorption, using A0\,V star observations obtained before or after the science observation.

Through the $0\farcs55$ NIRES slit, the nuclear spectrum of TDE~2025aarm is dominated by starlight at all three epochs. We do not have a pre-outburst near-infrared (NIR) spectrum, so the host cannot be removed by direct subtraction. The shape of the observed continuum is also an unreliable guide to the TDE contribution, because residual telluric and flux-calibration errors distort it on the same broad scales as the TDE spectral slope. We therefore measure the TDE light from the stellar absorption features themselves. The TDE continuum component dilutes the observed CO band heads and the
Mg\,{\sc i}, Si\,{\sc i}, Na\,{\sc i} and Ca\,{\sc i} lines; the depth of that dilution measures the TDE's share of the continuum. We implement this as a forward model fitted jointly to the three spectra (see Appendix~\ref{sec:nires_host_subtraction}).


\section{Analysis}
\label{sec:analysis}

In this section we use the reduced data to measure the position of the TDE (Section~\ref{sec:astrometry}), the kinematics of its host (Section~\ref{sec:kcwi}), the properties of the disruption from the light curve (Section~\ref{sec:mosfit}), the evolution of its photosphere (Section~\ref{sec:blackbody}), its light-curve properties measured with the model of a population study (Section~\ref{sec:populationmodel}), the evolution of its H$\alpha$ emission line (Section~\ref{sec:spectral}), and the shape of its UV--NIR SED (Section~\ref{sec:sed_analysis}).

\subsection{TDE Astrometry}
\label{sec:astrometry}

\begin{figure}
\centering
\includegraphics[width=\columnwidth]{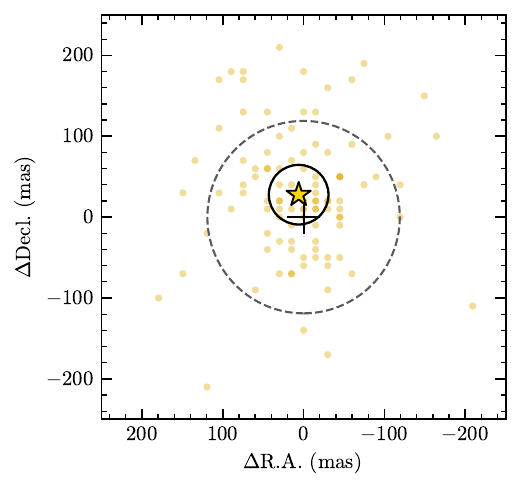}
\caption{Position of TDE~2025aarm in the DECam difference images relative to the host-galaxy nucleus (cross), with $\Delta$R.A.\ $= \Delta\alpha\cos\delta$. Yellow points show individual epochs in all four bands, and the star marks their mean. The solid circle marks the total 1$\sigma$ uncertainty of the mean position, which combines the statistical uncertainty with the band-to-band scatter and the uncertainty in the position of the host nucleus, and the dashed circle marks the 95\% upper limit on the offset. North is up and east is to the left.}
\label{fig:offset}
\end{figure}

To determine whether the position of TDE~2025aarm is consistent with the nucleus of its host galaxy, we measured the position of the TDE in the DECam difference images relative to the host nucleus. DECam samples the sky at $0\farcs263$\,pix$^{-1}$ \citep{decam}, finer than, for example, the ${\sim}1''$\,pix$^{-1}$ of ZTF \citep{Bellm_etal_2019}, and at the high signal-to-noise ratio (S/N) of this nearby TDE, the individual point-spread function (PSF) centroids scatter by only ${\sim}65$--$80$\,mas, a fraction of a pixel. Because the host galaxy and field stars are subtracted in the difference images, the only source remaining is the PSF of the transient, and its centroid is set by the world coordinate system (WCS) of the image. The WCS of each DECam image is derived by matching the stars in the same field to the \textit{Gaia} DR3 catalog \citep{Gaia_DR3_2023}, so the positions are on the \textit{Gaia} reference frame. We applied the image-level quality cuts described in Section~\ref{sec:optical_obs} and removed detections with S/N$\,<5$ or that deviated by more than $4\sigma$ from the band centroid, using each epoch's own centroid uncertainty. We adopted the position of the host centroid from its Pan-STARRS1 designation \citep{ps1}, PSO\,J043212.403$-$052239.65 (R.A.\ = 04:32:12.403, Decl.\ = $-$05:22:39.65). We take this centroid as the position of the nucleus and include its uncertainty in the error budget below.

The mean offset of the TDE from the host centroid is $\Delta\alpha\cos\delta=+6.1\pm6.4$\,mas and $\Delta\delta=+27.8\pm7.8$\,mas (Figure~\ref{fig:offset}), corresponding to a total separation of $28.4\pm7.7$\,mas (statistical only). Two systematic terms do not average down with the number of epochs. The first is the band-to-band scatter of 27.8\,mas, which arises from each filter having its own reference template. The mean separations measured in the individual bands ($25\pm16$, $58\pm10$, $69\pm16$, and $19\pm15$\,mas in $g$, $r$, $i$, and $z$) do not agree within their statistical uncertainties ($\chi^2/\mathrm{dof}\approx6$). The second is the 23\,mas uncertainty on the catalog position of the host centroid. Including both terms, the offset is $28\pm37$\,mas, or $8\pm10$\,pc at the angular-diameter distance of the host. This is not a significant detection of an offset. Because the separation is positive by construction, noise biases it upward, and it cannot be quoted with symmetric uncertainties. We therefore report the offset in each coordinate and a 95\% upper limit on the true separation, $s+2.45\sigma<119$\,mas ($<33$\,pc), where $s$ is the measured separation, $\sigma$ is the total uncertainty including both systematic terms, and $2.45\sigma$ is the radius that contains 95\% of a two-dimensional Gaussian distribution. \citet{Simongini2026} reported that the transient lies $0\farcs186$ from the center of its host galaxy; our measurement constrains the offset to $<0\farcs119$, or $<33$\,pc, at 95\% confidence.

The radio position measured with the Karl G. Jansky Very Large Array \citep{Christy2025}, R.A.~$=$~04:32:12.41, Decl.~$=$~$-$05:22:39.69, with an uncertainty of $0\farcs03$ in each coordinate, lies ${\sim}0\farcs1$ from both the host centroid and our optical position. This difference is within the precision of the reported coordinates (the R.A. is quoted to 0.01\,s, or ${\sim}0\farcs15$), so the radio position is consistent with our measurement but does not improve on it.

\subsection{Host-Galaxy Kinematics}
\label{sec:kcwi}
\begin{figure*}
    \centering
    \includegraphics[width=\textwidth]{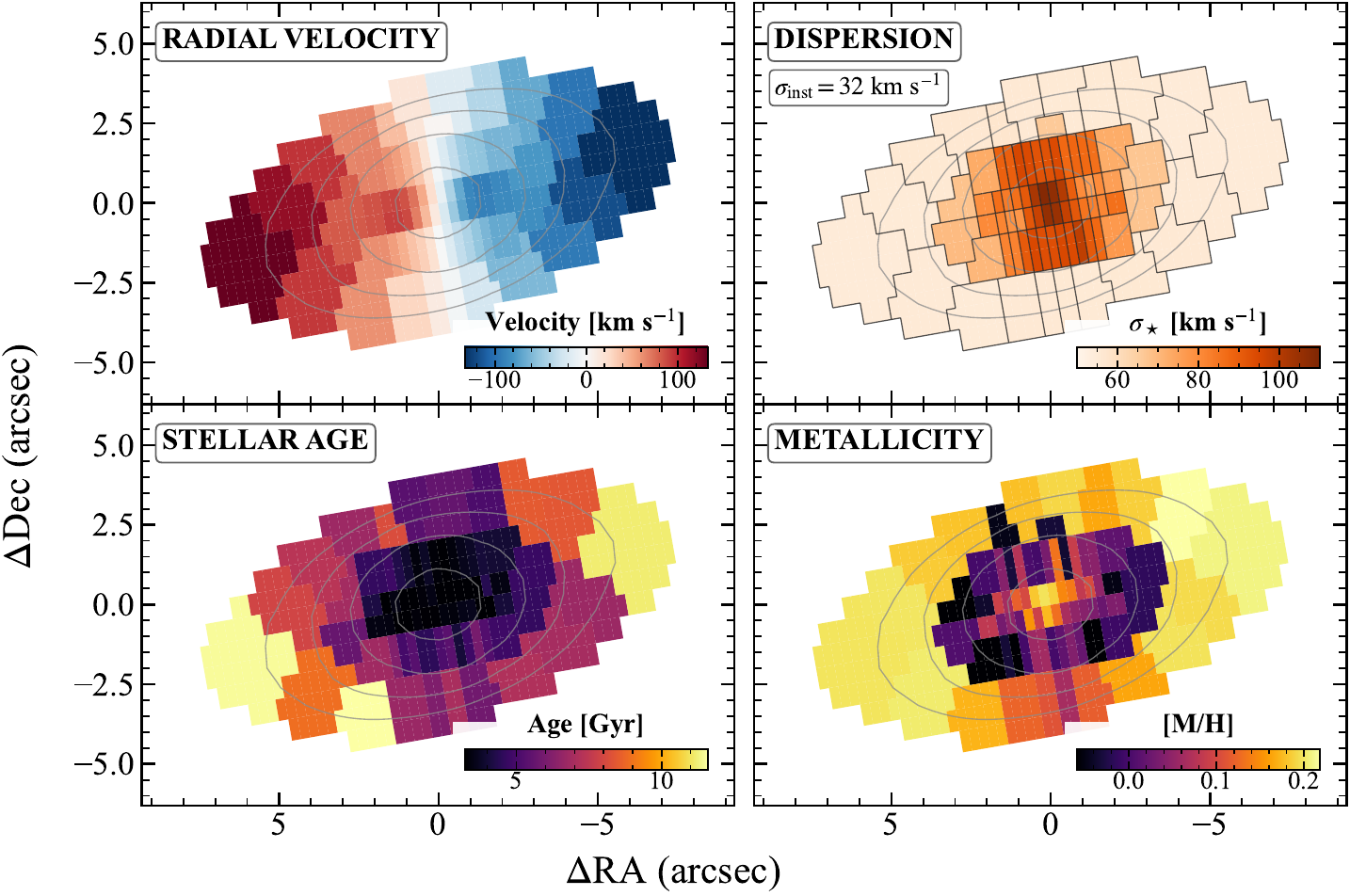}
    \caption{Spatially resolved stellar kinematics and stellar-population properties of the host galaxy of TDE~2025aarm observed with Keck/KCWI. From upper left to lower right, the panels show the line-of-sight velocity, stellar velocity dispersion, luminosity-weighted mean stellar age, and luminosity-weighted mean metallicity. The maps are Voronoi binned to achieve the target continuum S/N = 25. The outlines of the bins are shown in the upper-right panel for reference. Continuum-flux contours are overlaid on each map. }
    \label{fig:KCWI_kinematics}
\end{figure*}

We measured the spatially resolved stellar kinematics and populations using the penalized pixel-fitting method (\textsc{pPXF}; \citealt{Cappellari_2012_ppxfsoft, Cappellari_2017_ppxfpaper}; Figure \ref{fig:KCWI_kinematics}). Sky subtraction was performed during the standard KCWI data reduction with version 1.3.1 of the \texttt{KCWI Data Reduction Pipeline}. Specifically, the pipeline applied its \texttt{SubtractSky} procedure using an exposure-specific master-sky spectrum with a scale factor of unity.

Using a redshift of $z=0.01368$, we fitted the rest-frame interval $4612$--$5450\,\text{\AA}$ with pPXF. Spaxels were adaptively combined to a target continuum S/N = 25 using Voronoi binning \citep{Cappellari_2003_voronoi}, producing 79 spatial bins with a median achieved S/N $\approx 34$. Each binned spectrum was logarithmically rebinned and fitted with E-MILES single-stellar-population templates \citep{Vazdekis_2016_emiles}, spanning ages of $0.063$--$13.8$~Gyr and metallicities of $-2.3\leq[{\rm M/H}]\leq+0.4$. 

We fitted the first two moments of the stellar line-of-sight velocity distribution (LOSVD), namely the mean velocity $V$ and velocity dispersion $\sigma$, assuming a Gaussian LOSVD; higher Gauss--Hermite moments ($h_3$ and $h_4$) were not fitted. The continuum was modeled with an eighth-order multiplicative polynomial and no additive polynomial. Pixels surrounding the standard optical emission lines, including H$\beta$ and [O~III], were excluded over $\pm800~{\rm km\,s^{-1}}$, and iterative outlier rejection was applied. The template weights were regularized with $\texttt{REGUL}=10$ and used to derive luminosity-weighted mean ages and metallicities.

Because the E-MILES templates have an effective spectral resolution of $\sigma_{\rm temp}\simeq63.6~{\rm km\,s^{-1}}$ near $5025\,\text{\AA}$, compared with $\sigma_{\rm inst}\simeq31.8~{\rm km\,s^{-1}}$ for the KCWI data, the intrinsic stellar velocity dispersion was calculated as
\begin{equation}
\sigma_{\star}
=
\left(
\sigma_{\rm pPXF}^{2}
+\sigma_{\rm temp}^{2}
-\sigma_{\rm inst}^{2}
\right)^{1/2},
\end{equation}
where $\sigma_{\rm pPXF}$ is the broadening measured relative to the E-MILES templates. This correction accounts for the difference between the template and instrumental line-spread functions.

\subsection{MOSFiT Modeling}   
\label{sec:mosfit}

We modeled our multi-band light curve with \texttt{MOSFiT} \citep{Guillochon2018}, using the \texttt{tde} model described by \citet{Mockler2019}. The model uses simulated stellar debris fallback rates from \citet{Guillochon2013} and converts them into bolometric luminosities through a parameterized radiative efficiency, viscous timescale, and reprocessing photosphere. We used the \texttt{dynesty} nested sampler \citep{Speagle2020} to fit the full evolution of the light curve. We fixed the Milky Way and host-galaxy extinction (Section~\ref{sec:observations}) and the luminosity distance (Section~\ref{sec:introduction}) to our adopted values, and allowed the remaining model parameters to vary within the priors listed in Table~\ref{tab:mosfit_priors} (Appendix~\ref{sec:tables_figs}). 

The best fit to the light curve is shown in Figure~\ref{fig:lightcurve}. The model is able to predict the overall evolution of the optical light curve, particularly in the $g$, $r$, $i$, and $z$ bands. The largest differences are in the UV. Around $-21$\,d, the UVW2 and UVM2 fluxes are ${\sim}$0.3--0.5\,mag brighter than the model, which cannot follow this short-timescale bump. After ${\sim}{+}40$\,d the UV fades faster than the model, and by $+50$ to $+70$\,d all four UV bands are fainter than predicted by ${\sim}$0.2--0.6\,mag, while the optical bands remain well fit through $+125$\,d. Similar structure was previously reported by \citet{Aamer2026}, who identified multiple rebrightening episodes throughout the evolution of the event. We discuss possible causes in Section~\ref{sec:power_emission}. In addition, the optical bands contain more data points than the UV bands and therefore dominate the fit. The fit also requires an additional white-noise term of $\sigma\approx0.16$\,mag to account for the scatter of the data around the model.

\texttt{MOSFiT} also produces posterior distributions for the physical parameters of the TDE, shown in Figure~\ref{fig:mosfitcorner} (Appendix~\ref{sec:tables_figs}). We obtain a black-hole mass of $\log(M_{\rm BH}/M_\odot)=6.72^{+0.12}_{-0.14}$, a stellar mass of $M_\star=0.066^{+0.010}_{-0.011}\,M_\odot$, and a disruption time $12.1^{+1.1}_{-0.9}$ days before our first observation (MJD $\approx$ 60936.3). These uncertainties are statistical only; the systematic uncertainties of the model are $\pm0.2$\,dex in $M_{\rm BH}$ and $\pm0.66$\,dex in $M_\star$ \citep{Mockler2019}. We compare these masses with host-galaxy and previous estimates in Section~\ref{sec:blackhole_mass}. 

\subsection{Blackbody Evolution}
\label{sec:blackbody}

\begin{figure}
\centering
\includegraphics[width=\columnwidth]{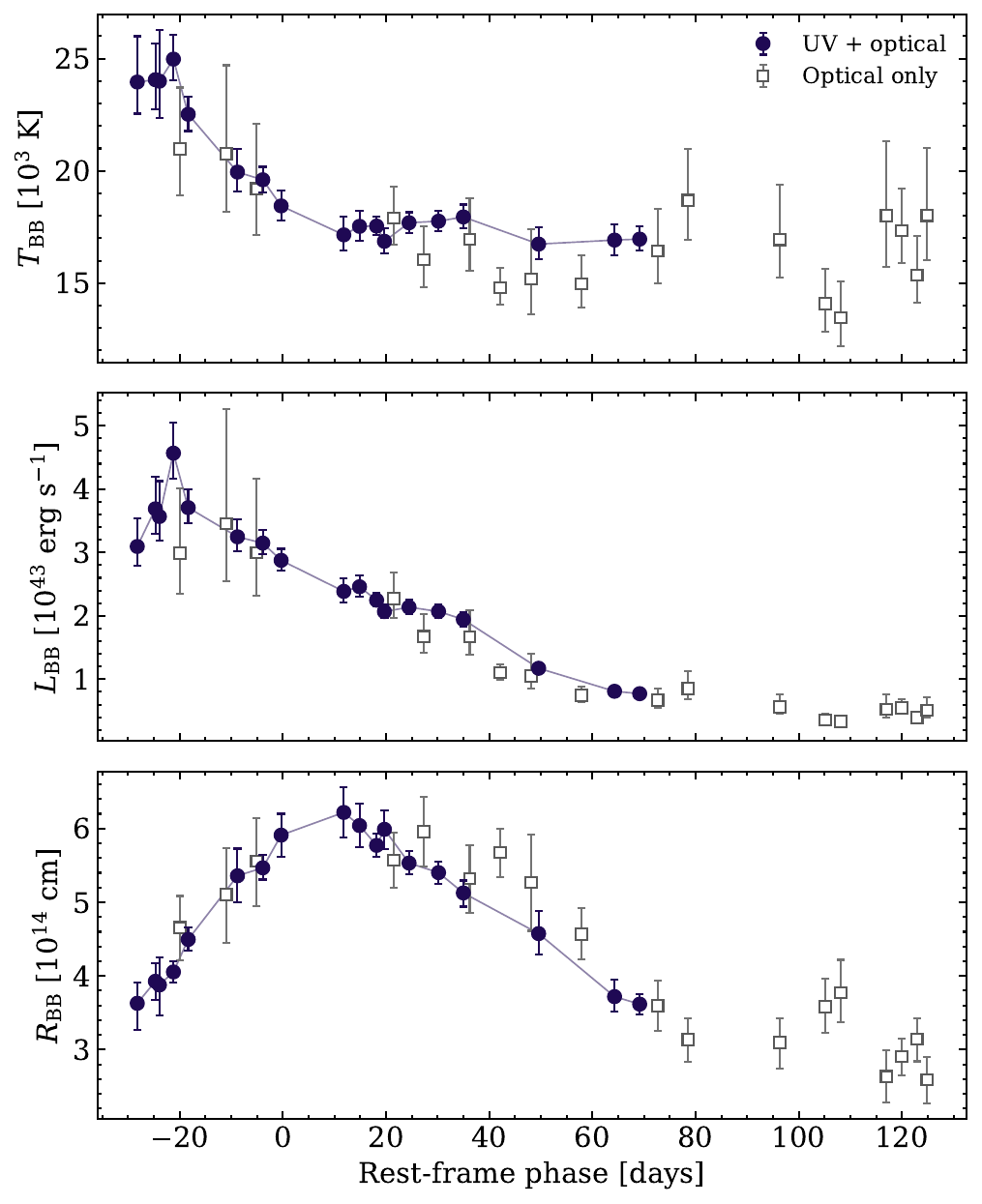}
\caption{Evolution of the blackbody temperature (top), luminosity (middle), and radius (bottom) of TDE~2025aarm as a function of rest-frame phase relative to the $g$-band peak. Filled circles show the primary epochs, defined by the \textit{Swift} visits, with at least two UV bands and one optical band. Open squares show separate optical-only epochs, nights at least 1\,d from any \textit{Swift} visit with at least three optical bands, which fill the gaps between \textit{Swift} visits and extend the coverage beyond the last \textit{Swift} epoch ($+69$\,d) to $+125$\,d. Error bars represent the 68\% statistical uncertainties and do not include the systematic uncertainties from extinction or the distance.}
\label{fig:bb}
\end{figure}

To measure the evolution of the UV/optical emission, we fit single-temperature blackbody models to multi-band photometry of TDE~2025aarm. We corrected for Milky Way and host-galaxy extinction using the values adopted in Section~\ref{sec:observations}. Epochs were defined by the \textit{Swift}/UVOT visits, with the optical photometry linearly interpolated to the time of each visit. Our primary sample consists of the 18 epochs between $-28$ and $+69$ days with at least two UV bands and one optical band. We also fit epochs with only optical or only UV coverage as supporting measurements. Epochs with a single UV band were excluded, as their temperatures fell systematically below the trend defined by the primary sample, showing that one UV band is insufficient to constrain the temperature.

For each epoch, the model blackbody is redshifted, attenuated by host and Milky Way extinction, and integrated through the filter transmission curves to produce synthetic AB magnitudes. We found that the quoted uncertainties on the optical photometry underestimate the point-to-point scatter of the light curves by factors of ${\sim}$2--4, while the \textit{Swift}/UVOT uncertainties are consistent with the observed scatter. Because of this, we added a per-filter error floor measured from the scatter of each light curve, along with a fitted intrinsic scatter term. The posteriors were sampled with \texttt{emcee} \citep{ForemanMackey2013} using log-uniform priors of $4\times10^{3}<T_{\rm BB}<2\times10^{5}$\,K and $10^{41}<L_{\rm BB}<10^{46}$\,erg\,s$^{-1}$. Narrowing the temperature prior to $8\times10^{3}$--$5\times10^{4}$\,K changed the results by less than $0.1\sigma$, indicating that our results are not driven by the choice of priors. Uncertainties in the host and Milky Way extinction contribute an additional 3--5\% systematic uncertainty in $T_{\rm BB}$ and 10--17\% in $L_{\rm BB}$, and the distance uncertainty contributes 14\% in $L_{\rm BB}$ and 7\% in $R_{\rm BB}$ for all epochs.

The resulting evolution is shown in Figure~\ref{fig:bb}, and the best-fit parameters for the primary epochs are listed in Table~\ref{tab:bb} (Appendix~\ref{sec:tables_figs}). The temperature is $\sim24\times10^{3}$\,K at $-28$\,days and reaches a maximum of $T_{\rm BB}=25.0^{+1.1}_{-1.0}\times10^{3}$\,K at $-21$\,days. It then cools to $18.4^{+0.7}_{-0.6}\times10^{3}$\,K at optical peak and remains roughly constant at $(17$--$18)\times10^{3}$\,K between $+12$ and $+69$\,days. The luminosity is highest at $-21$\,d, $L_{\rm BB} = 4.6^{+0.5}_{-0.4} \times 10^{43}$\,erg\,s$^{-1}$, during the UV bump and ${\sim}20$\,d before optical peak, and declines to $7.7^{+0.5}_{-0.4}\times10^{42}$\,erg\,s$^{-1}$ by $+69$ days. The blackbody radius increases from $3.6^{+0.3}_{-0.4}\times10^{14}$\,cm at $-28$ days to a maximum of $(6.2\pm0.3)\times10^{14}$\,cm at $+12$ days, before receding to $(3.6\pm0.1)\times10^{14}$\,cm by $+69$ days. The optical-only epochs, which are dominated by our DECam photometry, follow the same trends and trace the continued decline of the luminosity and radius out to $+125$ days. 

\citet{Hammerstein2026} also found that the luminosity peaks at least 20\,d before the optical maximum, and our temperatures are consistent with their photometric blackbody fit at $-20$ days ($\log T_{\rm BB} = 4.40 \pm 0.05$), although our luminosity at this epoch is a factor of ${\sim}$2.5 higher. Our peak luminosity and maximum radius are consistent with the values of $3.4 \times 10^{43}$\,erg\,s$^{-1}$ and $6.6 \times 10^{14}$\,cm reported by \citet{Simongini2026}. \citet{Aamer2026} instead report peak temperatures of ${\sim}$90{,}000--95{,}000\,K. Applying their epoch construction, UV interpolation, and priors to our photometry gives temperatures of 22,000--24,000\,K between $-28$ and $-19$ days, and no increases larger than ${\sim}$1000\,K during the bumps. The extinction-corrected UVW2$-g$ colors of $-0.75$ to $-0.9$\,mag at these epochs correspond to ${\sim}$25{,}000--30{,}000\,K, whereas a 95,000\,K blackbody would require UVW2$-g\approx-1.6$\,mag. Similarly, we do not find the second temperature rise reported by \citet{Simongini2026} at $+37$\,d. Our temperatures remain at 17,000--18,000\,K between $+12$ and $+69$\,d (Table~\ref{tab:bb}).

Fitting the \textit{Swift} bands alone gives temperatures a median factor of 1.4 higher than the UV+optical fits at all 13 epochs where this comparison is possible. This indicates that the UV and optical emission are not fully described by a single blackbody. Our blackbody luminosities should therefore be regarded as lower limits on the true bolometric luminosity. \citet{Hammerstein2026} found that a blackbody fit to the NUV and optical photometry of TDE~2025aarm underestimates the luminosity implied by the FUV continuum by a factor of ${\sim}$9.

\subsection{Population-Model Light Curve Fit}
\label{sec:populationmodel}

Light-curve properties such as the rise time and peak temperature depend on how they are defined and measured, so a comparison with a population sample is only meaningful if both are measured in the same way. Our epoch-by-epoch blackbody fits trace the evolution of the temperature and radius without assuming a light-curve shape, but they do not give a rise or decline timescale, which population studies measure by fitting the whole light curve with a parametric model. To compare TDE~2025aarm directly with the 30 TDEs from the first phase of the Zwicky Transient Facility survey (ZTF-I; \citealt{Hammerstein_2023_TDE}), which we discuss in Section \ref{sec:comparison}, we fit our extinction-corrected UV and optical light curve with their Gaussian-rise, exponential-decay model, following their procedure and priors and using only data up to 100~days after peak, as they did. We obtain a rise timescale of $\sigma = 22$ days, a decay timescale of $\tau = 62$ days, a temperature of $T_{\rm peak} = 18{,}300$\,K, and a peak blackbody luminosity of $L_{\rm BB,peak} = 3.2 \times 10^{43}$\,erg\,s$^{-1}$. Refitting with only the optical bands changes these by up to 0.08\,dex, which we adopt as a systematic uncertainty. The fit requires a white-noise term of ${\sim}$15\%, reflecting the UV structure that this model, like \texttt{MOSFiT}, does not capture. The temperature agrees with the $18{,}400^{+700}_{-600}$\,K that we measure independently from our blackbody fit at optical peak (Table \ref{tab:bb}), showing that these values are representative of TDE~2025aarm and suitable for comparison with the sample.

\subsection{Spectral Analysis}
\label{sec:spectral}

We use the Kast and SALT spectra to follow how the broad emission lines, and in particular H$\alpha$, evolve, since their profiles trace the outflowing material and how optically thick it is. Our analysis uses the nine host-subtracted Kast spectra and the two SALT spectra from Section~\ref{sec:optical_obs}, which span from $-28$ to $+119$ rest-frame days relative to optical maximum (Figure~\ref{fig:spectral_evo}). The spectra show broad H and He emission features, consistent with the TDE-H+He classification of TDE~2025aarm previously reported \citep{Faris2025, Simongini2026, Baldini2026, Aamer2026}. H$\alpha$ is one of the strongest features throughout our observations, with a broad, asymmetric profile that evolves over time. We also observe broad emission around 4600--4700\,\AA. Following previous studies of this event, we attribute it to a blend of \ion{He}{2}\,$\lambda4686$, H$\beta$, and the Bowen fluorescence line \ion{N}{3}\,$\lambda4640$ \citep{Simongini2026, Baldini2026, Aamer2026}. The feature near 4100\,\AA\ could be from H$\delta$, \ion{N}{3}\,$\lambda4100$, or both. \citet{Baldini2026} and \citet{Aamer2026} favor \ion{N}{3} because H$\gamma$ is weak. Weak emission may also be present near \ion{He}{1}\,$\lambda5876$, although its strength is uncertain in our spectra, as also noted by \citet{Aamer2026}. Because several of these lines are blended or relatively weak, we focus our quantitative analysis on H$\alpha$, which remains prominent and comparatively isolated across all eleven epochs. Throughout this section we give velocities in units of $10^3$\,km\,s$^{-1}$.

To characterize the H$\alpha$ profile, we first subtracted a local continuum using a weighted linear fit to two line-free regions, 6080--6200\,\AA\ and 6900--7050\,\AA. The blue region ends at 6200\,\AA\ because the blue wing of H$\alpha$ extends to roughly $-16 \times 10^3$\,km\,s$^{-1}$ at several epochs, and the red region ends before the telluric band near 7160\,\AA\ (observed frame). The SALT spectra end at 7000\,\AA, so for them the red region is 6900--7000\,\AA. We then converted rest-frame wavelengths to velocities relative to the H$\alpha$ rest wavelength of 6562.8\,\AA\ using the relativistic Doppler relation.

We masked two narrow regions in every spectrum. The first, 6540--6575\,\AA, contains a narrow feature at the rest wavelength of H$\alpha$ that appears at a fixed wavelength in nearly all epochs. It matches the stellar H$\alpha$ absorption line in the host-galaxy template, so we attribute it to imperfect subtraction of that absorption. We find no residuals at the wavelengths of [\ion{N}{2}]\,$\lambda6548$, $\lambda6583$, so the mask does not extend over them. The second, 6767--6836\,\AA, covers the telluric O$_2$ B band (6860--6930\,\AA\ observed), where a sharp residual appears at the expected wavelength. In the SALT spectra this region (6767--6866\,\AA) is already masked. The choice of masks is included in the systematic uncertainty described below.

We modeled the continuum-subtracted profile with the sum of three Gaussian components, fitted by least squares between the two continuum regions. The components serve only as a smooth description of the observed profile and are not interpreted as physically distinct emitting regions. Each component was required to have a dispersion of at least $1 \times10^3$\,km\,s$^{-1}$, so the model cannot follow narrow noise features, while the component centers were free to vary within $\pm15\times10^3$\,km\,s$^{-1}$. From the summed model we measured three quantities: the peak velocity, the full width at half maximum (FWHM), and the half-maximum centroid. The peak velocity is the velocity of the profile maximum. The FWHM is the separation between the two half-maximum points on either side of the peak, and the half-maximum centroid is the midpoint of those two points. The centroid traces where the bulk of the line sits and is less sensitive than the peak to noise or to a flat-topped profile. Because the model describes the full observed profile, our FWHM measures the width of the entire H$\alpha$ line, including its wings, rather than the width of a central component.

\begin{figure}
\centering
\includegraphics[width=\columnwidth]{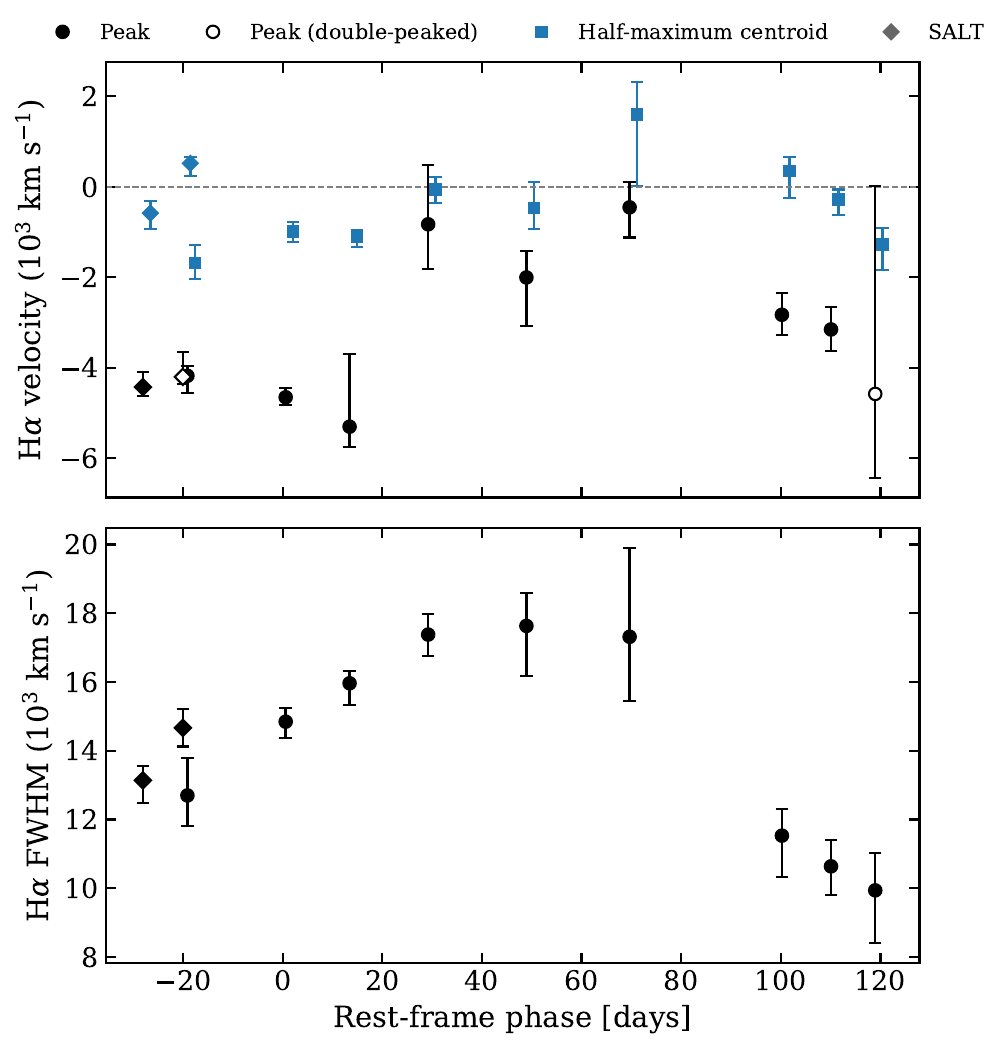}
\caption{Evolution of the H$\alpha$ line of TDE~2025aarm. Top: velocity of the profile peak (circles) and the half-maximum centroid (squares). Open symbols mark the epochs where the profile has two maxima of similar height ($-20$ and $+119$\,d). Bottom: FWHM of the full H$\alpha$ profile. Diamonds mark the SALT spectra; all other points are from Kast. All quantities are measured from a three-component Gaussian description of the continuum-subtracted line. Error bars combine the statistical and systematic uncertainties in quadrature. The H$\alpha$ peak is blueshifted throughout, and the line narrows from ${\sim}$17 to ${\sim}$10 $\times 10^3$\,km\,s$^{-1}$ after $+70$\,d.}
\label{fig:halpha}
\end{figure}

We estimated statistical uncertainties from 300 Monte Carlo realizations per epoch. Because the error spectra overestimate the pixel-to-pixel scatter by a factor of ${\sim}1.2$--2 and neighboring pixels are correlated, each realization adds noise with the measured scatter and pixel-to-pixel correlation to the full spectrum, and both the continuum and the line are refit. We report the 16th and 84th percentiles of the resulting distributions. To account for the choices made in the analysis, we repeated the measurements for 75 alternatives that vary the continuum regions, the continuum shape (linear or power law), the number of Gaussian components (two or three), and the masks, or that replace the model with a direct measurement from the smoothed spectrum. We adopt the standard deviation of these results as a systematic uncertainty, and the error bars in Figure~\ref{fig:halpha} combine both terms in quadrature. At $-20$\,d (SALT) and $+119$\,d the profile has a second maximum of similar height near the rest velocity, in addition to the blueshifted one, so the peak velocity at these epochs is not precisely defined, and we show it as an open symbol.

The top panel of Figure~\ref{fig:halpha} shows the evolution of the H$\alpha$ peak velocity and half-maximum centroid. The emission peak is blueshifted at all epochs, consistent with previous studies \citep{Simongini2026, Baldini2026, Hammerstein2026, Aamer2026}. We measure peak velocities (in units of $10^3$\,km\,s$^{-1}$) of $-4.43^{+0.33}_{-0.19}$ at $-28$\,d, $-4.18^{+0.22}_{-0.39}$ at $-19$\,d, $-4.66^{+0.21}_{-0.17}$ near optical maximum, and $-5.30^{+1.62}_{-0.44}$ at $+13$\,d. The blueshift is smaller at $+29$\,d ($-0.83^{+1.31}_{-1.00}$), $+49$\,d ($-2.00^{+0.58}_{-1.07}$), and $+70$\,d ($-0.46^{+0.55}_{-0.67}$), and increases again to $-2.83^{+0.47}_{-0.45}$ and $-3.15^{+0.50}_{-0.48}$ at $+100$ and $+110$\,d. The uncertainties at $+13$ and $+29$\,d are larger because the top of the line is broad, so the exact position of its maximum depends on the analysis choices. The half-maximum centroid is blueshifted by a smaller amount at most epochs, typically 0.06--1.7 (e.g., $-0.58^{+0.27}_{-0.35}$ at $-28$\,d, $-1.69^{+0.39}_{-0.36}$ at $-19$\,d, and $-0.06^{+0.27}_{-0.31}$ at $+29$\,d). The offset between the peak and the centroid reflects a line with a blueshifted peak and an extended red wing, as described for the pre-peak spectra by \citet{Baldini2026}. The centroid is closer to the rest wavelength at $+70$ and $+100$\,d ($+1.60^{+0.72}_{-1.58}$ and $+0.35^{+0.32}_{-0.59}$) and is again blueshifted at $+110$ and $+119$\,d ($-0.28^{+0.22}_{-0.33}$ and $-1.28^{+0.36}_{-0.56}$). This shift is only marginally significant (${\sim}$3$\sigma$ when the $+70$ and $+100$\,d values are compared with the earlier epochs, and $<$2$\sigma$ between neighboring epochs), and the decrease of the blueshift to ${\sim}+70$\,d followed by an increase is consistent with the trend reported by \citet{Aamer2026}, who find that the blueshifts of the broad lines decrease until ${\sim}$+70\,d and increase afterward. 

The SALT spectrum at $-20$\,d was obtained one day before the Kast spectrum at $-19$\,d. The two give the same peak velocity ($-4.21^{+0.56}_{-0.15}$ and $-4.18^{+0.22}_{-0.39}$), but the SALT spectrum has more flux in the red wing, so its centroid ($+0.52^{+0.14}_{-0.28}$) and FWHM ($14.66^{+0.55}_{-0.54}$) are larger than those from Kast. The profile is not expected to change this much in one day, and restricting the Kast spectrum to the SALT wavelength coverage or smoothing the SALT spectrum does not remove the difference, so we attribute it to the different instruments and reductions. We therefore regard the difference as an additional uncertainty on the pre-peak centroid and width, and base our comparisons on the Kast measurements.

The lower panel of Figure~\ref{fig:halpha} shows the FWHM evolution. H$\alpha$ remains broad throughout our observations, with widths between ${\sim}$10 and 17.6. At $-28$ and $-19$\,d we measure $13.13^{+0.43}_{-0.67}$ and $12.70^{+1.10}_{-0.88}$, in agreement with the FWHM of ${\sim}13 \times 10^3$\,km\,s$^{-1}$ reported by \citet{Hammerstein2026} at $-20$\,d. The width increases to $14.84^{+0.40}_{-0.48}$ near optical maximum and $17.38^{+0.60}_{-0.62}$ at $+29$\,d, and remains near 17.6 at $+49$\,d. At later epochs we measure $11.53^{+0.77}_{-1.20}$ at $+100$\,d and $10.63^{+0.77}_{-0.83}$ at $+110$\,d. The final measurement, $9.94^{+1.08}_{-1.54}$ at $+119$\,d, is less constrained because the continuum beneath the line is uncertain at this low S/N. The narrowing from $+29$--49\,d to $+100$--119\,d is significant at ${\sim}9\sigma$ and is the largest change we measure in the line. The lower widths at $+100$\,d and later are consistent with the narrower late-time profiles reported by \citet{Aamer2026}, although our sampling does not resolve the individual broadening episodes they identify near peak and around $+50$\,d. The $+70$\,d measurement, $17.31^{+2.59}_{-1.87}$, is uncertain because the red shoulder lies close to the half-maximum level, so the width depends on whether the shoulder is counted.

The direct measurements from the smoothed spectra agree with the model FWHM within the systematic uncertainties at all epochs. A single Gaussian fitted to the same profiles instead gives ${\sim}$12.4--17.8, including ${\sim}$12.4--14.0 at $+100$ to $+119$\,d, because it does not describe a profile with a central peak and extended wings. Our widths are therefore not directly comparable to central-component widths such as those of \citet{Aamer2026}, which exclude the line wings.

\subsection{SED Analysis}
\label{sec:sed_analysis}

\begin{figure*}[t!]
\centering
\includegraphics[width=\linewidth]{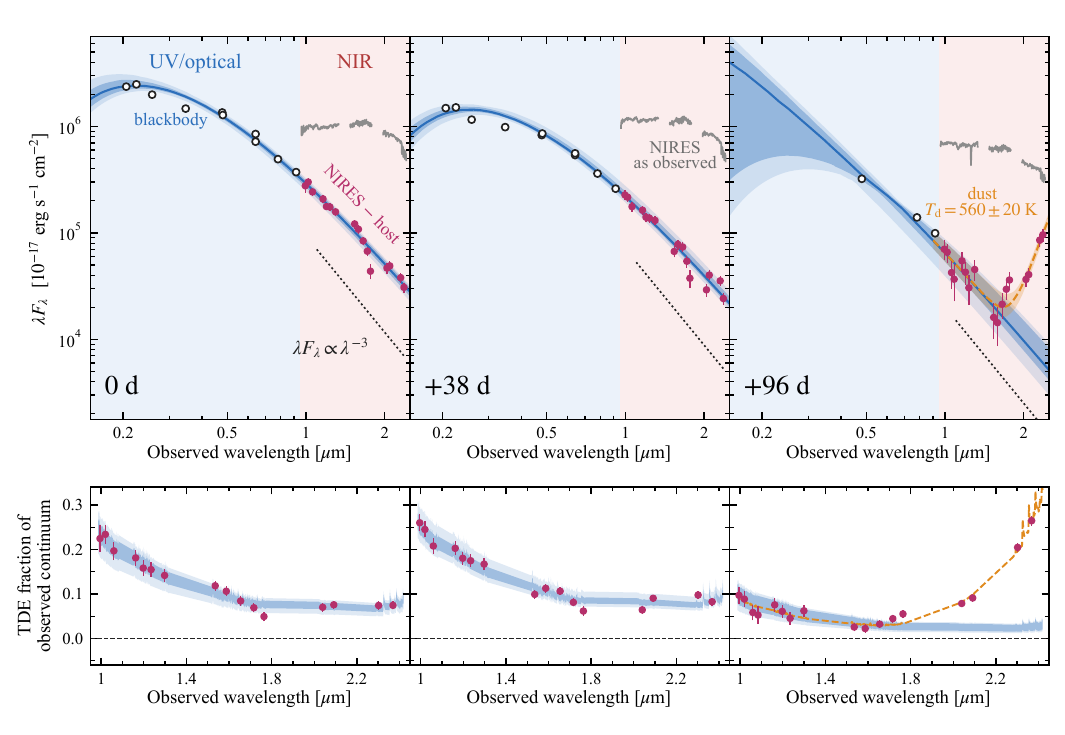}
\caption{SED of TDE~2025aarm at rest-frame phases $0$, $+38$ and
  $+96$\,d (left to right). \textit{Top:} White circles are the host-subtracted UV--optical photometry. The blue curve and shaded bands are the posterior median and the 68\% and 95\% intervals of the TDE blackbody, including host and Milky Way extinction. The gray curve is the NIRES spectrum as observed, starlight contamination included. Purple points are the host-subtracted NIRES
  spectrum, masked and rebinned to avoid TDE emission lines. At $+96$\,d, the
  orange dashed curve and band show the blackbody plus a cool component
  ($T_{\rm d}=560\pm20$\,K). The dotted line shows the Rayleigh--Jeans slope,
  $\lambda F_\lambda\propto\lambda^{-3}$. 
  \textit{Bottom:} Fraction of the observed NIRES continuum supplied by the TDE. Blue bands are the prediction of the blackbody (68\% and 95\%). At $+96$\,d, the orange dashed curve includes the dust component.}
  \label{fig:sed}
\end{figure*}

We model the UV--optical photometry and the host-subtracted NIRES spectrum of each epoch together,
in order to test whether the NIR emission of the TDE follows the blackbody that describes its
UV--optical light. Reprocessing of the TDE emission in an extended atmosphere or outflow could
make the NIR spectrum shallower than the Rayleigh--Jeans tail of that blackbody. Heated dust in the vicinity of the TDE could produce a dust echo that would appear as a separate cooler blackbody.

The host-subtracted UV--optical light curve (\textit{Swift}/UVOT $UVW2$, $UVM2$, $UVW1$, $U$; ZTF
$g$, $r$; DECam $g$, $r$, $i$, $z$) is interpolated to each NIRES epoch with a Gaussian process
(a Mat\'ern-3/2 kernel around a linear mean, fitted to the data within $\pm30$\,d). All ten bands
are available at $0$ and $+38$\,d. At $+96$\,d, after the \textit{Swift} monitoring had ended,
only DECam $g$, $i$ and $z$ are available.

The TDE spectrum at each epoch is a blackbody of temperature $T$ and radius $R$, with an optional dust component:
\begin{equation}
  \begin{split}
  F^{\rm TDE}_\lambda = \Big[&\pi B_\lambda(T)\,\tfrac{R^2}{d_L^2}
    + f_{\rm d}\,F^{\rm BB}_{\lambda}(2.2\,\mu{\rm m})\,
      \tfrac{B_\lambda(T_{\rm d})}{B_{2.2\,\mu{\rm m}}(T_{\rm d})}\Big] \\
    &\times10^{-0.4\,[A^{\rm host}_\lambda + A^{\rm MW}_\lambda]}.
  \end{split}
  \label{eq:sed_tde}
\end{equation}
Both Planck functions are evaluated in the rest frame. The dust-echo component has temperature
$T_{\rm d}$, and $f_{\rm d}$ is its flux at observed 2.2\,$\mu$m relative to the blackbody's flux
there. To test for a shallower NIR spectrum directly, we also use a second model, in which the
blackbody is multiplied by $(\lambda/1\,\mu{\rm m})^{\Delta\alpha}$ at observed wavelengths above
1\,$\mu$m. A pure blackbody has $\Delta\alpha=0$, and excess emission due to reprocessing would give $\Delta\alpha>0$.

We forward-model the extinction as described here. Both the host and the
Milky Way components follow the \citet{Fitzpatrick_1999} law with $R_V=3.1$. We adopt
$E(B-V)_{\rm MW}{\sim}\mathcal{N}(0.0681,0.0083)$ mag \citep{Schlafly2011}. 
The host extinction is $E(B-V)_{\rm host}{\sim}\mathcal{N}(0.027,0.007)$ mag \citep{Aamer2026}.
Synthetic AB magnitudes are computed from filter curves from the SVO Filter Profile Service
\citep{Rodrigo_2012_SVO, Rodrigo_2020_SVO, Rodrigo_2024_SVO}. At each epoch, a free jitter $\sigma_{\rm sys}$ is added in quadrature to the
photometric errors. It absorbs calibration offsets between surveys and small departures of the
UV--optical SED from a blackbody. The NIRES spectrum enters through the host-decomposition model
of Appendix~\ref{sec:nires_host_subtraction}, in which the TDE term is $s\,F^{\rm TDE}_\lambda$, with throughput
prior $\log_{10}s{\sim}\mathcal{N}(0,0.3)$. The photometry therefore fixes the brightness of the
TDE, and the NIRES spectrum measures how that light is distributed across 1--2.4\,$\mu$m.

All three epochs are fitted simultaneously with \texttt{dynesty} \citep{Speagle2020}, using 800
live points. Priors are uniform in $\log T$ (3.7--5.5), $\log R/{\rm cm}$ (13--16), $\ln\sigma_{\rm sys}$ ($-5$ to 0), $f_{\rm d}$ (0--40),
$T_{\rm d}$ (500--2500\,K) and $\Delta\alpha$ ($-3$ to 3).  
As a convergence check, we require each model to reach at least the maximum likelihood
of any simpler model nested within it. We compare models by the gain in maximum likelihood,
$\Delta\ln\mathcal{L}_{\rm max}$, together with the posteriors of the extra parameters. The fitted parameters are listed in Table~\ref{tab:nir_basti} (Appendix~\ref{sec:nires_host_subtraction}), and the decomposition is shown in
Figure~\ref{fig:sed}.

At $0$ and $+38$\,d, the host-subtracted NIRES spectrum follows the Rayleigh--Jeans tail of the
blackbody fitted to the UV--optical photometry (Figure~\ref{fig:sed}). The blackbody has
$T=18.8^{+1.4}_{-1.0}$\,kK and $16.7\pm 0.9$\,kK, and
$\log L_{\rm BB}/{\rm erg\,s^{-1}}=43.46^{+0.07}_{-0.05}$ and $43.21\pm0.04$, consistent with UV--optical fitting in Section \ref{sec:blackbody}.

At both early epochs the NIR continuum is consistent with the Rayleigh--Jeans tail of the
UV/optical blackbody. Letting the NIR slope vary freely ($\Delta\alpha$) reveals no shallower
spectrum, and hence no NIR excess, at $+0$ or $+38$\,d. The best fit gives $\Delta\alpha=-0.44$ at
$+0$\,d and $-0.19$ at $+38$\,d. This holds in every robustness variant we tested (near-solar host
metallicity and looser calibration and throughput priors), with 95\% upper limits on $\Delta\alpha$
at $+38$\,d of at most $+0.30$. The negative $\Delta\alpha$ at $+0$\,d does not necessarily indicate a steeper-than-blackbody spectrum. Freeing
the slope improves the fit only marginally (maximum log-likelihood higher by $\sim1$--9 for two
extra parameters), and the fit gets there by slightly adjusting the host age and extinction. We
therefore take $\Delta\alpha$ to be uncertain by $\sim0.2$--0.3 from the host template and
extinction model, which is larger than its statistical error.

We find no evidence for dust emission at either early epoch. At $+38$\,d the dust component is
consistent with zero ($f_{\rm d}<0.83$ at 95\%). At $0$\,d the fit can add a cool component, but
only by trading it against the host: it requires an implausibly low throughput ($s=0.34$, well
below the standard-star calibration) and a younger host, and its temperature
($T_{\rm d}\approx2200$\,K, at the edge of the prior) is far hotter than reprocessing dust would
reach.

At $+96$\,d, the host-subtracted spectrum turns upward beyond $\sim1.7\,\mu$m
(Figure~\ref{fig:sed}). A single blackbody alone cannot describe it and requires the additional dust component in our SED model. The dust component has
$T_{\rm d}=560^{+21}_{-19}$\,K, $f_{\rm d}=7.4^{+2.0}_{-3.0}$ and
$\log L_{\rm d}/{\rm erg\,s^{-1}}=43.03\pm0.13$. We discuss the implications of the SED analysis in Section \ref{sec:infraredemission}.


\section{Discussion}
\label{sec:discussion}

\subsection{Host Galaxy}
\label{sec:hostgalaxy}

The KCWI maps resolve the stellar kinematics and population of the host's nucleus down to the inner few kiloparsecs (Figure~\ref{fig:KCWI_kinematics}). The galaxy shows clear, ordered rotation, with the velocity dispersion peaking at ${\sim}100$\,km\,s$^{-1}$ in the center and declining outward. This is typical of S0 galaxies, which are mostly fast rotators with regular velocity fields \citep{Emsellen2011}. The stellar population has typical luminosity-weighted ages of ${\sim}5$--6\,Gyr, similar to the ages of early-type galaxies with similar velocity dispersions \citep{McDermid2015}. SED fits to the whole galaxy, which use parametric star-formation histories and measure the time since star formation began, give similar ages of ${\sim}3$--6\,Gyr \citep{Hammerstein2026, Simongini2026}. The age decreases toward the center, and the nucleus is more metal-rich than its surroundings. The NIRES SED decomposition, which samples the central $0\farcs55$, independently finds a supersolar metallicity for the nucleus (Appendix~\ref{sec:nires_host_subtraction}), compared with the approximately solar metallicity of the galaxy as a whole \citep{Hammerstein2026}. Both the KCWI and NIRES spectra show a younger, more metal-rich stellar population in the nucleus.

A younger and more metal-rich nuclear population suggests that the host underwent central rejuvenation, in which gas flowed toward the center, for example through internal processes or a galaxy merger, and formed a new generation of stars from gas that had already been enriched by earlier star formation (see, e.g., \citealp{SAURON7_2006, SAURON8_2006, NUGA_2011, ATLAS10_2011}). This could build a dense stellar population close to the black hole \citep{Neumayer_2020_NSCrev}. A higher density of stars near the black hole increases the rate at which stars are scattered onto orbits that pass within the tidal radius \citep{Stone_2016_TDE_MBH, Pfister_2020_tderate_highz}. This is one of the explanations proposed for the high TDE rates of post-starburst galaxies \citep{French_2016, French2020_review}. The host of TDE~2025aarm is quiescent and its stars are several Gyr old, so we do not classify it as a post-starburst galaxy. The host is also highly centrally concentrated, with a S\'ersic index of 5.9 \citep{Baldini2026}, a property common among TDE hosts \citep{Law-Smith2017_hosts, Graur2018}. A dense nucleus built by central rejuvenation may have provided the star that was disrupted in TDE~2025aarm.

Some possible ways of concentrating gas near the nucleus include inflow driven by a bar or oval and external accretion during a merger \citep{Kormendy_2004_bulge, Chang2026}. A rapidly rotating nuclear stellar disk, particularly one accompanied by a central minimum in velocity dispersion, would support star formation from dynamically cold gas. A young kinematically decoupled core, misaligned gas, or tidal debris would instead suggest external accretion. We find no obvious bar, oval, or distinct nuclear kinematic component in the KCWI maps, although their spatial resolution limits our sensitivity to compact structures. Higher-resolution \textit{JWST} imaging and integral-field spectroscopy could test for such structures and measure their stellar kinematics.

\subsection{Location and Black-Hole Mass}
\label{sec:blackhole_mass}
The position of TDE~2025aarm in the DECam difference images is consistent with the host nucleus, with a 95\% upper limit on the offset of 33\,pc (Section~\ref{sec:astrometry}). \citet{Simongini2026} previously reported that the transient lies $0\farcs186$ from the center of its host and our limit tightens this constraint. The offset limit is a factor of ${\sim}25$ smaller than the ${\sim}0.8$\,kpc offset of TDE\,2024tvd \citep{Yao_Yuhan_2025_24tvd}; the same angular precision at the distance of TDE\,2024tvd ($z=0.045$) would correspond to ${\sim}100$\,pc. TDE~2025aarm therefore occurred in the nucleus of its host, which allows us to compare the black-hole mass from the light curve with the mass of the central SMBH from the host galaxy.

Within the central $1{''}$ of the KCWI map, the mean stellar velocity dispersion is \(\sigma_\star=93.9\pm2.0\ \mathrm{km\,s^{-1}}\), with the uncertainty estimated from bin resampling and pPXF fitting errors. Applying the \(M_{\rm BH}\)–\(\sigma_\star\) relation of \citet{Kormendy_2013_Msigma} gives
\[
M_{\rm BH}=
\left(1.13^{+0.11}_{-0.10}\,\mathrm{stat}
{}^{+1.07}_{-0.55}\,\mathrm{intrinsic\ scatter}\right)
\times10^{7}\,M_\odot,
\]
where the second uncertainty corresponds to the relation’s 0.29-dex intrinsic scatter.

Our \texttt{MOSFiT} mass, $\log(M_{\rm BH}/M_\odot)=6.72^{+0.12}_{-0.14}$, is 0.33\,dex lower than the KCWI mass, $\log(M_{\rm BH}/M_\odot)=7.05\pm0.04\,({\rm stat})\pm0.29\,({\rm scatter})$. Including the 0.2\,dex systematic uncertainty of \texttt{MOSFiT} \citep{Mockler2019}, the two agree within ${\sim}1\sigma$. The light-curve and velocity-dispersion masses are therefore consistent, even though the \texttt{MOSFiT} model does not reproduce the short-timescale structure in the UV light curve (Section~\ref{sec:mosfit}). 

Previous \texttt{MOSFiT} fits gave higher black-hole masses of $M_{\rm BH} \sim 2 \times 10^{7}\,M_\odot$ \citep{Simongini2026} and $\log(M_{\rm BH}/M_\odot) = 7.18^{+0.20}_{-0.22}$, including systematic uncertainties \citep{Aamer2026}, and higher masses for the disrupted star, ${\sim}0.16\,M_\odot$ and $0.41^{+0.19}_{-0.11}\,M_\odot$, respectively, than our $M_\star = 0.066^{+0.010}_{-0.011}\,M_\odot$ (Section~\ref{sec:mosfit}). These differences may come from the adopted priors; for example, \citet{Simongini2026} used a stellar-mass prior with a lower limit of 0.1\,$M_\odot$. Taken at face value, our stellar mass would require the disruption of a brown dwarf, but it could instead reflect a partial disruption of a more massive star or the systematic uncertainty of the model, which is $\pm0.66$\,dex in $M_\star$ \citep{Mockler2019}. Including the \texttt{MOSFiT} systematic uncertainties, the three fits are broadly consistent. Black-hole mass estimates from previous studies span $\log(M_{\rm BH}/M_\odot)=6.69$--$7.45$: $6.87\pm0.31$ \citep{Baldini2026}, $6.92\pm0.55$ \citep{Simongini2026}, 6.69 and $6.98\pm0.46$ \citep{Hammerstein2026}, and $7.45\pm0.29$ \citep{Aamer2026}.

Together, the nuclear position of TDE~2025aarm and the agreement between its \texttt{MOSFiT} black-hole mass and the mass expected from the stellar velocity dispersion of the host indicate that the star was disrupted by the central SMBH of its host. Our astrometry cannot exclude a binary with a separation smaller than 33\,pc, but our data are consistent with a single, central SMBH.

\subsection{Comparison with Other Tidal Disruption Events}
\label{sec:comparison}
\begin{figure*}
    \centering
    \includegraphics[width=\textwidth]{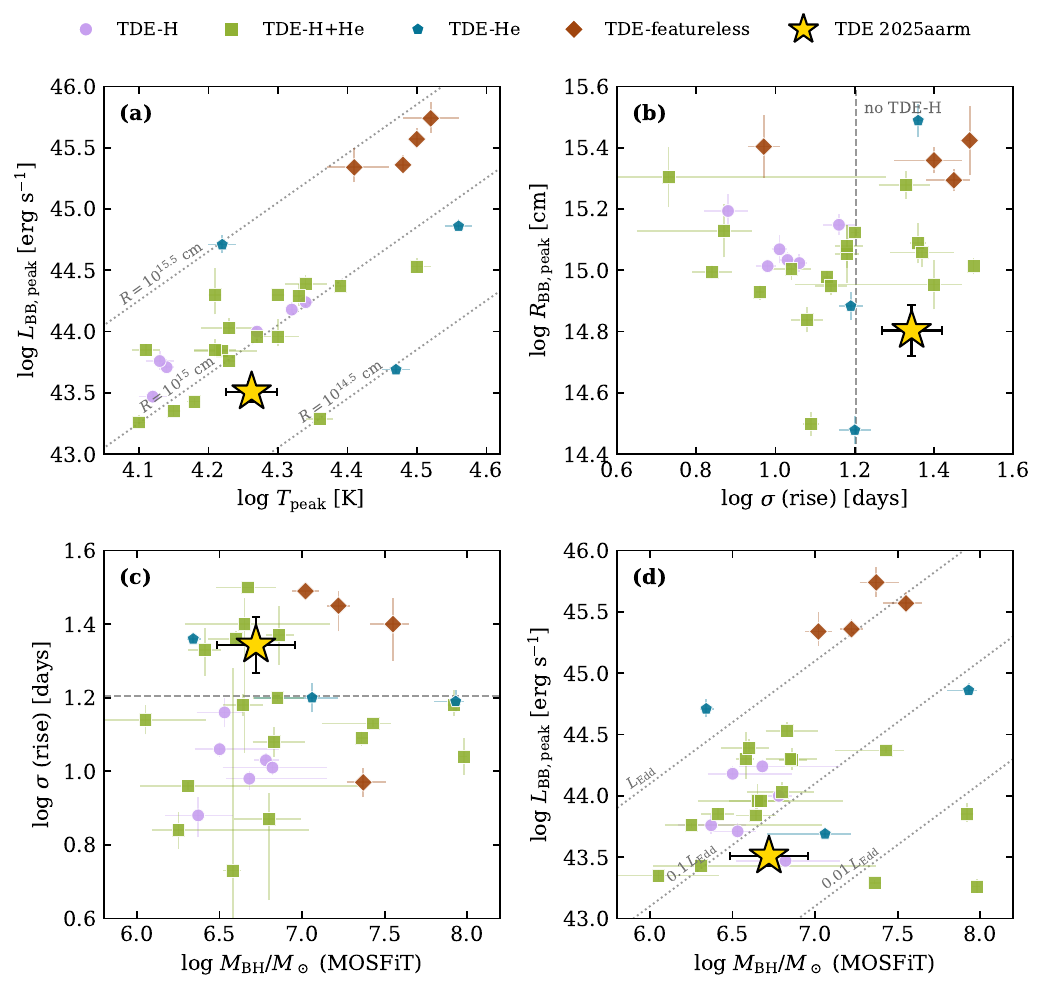}
    \caption{Comparison of TDE~2025aarm with the 30 ZTF-I TDEs of \citet{Hammerstein_2023_TDE}, colored by spectral class. \textbf{(a)}: Peak blackbody luminosity versus peak temperature; dotted lines mark constant blackbody radius. \textbf{(b)}: Peak blackbody radius versus Gaussian rise timescale $\sigma$; the dashed line marks $\sigma = 16$ days, above which \citet{Hammerstein_2023_TDE} only find TDE-H+He events. \textbf{(c)}: Rise timescale versus \texttt{MOSFiT} black-hole mass; the dashed line marks $\sigma = 16$ days. \textbf{(d)}: \texttt{MOSFiT} black-hole mass versus peak luminosity; dotted lines mark constant Eddington ratio. Radii for the comparison sample are computed from their tabulated luminosities and temperatures.}
    \label{fig:comparison}
\end{figure*}

In Figure \ref{fig:comparison}, we compare TDE~2025aarm with the ZTF-I TDEs of \citet{Hammerstein_2023_TDE}, using the light-curve properties measured with their model and our \texttt{MOSFiT} black-hole mass. TDE~2025aarm is typical of the sample in several properties. Its temperature, decay timescale, and black-hole mass all lie close to the sample medians. The typical temperature contrasts with \citet{Aamer2026}, who placed TDE~2025aarm at the hot end of the optical TDE population; as discussed in Section~\ref{sec:blackbody}, our temperatures are well below theirs, and measured in the same way as the sample, TDE~2025aarm is not unusually hot. In other aspects it lies near the edge of the distribution. Only 5 of the 30 TDEs have a lower peak luminosity and only 2 have a smaller blackbody radius, and its rise is slower than that of 22 of the 30. TDE~2025aarm resembles a low-luminosity, compact version of a normal optical TDE. Its proximity likely plays a role in this: at 59\,Mpc it is closer than nearly all of the ZTF-I sample, and events this faint are under-represented in flux-limited surveys \citep{Yao_Yuhan_2023_TDEs}, as also noted by \citet{Aamer2026} from its peak absolute magnitude. 

\citet{Hammerstein_2023_TDE} found that the brightness decay timescale correlates with host-galaxy stellar mass, consistent with the post-peak light curve following the fallback rate. The typical decay timescale and black-hole mass of TDE~2025aarm are consistent with this picture. However, its rise is relatively slow for its mass. Among the TDE-H and TDE-H+He events, \citet{Hammerstein_2023_TDE} found that all TDEs with rise timescales above ${\sim}16$\,days are TDE-H+He, and argued that these events require high-density environments and that their rise is set by the diffusion of photons through the tidal debris rather than by the fallback timescale \citep{vanvelzen_2021_TDEclass}. TDE~2025aarm is an H+He event with N\,\textsc{iii} Bowen emission \citep{Faris2025, Baldini2026}, and its rise timescale of $\sigma = 22$ days lies above this threshold and is longer than those of 10 of the 15 TDEs with \texttt{MOSFiT} masses within 0.3\,dex of its own, which is consistent with this interpretation. \citet{Hammerstein2026} similarly found that the half-maximum rise time of TDE~2025aarm lies at the high end of the sample of \citet{Yao_Yuhan_2023_TDEs}, which they noted may partly reflect its black-hole mass of ${\sim}10^7\,M_\odot$, and connected the persistent broad lines to a more massive outflow with a longer photon-diffusion time. A compact photosphere is consistent with this picture, since the diffusion time through the material of a given mass increases as its radius decreases, and the high densities it implies are also required to produce the Bowen fluorescence lines.

For our \texttt{MOSFiT} mass, the peak blackbody luminosity corresponds to $L_{\rm BB,peak}/L_{\rm Edd}\approx0.05$ and for the KCWI mass the ratio is $\sim0.02$. This is lower than the sample median of 0.18, computed in the same way from the \citet{Hammerstein_2023_TDE} luminosities and \texttt{MOSFiT} masses, and 25 of the 30 TDEs have higher Eddington ratios. Previous studies of TDE~2025aarm also found low Eddington ratios. \citet{Simongini2026} estimated $L_{\rm OUV}/L_{\rm Edd}{\sim}0.01$, \citet{Aamer2026} found ratios of $\lesssim0.01$ for their host-galaxy black-hole masses and up to ${\sim}0.04$ for their \texttt{MOSFiT} mass at the optical peak and during the light-curve bumps (their Table 4), and \citet{Baldini2026} estimated that the X-ray state transitions occurred at ${\sim}0.3$--2\% of the Eddington luminosity. Our lower black-hole mass gives a somewhat higher ratio, but the low UV/optical Eddington ratio of TDE~2025aarm does not depend on the mass estimate. Because single-blackbody fits underestimate the true bolometric luminosity (Section~\ref{sec:blackbody}), the factor of ${\sim}9$ found by \citet{Hammerstein2026} would place TDE~2025aarm closer to ${\sim}0.5\,L_{\rm Edd}$, and the UV/optical luminosity does not by itself constrain the accretion rate onto the black hole. Because the luminosities of the comparison sample were also derived from blackbody fits to the UV and optical photometry, the relative position of TDE~2025aarm in Figure \ref{fig:comparison} is more robust than its absolute Eddington ratio. TDE~2025aarm is underluminous for its black-hole mass when compared with the ZTF-I TDEs measured in the same way.

\subsection{Origin of the Infrared Emission}
\label{sec:infraredemission}

\citet{Hammerstein2026} found that a power law fitted to the UV--optical
continuum of TDE\,2025aarm, $f_\lambda\propto\lambda^{-3.08}$, approximately
matches the observed NIRES spectrum at $-20$\,d when extrapolated to the
NIR. They interpreted the shape of the FUV--NIR SED as evidence for
reprocessing in an outflow. An NIR excess with a similar spectral slope
was reported for the off-nuclear TDE 2025abcr from \textit{JWST}
observations and was likewise interpreted as a possible signature of
reprocessing \citep{2026arXiv260416093P}. For TDE 2025aarm, however, 
the extent to which host-galaxy light contributes to the pre-peak
NIRES continuum presented by \citet{Hammerstein2026} is unclear.

At $+0$ and $+38$\,d, we find that the host-subtracted NIR spectra are
consistent with the UV--optical blackbody. Because the host galaxy is
much brighter than the TDE in the NIR, we use stellar absorption
features to constrain the host contribution in a joint fit that allows
for differences in slit throughput and spectral calibration. As a check
independent of the stellar population modeling, we measure a change of
only $2.3\pm1.7\%$ in the TDE contribution in the $K$-band CO region
between the two epochs, consistent with the change predicted by the
blackbody model (Appendix~\ref{sec:nires_host_subtraction}).

If the pre-peak NIR excess was intrinsic to the TDE, its absence at
optical peak and at $+38$\,d would be consistent with a decline in the
contribution of outflow reprocessing to the NIR emission.

By +96 d, the host-subtracted NIRES spectrum rises above the blackbody beyond approximately 1.7~$\mu$m (Figure \ref{fig:sed}). The
change is supported by the model-independent comparison: the +96 d spectrum contains $11\pm2\%$ more TDE K-band
light than the +0 d spectrum (Appendix \ref{sec:nires_host_subtraction}). A cool blackbody describes the late-time excess with
$T_{\rm d}=560^{+21}_{-19}$~K and $\log(L_{\rm d}/{\rm erg\,s^{-1}})=43.03^{+0.12}_{-0.13}$ (Table~\ref{tab:nir_basti}).

If the $+96$ d NIR excess is a dust echo, it suggests pre-existing circumnuclear dust heated by the TDE. For large, blackbody-like grains illuminated by a flare with $L\sim3\times10^{43}$--$10^{44}$~erg~s$^{-1}$, the fitted temperature of ${\sim}560$\,K corresponds to a distance of roughly 0.1--0.2~pc. Dust on the near side, offset from our direct line of sight, could produce an echo this early. The inferred $L_{\rm d}\sim10^{43}$~erg~s$^{-1}$ suggests that an appreciable fraction of the flare radiation was intercepted, unless the illuminating luminosity was substantially higher than inferred from the UV--optical analysis. These inferences are model-dependent, and NIRES samples only the short-wavelength side of the dust component's SED, and contemporaneous UV data are unavailable. Later near- and mid-IR observations could confirm the presence of a dust echo and constrain its properties.

\subsection{UV/Optical Emission}
\label{sec:emission_origin}

The two models introduced in Section~\ref{sec:introduction}, accretion and shocks between the debris streams, may both contribute to the optical/UV emission, and either can shape the photosphere we observe. Our blackbody and H$\alpha$ measurements mainly constrain the photosphere and the presence of an outflow. We discuss what they show (Sections~\ref{sec:photosphere} and~\ref{sec:halphaline}) and then what they imply for the roles of each model in powering the emission (Section~\ref{sec:power_emission}).

\subsubsection{Photosphere}
\label{sec:photosphere}
The blackbody luminosity of TDE~2025aarm is highest before optical peak, $(3.1$--$4.6)\times10^{43}$\,erg\,s$^{-1}$ between $-28$ and $-18$\,d, when the photosphere is also hottest (${\sim}$22,500--25,000\,K) and compact ($\sim4\times10^{14}$\,cm; Figure~\ref{fig:bb}). The highest value, at $-21$\,d, is only ${\sim}25\%$ above the neighboring epochs and coincides with the UV bump identified by \citet{Aamer2026} near $-20$\,d, which the \texttt{MOSFiT} model also does not reproduce (Section~\ref{sec:mosfit}). Unlike \citet{Aamer2026}, we find no temperature increase larger than ${\sim}1000$\,K during this or the later bumps. From $-18$ to $+12$\,d the photosphere cools to $\sim18{,}000$\,K and expands to $6.2\times10^{14}$\,cm, so the optical bands continue to brighten while the luminosity declines. The optical peak occurs after the luminosity maximum by $\gtrsim20$\,d, as found by \citet{Hammerstein2026}. \citet{Hammerstein2026} noted that this pre-peak cooling and lag are predicted by wind-reprocessing models, in which they reflect the time needed to build up the reprocessing layer \citep{2026ApJ..1005L...6M}, but that pre-peak cooling is also expected when shock-heated debris expands \citep{steinberg_and_stone_2024}. They favored reprocessing because a fast outflow is already present before optical peak, whereas the shock model of \citet{steinberg_and_stone_2024} predicts outflows only after peak. At optical peak and beyond, the NIR emission also follows the Rayleigh--Jeans tail of the UV--optical blackbody (Section~\ref{sec:sed_analysis}), with no shallower continuum of the kind that reprocessing through a dense, extended outflow can produce \citep{Roth_2016_TDEs, Lu_Wenbin_2020}. This does not rule out reprocessing, which does not always produce such an excess or could weaken over time, but it shows that a single blackbody reasonably describes the UV through NIR emission at these epochs.

After $+12$\,d the temperature remains at 17,000--18,000\,K while the radius declines to $3.6\times10^{14}$\,cm by $+69$\,d. At constant temperature $R\propto L^{1/2}$, and the factor of 1.7 decrease in radius matches the factor of ${\sim}3$ decline in luminosity. Our DECam photometry shows that this decline in radius and luminosity continues to at least $+125$\,d. In reprocessing models, a photosphere that declines at roughly a constant temperature is expected as the outflow becomes optically thin \citep{metzger16_reprocessing, Roth_2016_TDEs}. In the shock-powered model, the same behavior can arise from an inward shift of the shocks as the debris settles onto less eccentric orbits \citep{Piran_etal_2015}. For the black hole and stellar masses inferred by \texttt{MOSFiT} here, for our KCWI mass, and by \citet{Simongini2026} and \citet{Aamer2026}, the shock model predicts emission radii of ${\sim}(3$--$8)\times10^{14}$\,cm, temperatures of ${\sim}(1.4$--$2.2)\times10^4$\,K, and peak luminosities of ${\sim}(1$--$4)\times10^{43}$\,erg\,s$^{-1}$ \citep{Piran_etal_2015}, comparable to our measurements. The blackbody evolution therefore does not distinguish between the two models.

\subsubsection{H$\alpha$ Line}
\label{sec:halphaline}
The H$\alpha$ line for TDE~2025aarm has a peak blueshifted by ${\sim}$(4--5)$\times 10^3$\,km\,s$^{-1}$ from our first spectrum at $-28$\,d through optical peak, a half-maximum centroid blueshifted by much less (up to ${\sim}1.7 \times 10^3$\,km\,s$^{-1}$), and an extended red wing (Figures~\ref{fig:spectral_evo} and~\ref{fig:halpha}). In an expanding outflow that is optically thick to electron scattering, the outflow kinematics produce a blueshifted emission peak with an asymmetric red wing, the scattering off hot electrons can broaden the line by ${\sim}10^4$\,km\,s$^{-1}$, and the line can narrow over time because the density drops rather than the velocity \citep{Roth2018}. \citet{Baldini2026} attributed the asymmetric pre-peak H$\alpha$ profiles of the TDE to such an outflow. Our measurements extend this to $+119$\,d. The FWHM stays near $17 \times 10^3$\,km\,s$^{-1}$ from $+29$ to $+70$\,d and then falls to ${\sim}10 \times 10^3$\,km\,s$^{-1}$ by $+110$\,d, the largest change we measure (${\sim}9\sigma$). The peak blueshift is also smaller after $+13$\,d, with values near rest at $+29$ and $+70$\,d, although it does not decrease steadily and the shift of the centroid is only marginally significant. The narrowing in particular is consistent with an outflow that becomes less optically thick at later times, and with the fading of the broad lines by $+114$\,d noted by \citet{Hammerstein2026}. The line widths themselves do not distinguish between the models, as the shock model predicts widths of ${\sim}$(14--17)$\times 10^3$\,km\,s$^{-1}$ for the masses above \citep{Piran_etal_2015}, comparable to what we measure. The blueshifted peak with an extended red wing, together with the late-time narrowing, is what points to an outflow.

This interpretation is not unique. \citet{Aamer2026} find excess emission on both sides of H$\alpha$ rather than a smooth red wing in their higher S/N X-Shooter spectra, and model it with a disk-like component from ${\sim}{+}20$\,d. We describe the full profile with a sum of three Gaussians only to measure its shape, so our fits cannot tell a single asymmetric line from an outflow apart from a line with an additional disk-like component. The widths and velocities alone also cannot distinguish between bulk gas motion, electron scattering, and geometric effects. The red shoulder at $+70$\,d has been attributed to \ion{He}{1}\,$\lambda6678$ \citep{Simongini2026}, to electron-scattering wings \citep{Baldini2026}, and to the disk-like component \citep{Aamer2026}. \ion{He}{1}\,$\lambda6678$ would lie at $\sim+5300$\,km\,s$^{-1}$, within the red wing, so our measurements describe the blended profile and cannot distinguish between these interpretations.

The late-time narrowing and decreasing blueshift of H$\alpha$ coincide with the softening of the X-ray spectrum after ${\sim}{+}70$\,d \citep{Baldini2026}. The X-ray luminosity also peaks ${\sim}4$ months after optical maximum \citep{Baldini2026, Aamer2026}. This line evolution and X-ray delay are consistent with the predictions of \citet{metzger16_reprocessing}, in which X-rays from the inner accretion flow escape at late times as the density of the reprocessing outflow decreases. As the density drops, electron scattering broadens the line less, so the line narrows and becomes more symmetric \citep{Roth2018}, and the photosphere moves inward, as our blackbody radius does after $+12$\,d at a nearly constant temperature (Section~\ref{sec:blackbody}). \citet{Hammerstein2026} similarly suggested that the photosphere of TDE~2025aarm had thinned enough by this time to let X-rays emerge. \citet{Simongini2026} instead attributed the late X-ray rise to the delayed formation of an accretion disk. Our spectra around this time are separated by 21--30\,d, so we cannot tell whether the line changes happened at the same time as the X-ray changes, and our data do not distinguish between these two explanations.

\citet{Aamer2026} identify a narrow absorption feature at ${\sim}{-}3900$\,km\,s$^{-1}$ in H$\alpha$, H$\beta$, and possibly H$\gamma$ in their X-Shooter spectra, and interpret its presence at a common velocity across the Balmer lines as additional evidence for outflowing material. We do not see a clear absorption feature at this velocity in our Kast or SALT spectra or in the host-galaxy template used for our host subtraction (Figure~\ref{fig:balmer}; Appendix~\ref{sec:tables_figs}). Because the width and strength of the feature are not reported and our spectra have a lower resolution than X-Shooter, we cannot determine whether the feature should be detectable in our data, and we do not use it in our analysis. This does not argue against the presence of an outflow in TDE~2025aarm: broad UV absorption lines blueshifted by ${\sim}10{,}000$\,km\,s$^{-1}$ are detected in the pre-peak \textit{HST} spectrum \citep{Hammerstein2026}, and the blueshifted H$\alpha$ peak and extended red wing we measure (Section~\ref{sec:spectral}) are consistent with line formation in an optically thick outflow \citep{Roth2018}.

\subsubsection{Powering the Emission}
\label{sec:power_emission}

Sections~\ref{sec:photosphere} and \ref{sec:halphaline} show that an optically thick outflow is present from our first spectrum at $-28$\,d, about a month before optical maximum and while the UV/optical luminosity was near its maximum, that the photosphere expands and then recedes at a nearly constant temperature without temperature jumps during the light-curve bumps, and that H$\alpha$ narrows as the X-ray spectrum softens after ${\sim}{+}70$\,d.  

These observations fit naturally into reprocessing models, in which an optically thick outflow absorbs high-energy emission from the accretion flow and re-emits it in the optical and UV \citep{metzger16_reprocessing, Dai_etal_2018, Roth2018}. In this picture, the early outflow sets the photosphere, the photosphere recedes and the line narrows as the outflow becomes less optically thick, and X-rays escape at late times (Section~\ref{sec:halphaline}). The post-peak absence of an NIR excess does not argue against reprocessing, since such an excess is not strictly required \citep{Roth_2016_TDEs}. Finally, the \texttt{MOSFiT} \texttt{tde} model, which reprocesses a fallback-powered luminosity through a photosphere, does not reproduce the UV during the pre-peak maximum or after ${\sim}40$\,d (Section~\ref{sec:mosfit}). This has also been found in other events. \citet{Mockler2019} noted that this single-component model does not describe TDEs whose light curves deviate from a single peak followed by a smooth decline, such as the late-time flattening of ASASSN-14li and ASASSN-15oi, which they attributed to emission from an accretion disk. \citet{Zhong2025} showed that the models assuming a single disruption on a parabolic orbit cannot fit TDEs that rebrighten. In TDE~2025aarm the two deviations likely have different causes. The pre-peak UV maximum is a short-timescale feature that a smooth fallback rate cannot produce, and may point to an additional source of emission at early times, such as the stream collisions proposed by \citet{Aamer2026}. At late times, the model ties the photospheric radius to the luminosity as $R_{\rm ph} \propto L^{l}$, so its temperature scales as $T \propto L^{(1-2l)/4}$. For our best-fit $l=0.86\pm0.05$, the model temperature rises as the luminosity declines \citep{Mockler2019}, and the model predicts more UV emission than observed. Our blackbody fits instead show a photosphere that recedes at nearly constant temperature.

The same observations are, however, also broadly consistent with shock-powered emission. An outflow like this can also be launched by stream collisions, which then reprocess the emission from the accretion flow \citep{Lu_Wenbin_2020}. In the shock-powered model of \citet{Piran_etal_2015}, the optical emission is the heat dissipated by the shocks themselves, and as shown above, the blackbody parameters and line widths of TDE~2025aarm are consistent with that model as well. The early outflow is in tension with the shock model of \citet{steinberg_and_stone_2024}, in which the outflow develops only after peak, but this does not rule out shocks in general. Previous studies of TDE~2025aarm have used more specific signatures to argue for emission from stream collisions. \citet{Simongini2026} interpreted an early temperature peak followed by a second rise at $+37$\,d as circularization shocks followed by delayed disk formation, and \citet{Aamer2026} suggested that the light-curve bumps, during which they find temperature increases of 5,000--10,000\,K, are powered by episodes of enhanced stream collisions. We find a similar early temperature maximum, but no second rise, temperatures a factor of ${\sim}4$ lower than those of \citet{Aamer2026}, and no increases larger than ${\sim}1000$\,K during the bumps (Section~\ref{sec:blackbody}). The pre-peak UV maximum that \texttt{MOSFiT} cannot reproduce may, however, point to an additional source of emission at early times, such as the stream collisions proposed by \citet{Aamer2026}.

Table~\ref{tab:models} summarizes the observables that differ between the two pictures and what we find for TDE~2025aarm. Several of these observables are predicted by both pictures, but the two that we can test and that differ between them, an outflow before optical peak and smooth temperatures during the light-curve bumps, both match the reprocessing picture. The outflow tells us that a reprocessing layer is present, but not whether accretion or shocks supply its energy. The two pictures differ most at the earliest times, before an outflow could have formed in shock models, and during the late-time transition, when reprocessing models predict that X-rays escape as the outflow thins, and these are the periods where our coverage is most limited. 

In summary, the evolution of TDE~2025aarm is consistent with an optically thick outflow that expanded until shortly after optical maximum and then became less optically thick, with the late-time changes in H$\alpha$ coinciding with the emergence and softening of the X-rays \citep{Baldini2026}. This supports a reprocessing layer around and after optical maximum. Accretion and stream collisions are not mutually exclusive, and both may contribute to the emission, possibly with relative importance that changes before and after optical maximum \citep{Simongini2026, Aamer2026}. Our UV and optical data do not determine their relative contributions.

\begin{table*}[t]
\centering
\caption{Observables that distinguish reprocessed and shock-powered emission.}
\label{tab:models}
\footnotesize
\begin{tabular}{lccr}
\hline\hline
Observable & Reprocessing & Shocks & TDE~2025aarm \\
\hline
Outflow before optical peak & Yes$^{a}$ & After peak$^{b}$ & Yes \\
Temperature during photometry bumps & Smooth & Jumps$^{c}$ & Smooth \\
NIR continuum & Can exceed RJ tail$^{d}$ & Blackbody & Blackbody \\
H$\alpha$ narrowing vs.\ X-rays & Together & Not linked$^{e}$ & Unclear$^{f}$ \\
Earliest UV ($<-28$\,d) & Outflow present & No outflow$^{b}$ & No data \\
\hline
\end{tabular}
\tablecomments{
$^{a}$\citet{Hammerstein2026}.
$^{b}$\citet{steinberg_and_stone_2024}; stream collisions can also launch outflows before optical peak \citep{Lu_Wenbin_2020}.
$^{c}$Proposed by \citet{Aamer2026} and \citet{Simongini2026}.
$^{d}$\citet{Roth_2016_TDEs}, \citet{Lu_Wenbin_2020}, \citet{2026arXiv260416093P}; not required.
$^{e}$Late X-rays from delayed disk formation \citep{Simongini2026}.
$^{f}$Spectra too sparse at $+70$--$100$\,d.
Other reprocessing predictions from \citet{metzger16_reprocessing} and \citet{Roth2018}.
}
\end{table*}

Two observations could separate the two pictures in future events. First, UV photometry and spectroscopy within the first one to two weeks after discovery would show whether an outflow is already present when the emission begins, which tests shock models that predict outflows only after peak \citep{steinberg_and_stone_2024}, and would trace the earliest temperature evolution. For TDE~2025aarm, this period corresponds to the month between its discovery at $-58$\,d and our first spectrum at $-28$\,d. Second, densely sampled optical spectroscopy and X-ray monitoring during the late-time transition would show whether the narrowing of the broad lines and the emergence of soft X-rays happen together, as expected if the outflow thins \citep{metzger16_reprocessing}, or whether the X-rays instead rise with the delayed formation of an accretion disk.


\section{Conclusion}
\label{sec:conclusion}

We have presented UV, optical, and NIR observations of TDE~2025aarm, one of the nearest TDEs discovered to date, and used them to test whether its UV/optical emission is reprocessed by an optically thick outflow or powered by shocks. Our data include DECam $griz$ photometry to $+125$\,d, nine Kast and two SALT optical spectra from $-28$ to $+119$\,d, three Keck/NIRES NIR spectra, and Keck/KCWI IFU spectroscopy of the host galaxy. Broad H and He emission in both the optical and NIR spectra confirms TDE~2025aarm as a TDE-H+He.

\begin{enumerate}
    
    \item \textbf{Location.} The position of TDE~2025aarm in the DECam difference images is consistent with the host nucleus, with a 95\% upper limit on the offset of $0\farcs12$, or 33\,pc, a tighter constraint than previous measurements.

    \item \textbf{Host galaxy.} The host is an early-type galaxy with typical luminosity-weighted stellar ages of ${\sim}5$--6\,Gyr and clear, ordered rotation. Both the KCWI and NIRES spectra show a younger, higher-metallicity population in the nucleus, which suggests that the host underwent central rejuvenation.

    \item \textbf{Black-hole mass.} \texttt{MOSFiT} modeling of the light curve gives $\log(M_{\rm BH}/M_\odot)=6.72^{+0.12}_{-0.14}$, consistent within ${\sim}1\sigma$ with $\log(M_{\rm BH}/M_\odot)=7.05\pm0.29$ from the KCWI stellar velocity dispersion. 

    \item \textbf{Comparison with other TDEs.} Measured in the same way as the ZTF-I sample, TDE~2025aarm has a typical temperature and decay timescale, but one of the lowest peak luminosities, one of the smallest blackbody radii, a relatively slow rise, and a low UV/optical Eddington ratio. 

    \item \textbf{Near-infrared emission.} After removing the host galaxy, the NIR emission at peak and $+38$~d follows the Rayleigh--Jeans tail of the UV--optical blackbody, with no excess. At $+96$~d we find excess emission beyond 1.7\,$\mu$m that may come from a dust echo of temperature ${\sim}$560\,K.

    \item \textbf{Photosphere and H$\alpha$.} The photosphere is hot and compact before optical maximum, expands to $6.2\times10^{14}$\,cm at $+12$\,d and then recedes at nearly constant temperature through at least $+125$\,d. During the light-curve bumps our blackbody temperatures rise by less than ${\sim}1000$\,K, in contrast to the 5,000--10,000\,K increases reported by \citet{Aamer2026}, and we do not find the second temperature rise reported by \citet{Simongini2026}. H$\alpha$ is broad, with a blueshifted peak and an extended red wing from our first spectrum at $-28$\,d. After $+70$\,d its width narrows to ${\sim}10 \times 10^3$\,km\,s$^{-1}$, around the time the X-rays soften and brighten \citep{Baldini2026}. We do not detect the narrow absorption at $-3900$\,km\,s$^{-1}$ reported by \citet{Aamer2026}.

\end{enumerate}

The blackbody properties and line-widths of TDE~2025aarm are consistent with both reprocessed and shock-powered emission. These mechanisms are not mutually exclusive, however: stream collisions can launch an outflow that then reprocesses the emission \citep{Lu_Wenbin_2020}, and their relative importance may change before and after optical maximum. However, the outflow is already present before optical maximum, which is in tension with shock models in which it forms only after peak \citep{steinberg_and_stone_2024}, and the temperatures do not show the increases previously attributed to stream collisions. Together, these results indicate an optically thick outflow that is present before optical peak and becomes less optically thick afterward, as expected for a reprocessing layer.

For TDE~2025aarm, two periods were not covered well enough to separate the two mechanisms (Table~\ref{tab:models}). Before $-28$\,d we have no UV photometry or spectra, so we cannot tell whether an outflow was present when the emission began or how hot the earliest photosphere was. Around $+70$--$100$\,d, our spectra are spaced by ${\sim}$10--30\,d, too sparse to show whether the narrowing of H$\alpha$ happened together with the softening and brightening of the X-rays. For nearby TDEs, UV photometry and spectroscopy from the first one to two weeks after discovery, together with spectroscopy every few days coordinated with X-ray monitoring during the late-time transition, would directly test how accretion and stream collisions combine to power their optical emission.


\begin{acknowledgments}

\end{acknowledgments}

The UCSC team is supported in part by NASA grants 80NSSC22K1518, 80NSSC23K0301 and 80NSSC24K1411; and a fellowship from the David and Lucile Packard Foundation to R.J.F.
K.C.P.\ acknowledges funding from the Gordon and Betty Moore Foundation through Grant GBMF13917 to UC Santa Cruz. 
V.F.B.\ and A.E.A.\ acknowledge support from the National Science Foundation (NSF) under Grant Number AAG-2206165. 
C.T.M.\ thanks the LSST-DA Data Science Fellowship Program, which is funded by LSST-DA, the Brinson Foundation, the WoodNext Foundation, the Research Corporation for Science Advancement Foundation, and Kevin Wells; his participation in the program has benefited this work.
K.W.D.\ is supported in part by a University of California President’s Pre-Professoriate Fellowship (PPPF).
Transient research at Rutgers University is supported in part by NSF award 2407567.
J.K.\ is supported in part by the National Science Foundation Graduate Research Fellowship under Grant No.\ DGE-2240310.
H.S.\ acknowledges partial salary support from a Moore Foundation Postdoctoral Fellowship Grant to Rutgers University.
C.A.V.\ acknowledges support from a SECIHTI fellowship. 
Parts of this research were supported by the Australian Research Council Discovery Early Career Researcher Award (DECRA) through project number DE230101069.
M.S.\ thanks the LSST-DA Data Science Fellowship Program, which is funded by LSST-DA, the Brinson Foundation, the WoodNext Foundation, the Research Corporation for Science Advancement Foundation, and Kevin Wells; her participation in the program has benefited this work.
M.E.V.\ would like to acknowledge support from NSF grant AST-2307375. 

The Young Supernova Experiment (YSE) and its research infrastructure is supported by the European Research Council under the European Union's Horizon 2020 research and innovation programme (ERC Grant Agreement 101002652, PI K.\ Mandel), the Heising-Simons Foundation (2018-0913, PI R.\ Foley; 2018-0911, PI R.\ Margutti), NASA (NNG17PX03C, PI R.\ Foley), NSF (AST-1720756, AST-1815935, PI R.\ Foley; AST-1909796, AST-1944985, PI R.\ Margutti), the David \& Lucille Packard Foundation (PI R.\ Foley), VILLUM FONDEN (project 16599, PI J.\ Hjorth), and the Center for AstroPhysical Surveys (CAPS) at the National Center for Supercomputing Applications (NCSA) and the University of Illinois Urbana-Champaign.

Pan-STARRS is a project of the Institute for Astronomy of the University of Hawaii, and is supported by the NASA SSO Near Earth Observation Program under grants 80NSSC18K0971, NNX14AM74G, NNX12AR65G, NNX13AQ47G, NNX08AR22G, 80NSSC21K1572, and by the State of Hawaii.  The Pan-STARRS1 Surveys (PS1) and the PS1 public science archive have been made possible through contributions by the Institute for Astronomy, the University of Hawaii, the Pan-STARRS Project Office, the Max-Planck Society and its participating institutes, the Max Planck Institute for Astronomy, Heidelberg and the Max Planck Institute for Extraterrestrial Physics, Garching, The Johns Hopkins University, Durham University, the University of Edinburgh, the Queen's University Belfast, the Harvard-Smithsonian Center for Astrophysics, the Las Cumbres Observatory Global Telescope Network Incorporated, the National Central University of Taiwan, STScI, NASA under grant NNX08AR22G issued through the Planetary Science Division of the NASA Science Mission Directorate, NSF grant AST-1238877, the University of Maryland, Eotvos Lorand University (ELTE), the Los Alamos National Laboratory, and the Gordon and Betty Moore Foundation.

We acknowledge the use of public data from the \textit{Swift} data archive.

This project used data obtained with the Dark Energy Camera (DECam), which was constructed by the Dark Energy Survey (DES) collaboration. Funding for the DES Projects has been provided by the US Department of Energy, the U.S.\ National Science Foundation, the Ministry of Science and Education of Spain, the Science and Technology Facilities Council of the United Kingdom, the Higher Education Funding Council for England, the National Center for Supercomputing Applications at the University of Illinois at Urbana-Champaign, the Kavli Institute for Cosmological Physics at the University of Chicago, Center for Cosmology and Astro-Particle Physics at the Ohio State University, the Mitchell Institute for Fundamental Physics and Astronomy at Texas A\&M University, Financiadora de Estudos e Projetos, Fundação Carlos Chagas Filho de Amparo à Pesquisa do Estado do Rio de Janeiro, Conselho Nacional de Desenvolvimento Científico e Tecnológico and the Ministério da Ciência, Tecnologia e Inovação, the Deutsche Forschungsgemeinschaft and the Collaborating Institutions in the Dark Energy Survey.

The Collaborating Institutions are Argonne National Laboratory, the University of California at Santa Cruz, the University of Cambridge, Centro de Investigaciones Enérgeticas, Medioambientales y Tecnológicas–Madrid, the University of Chicago, University College London, the DES-Brazil Consortium, the University of Edinburgh, the Eidgenössische Technische Hochschule (ETH) Zürich, Fermi National Accelerator Laboratory, the University of Illinois at Urbana-Champaign, the Institut de Ciències de l’Espai (IEEC/CSIC), the Institut de Física d’Altes Energies, Lawrence Berkeley National Laboratory, the Ludwig-Maximilians Universität München and the associated Excellence Cluster Universe, the University of Michigan, NSF NOIRLab, the University of Nottingham, the Ohio State University, the OzDES Membership Consortium, the University of Pennsylvania, the University of Portsmouth, SLAC National Accelerator Laboratory, Stanford University, the University of Sussex, and Texas A\&M University.

Based on observations at NSF Cerro Tololo Inter-American Observatory, NSF NOIRLab (NOIRLab Prop.\ ID 2024B-763968; PI: PI G.\ Narayan and A.\ Rest), which is managed by the Association of Universities for Research in Astronomy (AURA) under a cooperative agreement with the U.S.\ National Science Foundation.

Some of the data presented herein were obtained at Keck Observatory, which is a private 501(c)3 non-profit organization operated as a scientific partnership among the California Institute of Technology, the University of California, and the National Aeronautics and Space Administration. The Observatory was made possible by the generous financial support of the W.\ M.\ Keck Foundation.
The authors wish to recognize and acknowledge the very significant cultural role and reverence that the summit of Maunakea has always had within the indigenous Hawaiian community.  We are most fortunate to have the opportunity to conduct observations from this mountain.

A major upgrade of the Kast spectrograph on the Shane 3~m telescope at Lick Observatory was made possible through generous gifts from the Heising-Simons Foundation as well as William and Marina Kast. Research at Lick Observatory is partially supported by a generous gift from Google.

The SALT data presented here were taken with Rutgers University program 2025-1-MLT-001 (PI: Jha).

Based on observations obtained with the Samuel Oschin Telescope 48-inch and the 60-inch Telescope at the Palomar Observatory as part of the Zwicky Transient Facility project. ZTF is supported by the National Science Foundation under Grant Nos.\ AST-1440341, AST-2034437, and a collaboration including Caltech, IPAC, the Weizmann Institute for Science, the Oskar Klein Center at Stockholm University, the University of Maryland, the University of Washington, Deutsches Elektronen-Synchrotron and Humboldt University, the TANGO Consortium of Taiwan, the University of Wisconsin at Milwaukee, Trinity College Dublin, Lawrence Livermore National Laboratories, and IN2P3, France. Operations are conducted by COO, IPAC, and UW.

YSE-PZ was developed by the UC Santa Cruz Transients Team, supported in part by NASA grants NNG17PX03C, 80NSSC19K1386, and 80NSSC20K0953; NSF grants AST--1518052, AST--1815935, and AST--1911206; the Gordon \& Betty Moore Foundation; the Heising-Simons Foundation; a fellowship from the David and Lucile Packard Foundation to R.\ J.\ Foley; Gordon and Betty Moore Foundation postdoctoral fellowships and a NASA Einstein fellowship, as administered through the NASA Hubble Fellowship program and grant HST-HF2-51462.001, to D.\ O.\ Jones; and a National Science Foundation Graduate Research Fellowship, administered through grant No.\ DGE-1339067, to D.\ A.\ Coulter.

This research has made use of the SVO Filter Profile Service ``Carlos Rodrigo'', funded by MCIN/AEI/10.13039/501100011033/ through grant PID2023-146210NB-I00.

OpenAI's GPT-5.6 Luna was used for text editing and LaTeX formatting. 


\bibliography{references_1,references_2,references_3, references_Patra_10312026, references_combined}

\begin{thebibliography}{}
\expandafter\ifx\csname natexlab\endcsname\relax\def\natexlab#1{#1}\fi
\providecommand{\url}[1]{\href{#1}{#1}}
\providecommand{\dodoi}[1]{doi:~\href{http://doi.org/#1}{\nolinkurl{#1}}}
\providecommand{\doeprint}[1]{\href{http://ascl.net/#1}{\nolinkurl{http://ascl.net/#1}}}
\providecommand{\doarXiv}[1]{\href{https://arxiv.org/abs/#1}{\nolinkurl{https://arxiv.org/abs/#1}}}

\bibitem[{A. {Aamer} {et~al.}(2026){Aamer}, {Alexander}, {Angus},
  {Charalampopoulos}, {Newsome}, {Arcavi}, {Leloudas}, {Nicholl}, {Andrews},
  {Auchettl}, {de Boer}, {Bostroem}, {Cai}, {Chambers}, {Christy}, {Faris},
  {Franz}, {Gomez}, {Gonz{\'a}lez-Ba{\~n}uelos}, {Gromadzki}, {Groot},
  {Guti{\'e}rrez}, {Hsu}, {Huber}, {Killestein}, {Lin}, {Lowe}, {Lundqvist},
  {Magill}, {Mattila}, {Onori}, {Paek}, {Pearson}, {Pursiainen}, {Pyykkinen},
  {Ransome}, {Romagnoli}, {Shi}, {Shrestha}, {Smith}, {Stritzinger},
  {Subrayan}, {Wainscoat}, {Wang}, {de Wet}, \& {Wichern}}]{Aamer2026}
{Aamer}, A., {Alexander}, K.~D., {Angus}, C.~R., {et~al.} 2026,
  \bibinfo{title}{{Aarmed with Data: Bumps, Outflows, and Disk-like Emission in
  TDE 2025aarm},} arXiv e-prints, arXiv:2609.09725,
  \dodoi{10.48550/arXiv.2609.09725}

\bibitem[{I. {Arcavi} {et~al.}(2014){Arcavi}, {Gal-Yam}, {Sullivan}, {Pan},
  {Cenko}, {Horesh}, {Ofek}, {De Cia}, {Yan}, {Yang}, {Howell}, {Tal},
  {Kulkarni}, {Tendulkar}, {Tang}, {Xu}, {Sternberg}, {Cohen}, {Bloom},
  {Nugent}, {Kasliwal}, {Perley}, {Quimby}, {Miller}, {Theissen}, \&
  {Laher}}]{Arcavi_2014}
{Arcavi}, I., {Gal-Yam}, A., {Sullivan}, M., {et~al.} 2014, \bibinfo{title}{{A
  Continuum of H- to He-rich Tidal Disruption Candidates With a Preference for
  E+A Galaxies},} \apj, 793, 38, \dodoi{10.1088/0004-637X/793/1/38}

\bibitem[{P. {Baldini} {et~al.}(2026){Baldini}, {Rau}, {Merloni}, {Somalwar},
  {Brennan}, {Kyritsis}, {Wichern}, {Boorman}, {Charalampopoulos}, {Dai},
  {Jaisawal}, {Jin}, {Lian}, \& {Nandra}}]{Baldini2026}
{Baldini}, P., {Rau}, A., {Merloni}, A., {et~al.} 2026,
  \bibinfo{title}{{Low-hard to high-soft spectral state transitions in the
  faintest early-X-ray-detected optical tidal disruption event TDE 2025aarm},}
  arXiv e-prints, arXiv:2607.09850, \dodoi{10.48550/arXiv.2607.09850}

\bibitem[{E.~C. {Bellm} {et~al.}(2019){Bellm}, {Kulkarni}, {Graham}, {Dekany},
  {Smith}, {Riddle}, {Masci}, {Helou}, {Prince}, {Adams}, {Barbarino},
  {Barlow}, {Bauer}, {Beck}, {Belicki}, {Biswas}, {Blagorodnova}, {Bodewits},
  {Bolin}, {Brinnel}, {Brooke}, {Bue}, {Bulla}, {Burruss}, {Cenko}, {Chang},
  {Connolly}, {Coughlin}, {Cromer}, {Cunningham}, {De}, {Delacroix}, {Desai},
  {Duev}, {Eadie}, {Farnham}, {Feeney}, {Feindt}, {Flynn}, {Franckowiak},
  {Frederick}, {Fremling}, {Gal-Yam}, {Gezari}, {Giomi}, {Goldstein},
  {Golkhou}, {Goobar}, {Groom}, {Hacopians}, {Hale}, {Henning}, {Ho}, {Hover},
  {Howell}, {Hung}, {Huppenkothen}, {Imel}, {Ip}, {Ivezi{\'c}}, {Jackson},
  {Jones}, {Juric}, {Kasliwal}, {Kaspi}, {Kaye}, {Kelley}, {Kowalski},
  {Kramer}, {Kupfer}, {Landry}, {Laher}, {Lee}, {Lin}, {Lin}, {Lunnan},
  {Giomi}, {Mahabal}, {Mao}, {Miller}, {Monkewitz}, {Murphy}, {Ngeow},
  {Nordin}, {Nugent}, {Ofek}, {Patterson}, {Penprase}, {Porter}, {Rauch},
  {Rebbapragada}, {Reiley}, {Rigault}, {Rodriguez}, {van Roestel}, {Rusholme},
  {van Santen}, {Schulze}, {Shupe}, {Singer}, {Soumagnac}, {Stein}, {Surace},
  {Sollerman}, {Szkody}, {Taddia}, {Terek}, {Van Sistine}, {van Velzen},
  {Vestrand}, {Walters}, {Ward}, {Ye}, {Yu}, {Yan}, \&
  {Zolkower}}]{Bellm_etal_2019}
{Bellm}, E.~C., {Kulkarni}, S.~R., {Graham}, M.~J., {et~al.} 2019,
  \bibinfo{title}{{The Zwicky Transient Facility: System Overview, Performance,
  and First Results},} PASP, 131, 018002, \dodoi{10.1088/1538-3873/aaecbe}

\bibitem[{L. {Blecha} {et~al.}(2016){Blecha}, {Sijacki}, {Kelley}, {Torrey},
  {Vogelsberger}, {Nelson}, {Springel}, {Snyder}, \&
  {Hernquist}}]{2016MNRAS.456..961B}
{Blecha}, L., {Sijacki}, D., {Kelley}, L.~Z., {et~al.} 2016,
  \bibinfo{title}{{Recoiling black holes: prospects for detection and
  implications of spin alignment},} \mnras, 456, 961,
  \dodoi{10.1093/mnras/stv2646}

\bibitem[{C. {Bonnerot} {\&} W. {Lu}(2022){Bonnerot} \&
  {Lu}}]{Bonnerot_Lu_2022}
{Bonnerot}, C., \& {Lu}, W. 2022, \bibinfo{title}{{The nozzle shock in tidal
  disruption events},} \mnras, 511, 2147, \dodoi{10.1093/mnras/stac146}

\bibitem[{M. {Boquien} {et~al.}(2019){Boquien}, {Burgarella}, {Roehlly},
  {Buat}, {Ciesla}, {Corre}, {Inoue}, \& {Salas}}]{Boquien2019}
{Boquien}, M., {Burgarella}, D., {Roehlly}, Y., {et~al.} 2019,
  \bibinfo{title}{{CIGALE: a python Code Investigating GALaxy Emission},} \aap,
  622, A103, \dodoi{10.1051/0004-6361/201834156}

\bibitem[{K. {Bricman} {\&} A. {Gomboc}(2020){Bricman} \&
  {Gomboc}}]{2020_Bricman}
{Bricman}, K., \& {Gomboc}, A. 2020, \bibinfo{title}{{The Prospects of
  Observing Tidal Disruption Events with the Large Synoptic Survey Telescope},}
  \apj, 890, 73, \dodoi{10.3847/1538-4357/ab6989}

\bibitem[{G. Bruzual {\&} S. Charlot(2003)Bruzual \&
  Charlot}]{bruzual_stellar_2003}
Bruzual, G., \& Charlot, S. 2003, \bibinfo{title}{Stellar population synthesis
  at the resolution of 2003,} Monthly Notices of the Royal Astronomical
  Society, 344, 1000, \dodoi{10.1046/j.1365-8711.2003.06897.x}

\bibitem[{D. Calzetti {et~al.}(2000)Calzetti, Armus, Bohlin, Kinney, Koornneef,
  \& Storchi-Bergmann}]{calzetti_dust_2000}
Calzetti, D., Armus, L., Bohlin, R.~C., {et~al.} 2000, \bibinfo{title}{The
  {Dust} {Content} and {Opacity} of {Actively} {Star}-forming {Galaxies},} The
  Astrophysical Journal, 533, 682, \dodoi{10.1086/308692}

\bibitem[{M. {Cappellari}(2012){Cappellari}}]{Cappellari_2012_ppxfsoft}
{Cappellari}, M. 2012, {pPXF: Penalized Pixel-Fitting stellar kinematics
  extraction},, Astrophysics Source Code Library, record ascl:1210.002

\bibitem[{M. {Cappellari}(2017){Cappellari}}]{Cappellari_2017_ppxfpaper}
{Cappellari}, M. 2017, \bibinfo{title}{{Improving the full spectrum fitting
  method: accurate convolution with Gauss-Hermite functions},} \mnras, 466,
  798, \dodoi{10.1093/mnras/stw3020}

\bibitem[{M. {Cappellari} {\&} Y. {Copin}(2003){Cappellari} \&
  {Copin}}]{Cappellari_2003_voronoi}
{Cappellari}, M., \& {Copin}, Y. 2003, \bibinfo{title}{{Adaptive spatial
  binning of integral-field spectroscopic data using Voronoi tessellations},}
  \mnras, 342, 345, \dodoi{10.1046/j.1365-8711.2003.06541.x}

\bibitem[{K.~C. {Chambers} {et~al.}(2016){Chambers}, {Magnier}, {Metcalfe},
  {Flewelling}, {Huber}, {Waters}, {Denneau}, {Draper}, {Farrow}, {Finkbeiner},
  \& et~al.}]{ps1}
{Chambers}, K.~C., {Magnier}, E.~A., {Metcalfe}, N., {et~al.} 2016,
  \bibinfo{title}{{The Pan-STARRS1 Surveys},} arXiv e-prints, arXiv:1612.05560,
  \dodoi{10.48550/arXiv.1612.05560}

\bibitem[{J.~N.~Y. {Chang} {et~al.}(2026){Chang}, {Bottrell}, {Dai}, {Kar
  Chowdhury}, {Gu}, {Yan}, {Ferreira}, {Ellison}, {Wilkinson}, \& {de
  Boer}}]{Chang2026}
{Chang}, J. N.~Y., {Bottrell}, C., {Dai}, L., {et~al.} 2026,
  \bibinfo{title}{{Merger-driven or Internal Evolution? A New Morphological
  Study of Tidal Disruption Event Host Galaxies},} \apjl, 1004, L14,
  \dodoi{10.3847/2041-8213/ae6db3}

\bibitem[{P. {Charalampopoulos} {et~al.}(2022){Charalampopoulos}, {Leloudas},
  {Malesani}, {Wevers}, {Arcavi}, {Nicholl}, {Pursiainen}, {Lawrence},
  {Anderson}, {Benetti}, {Cannizzaro}, {Chen}, {Galbany}, {Gromadzki},
  {Guti{\'e}rrez}, {Inserra}, {Jonker}, {M{\"u}ller-Bravo}, {Onori}, {Short},
  {Sollerman}, \& {Young}}]{Charalampopoulos2022}
{Charalampopoulos}, P., {Leloudas}, G., {Malesani}, D.~B., {et~al.} 2022,
  \bibinfo{title}{{A detailed spectroscopic study of tidal disruption events},}
  \aap, 659, A34, \dodoi{10.1051/0004-6361/202142122}

\bibitem[{P. {Charalampopoulos} {et~al.}(2024){Charalampopoulos}, {Kotak},
  {Wevers}, {Leloudas}, {Kravtsov}, {Pursiainen}, {Ramsden}, {Reynolds},
  {Aamer}, {Anderson}, {Arcavi}, {Cai}, {Chen}, {Dennefeld}, {Galbany},
  {Gromadzki}, {Guti{\'e}rrez}, {Ihanec}, {Kangas}, {Kankare}, {Kool},
  {Lawrence}, {Lundqvist}, {Makrygianni}, {Mattila}, {M{\"u}ller-Bravo},
  {Nicholl}, {Onori}, {Sahu}, {Smartt}, {Sollerman}, {Wang}, \&
  {Young}}]{charalampopoulos2024_clx}
{Charalampopoulos}, P., {Kotak}, R., {Wevers}, T., {et~al.} 2024,
  \bibinfo{title}{{The fast transient AT 2023clx in the nearby LINER galaxy NGC
  3799 as a tidal disruption of a very low-mass star},} \aap, 689, A350,
  \dodoi{10.1051/0004-6361/202449296}

\bibitem[{C.~T. {Christy} {et~al.}(2025){Christy}, {Alexander}, {Franz},
  {Laskar}, {Cendes}, {Goodwin}, {Lynch}, {Eftekhari}, {Velez}, {Gezari},
  {P{\'e}rez-Torres}, \& {Golay}}]{Christy2025}
{Christy}, C.~T., {Alexander}, K.~D., {Franz}, N., {et~al.} 2025,
  \bibinfo{title}{{Radio detection of TDE 2025aarm with the Very Large Array},}
  Transient Name Server AstroNote, 315, 1

\bibitem[{S.~M. {Crawford} {et~al.}(2010){Crawford}, {Still}, {Schellart},
  {Balona}, {Buckley}, {Dugmore}, {Gulbis}, {Kniazev}, {Kotze}, {Loaring},
  {Nordsieck}, {Pickering}, {Potter}, {Romero Colmenero}, {Vaisanen},
  {Williams}, \& {Zietsman}}]{2010SPIE.7737E..25C}
{Crawford}, S.~M., {Still}, M., {Schellart}, P., {et~al.} 2010,
  \bibinfo{title}{{PySALT: the SALT science pipeline},} in Society of
  Photo-Optical Instrumentation Engineers (SPIE) Conference Series, Vol. 7737,
  Society of Photo-Optical Instrumentation Engineers (SPIE) Conference Series,
  25, \dodoi{10.1117/12.857000}

\bibitem[{L. {Dai} {et~al.}(2018){Dai}, {McKinney}, {Roth}, {Ramirez-Ruiz}, \&
  {Miller}}]{Dai_etal_2018}
{Dai}, L., {McKinney}, J.~C., {Roth}, N., {Ramirez-Ruiz}, E., \& {Miller},
  M.~C. 2018, \bibinfo{title}{{A Unified Model for Tidal Disruption Events},}
  \apjl, 859, L20, \dodoi{10.3847/2041-8213/aab429}

\bibitem[{T.~A. {Davis} {et~al.}(2011){Davis}, {Alatalo}, {Sarzi}, {Bureau},
  {Young}, {Blitz}, {Serra}, {Crocker}, {Krajnovi{\'c}}, {McDermid}, \&
  et~al.}]{ATLAS10_2011}
{Davis}, T.~A., {Alatalo}, K., {Sarzi}, M., {et~al.} 2011, \bibinfo{title}{{The
  ATLAS$^{3D}$ project - X. On the origin of the molecular and ionized gas in
  early-type galaxies},} \mnras, 417, 882,
  \dodoi{10.1111/j.1365-2966.2011.19355.x}

\bibitem[{A. {Dey} {et~al.}(2019){Dey}, {Schlegel}, {Lang}, {Blum}, {Burleigh},
  {Fan}, {Findlay}, {Finkbeiner}, {Herrera}, {Juneau}, \& et~al.}]{decals}
{Dey}, A., {Schlegel}, D.~J., {Lang}, D., {et~al.} 2019,
  \bibinfo{title}{{Overview of the DESI Legacy Imaging Surveys},} \aj, 157,
  168, \dodoi{10.3847/1538-3881/ab089d}

\bibitem[{B.~T. Draine {et~al.}(2014)Draine, Aniano, Krause, Groves, Sandstrom,
  Braun, Leroy, Klaas, Linz, Rix, Schinnerer, Schmiedeke, \&
  Walter}]{draine_andromedas_2014}
Draine, B.~T., Aniano, G., Krause, O., {et~al.} 2014,
  \bibinfo{title}{Andromeda's {Dust},} The Astrophysical Journal, 780, 172,
  \dodoi{10.1088/0004-637X/780/2/172}

\bibitem[{E. {Emsellem} {et~al.}(2011){Emsellem}, {Cappellari},
  {Krajnovi{\'c}}, {Alatalo}, {Blitz}, {Bois}, {Bournaud}, {Bureau}, {Davies},
  {Davis}, \& et~al.}]{Emsellen2011}
{Emsellem}, E., {Cappellari}, M., {Krajnovi{\'c}}, D., {et~al.} 2011,
  \bibinfo{title}{{The ATLAS$^{3D}$ project - III. A census of the stellar
  angular momentum within the effective radius of early-type galaxies:
  unveiling the distribution of fast and slow rotators},} \mnras, 414, 888,
  \dodoi{10.1111/j.1365-2966.2011.18496.x}

\bibitem[{J. {Falc{\'o}n-Barroso} {et~al.}(2006){Falc{\'o}n-Barroso}, {Bacon},
  {Bureau}, {Cappellari}, {Davies}, {de Zeeuw}, {Emsellem}, {Fathi},
  {Krajnovi{\'c}}, {Kuntschner}, \& et~al.}]{SAURON7_2006}
{Falc{\'o}n-Barroso}, J., {Bacon}, R., {Bureau}, M., {et~al.} 2006,
  \bibinfo{title}{{The SAURON project - VII. Integral-field absorption and
  emission-line kinematics of 24 spiral galaxy bulges},} \mnras, 369, 529,
  \dodoi{10.1111/j.1365-2966.2006.10261.x}

\bibitem[{S. {Faris} {et~al.}(2025){Faris}, {Tranin}, {Newsome}, \&
  {Arcavi}}]{Faris2025}
{Faris}, S., {Tranin}, H., {Newsome}, M., \& {Arcavi}, I. 2025,
  \bibinfo{title}{{Classification of AT 2025aarm as a Rising Nearby H+He TDE},}
  Transient Name Server AstroNote, 311, 1

\bibitem[{E.~L. {Fitzpatrick}(1999){Fitzpatrick}}]{Fitzpatrick_1999}
{Fitzpatrick}, E.~L. 1999, \bibinfo{title}{{Correcting for the Effects of
  Interstellar Extinction},} PASP, 111, 63, \dodoi{10.1086/316293}

\bibitem[{B. {Flaugher} {et~al.}(2015){Flaugher}, {Diehl}, {Honscheid},
  {Abbott}, {Alvarez}, {Angstadt}, {Annis}, {Antonik}, {Ballester}, {Beaufore},
  \& et~al.}]{decam}
{Flaugher}, B., {Diehl}, H.~T., {Honscheid}, K., {et~al.} 2015,
  \bibinfo{title}{{The Dark Energy Camera},} \aj, 150, 150,
  \dodoi{10.1088/0004-6256/150/5/150}

\bibitem[{H.~A. {Flewelling} {et~al.}(2020){Flewelling}, {Magnier}, {Chambers},
  {Heasley}, {Holmberg}, {Huber}, {Sweeney}, {Waters}, {Calamida}, {Casertano},
  \& et~al.}]{ps-db}
{Flewelling}, H.~A., {Magnier}, E.~A., {Chambers}, K.~C., {et~al.} 2020,
  \bibinfo{title}{{The Pan-STARRS1 Database and Data Products},} \apjs, 251, 7,
  \dodoi{10.3847/1538-4365/abb82d}

\bibitem[{R.~J. {Foley} {et~al.}(2003){Foley}, {Papenkova}, {Swift},
  {Filippenko}, {Li}, {Mazzali}, {Chornock}, {Leonard}, \& {Van
  Dyk}}]{Foley_2003}
{Foley}, R.~J., {Papenkova}, M.~S., {Swift}, B.~J., {et~al.} 2003,
  \bibinfo{title}{{Optical Photometry and Spectroscopy of the SN 1998bw-like
  Type Ic Supernova 2002ap},} \pasp, 115, 1220, \dodoi{10.1086/378242}

\bibitem[{D. {Foreman-Mackey} {et~al.}(2013){Foreman-Mackey}, {Conley},
  {Meierjurgen Farr}, {Hogg}, {Lang}, {Marshall}, {Price-Whelan}, {Sanders}, \&
  {Zuntz}}]{ForemanMackey2013}
{Foreman-Mackey}, D., {Conley}, A., {Meierjurgen Farr}, W., {et~al.} 2013,
  {emcee: The MCMC Hammer},, Astrophysics Source Code Library, record
  ascl:1303.002 \doeprint{1303.002}

\bibitem[{K.~D. {French} {et~al.}(2016){French}, {Arcavi}, \&
  {Zabludoff}}]{French_2016}
{French}, K.~D., {Arcavi}, I., \& {Zabludoff}, A. 2016, \bibinfo{title}{{Tidal
  Disruption Events Prefer Unusual Host Galaxies},} \apjl, 818, L21,
  \dodoi{10.3847/2041-8205/818/1/L21}

\bibitem[{K.~D. {French} {et~al.}(2020){French}, {Wevers}, {Law-Smith},
  {Graur}, \& {Zabludoff}}]{French2020_review}
{French}, K.~D., {Wevers}, T., {Law-Smith}, J., {Graur}, O., \& {Zabludoff},
  A.~I. 2020, \bibinfo{title}{{The Host Galaxies of Tidal Disruption Events},}
  \ssr, 216, 32, \dodoi{10.1007/s11214-020-00657-y}

\bibitem[{{}{Gaia Collaboration} {et~al.}(2023){Gaia Collaboration},
  {Vallenari}, {Brown}, {Prusti}, {de Bruijne}, {Arenou}, {Babusiaux},
  {Biermann}, {Creevey}, {Ducourant}, {Evans}, {Eyer}, {Guerra}, {Hutton},
  {Jordi}, {Klioner}, {Lammers}, {Lindegren}, {Luri}, {Mignard}, {Panem},
  {Pourbaix}, {Randich}, {Sartoretti}, {Soubiran}, {Tanga}, {Walton},
  {Bailer-Jones}, {Bastian}, {Drimmel}, {Jansen}, {Katz}, {Lattanzi}, {van
  Leeuwen}, {Bakker}, {Cacciari}, {Casta{\~n}eda}, {De Angeli}, {Fabricius},
  {Fouesneau}, {Fr{\'e}mat}, {Galluccio}, {Guerrier}, {Heiter}, {Masana},
  {Messineo}, {Mowlavi}, {Nicolas}, {Nienartowicz}, {Pailler}, {Panuzzo},
  {Riclet}, {Roux}, {Seabroke}, {Sordo}, {Th{\'e}venin}, {Gracia-Abril},
  {Portell}, {Teyssier}, {Altmann}, {Andrae}, {Audard}, {Bellas-Velidis},
  {Benson}, {Berthier}, {Blomme}, {Burgess}, {Busonero}, {Busso},
  {C{\'a}novas}, {Carry}, {Cellino}, {Cheek}, {Clementini}, {Damerdji},
  {Davidson}, {de Teodoro}, {Nu{\~n}ez Campos}, {Delchambre}, {Dell'Oro},
  {Esquej}, {Fern{\'a}ndez-Hern{\'a}ndez}, {Fraile}, {Garabato},
  {Garc{\'\i}a-Lario}, {Gosset}, {Haigron}, {Halbwachs}, {Hambly}, {Harrison},
  {Hern{\'a}ndez}, {Hestroffer}, {Hodgkin}, {Holl}, {Jan{\ss}en}, {Jevardat de
  Fombelle}, {Jordan}, {Krone-Martins}, {Lanzafame}, {L{\"o}ffler}, {Marchal},
  {Marrese}, {Moitinho}, {Muinonen}, {Osborne}, {Pancino}, {Pauwels},
  {Recio-Blanco}, {Reyl{\'e}}, {Riello}, {Rimoldini}, {Roegiers}, {Rybizki},
  {Sarro}, {Siopis}, {Smith}, {Sozzetti}, {Utrilla}, {van Leeuwen}, {Abbas},
  {{\'A}brah{\'a}m}, {Abreu Aramburu}, {Aerts}, {Aguado}, {Ajaj},
  {Aldea-Montero}, {Altavilla}, {{\'A}lvarez}, {Alves}, {Anders}, {Anderson},
  {Anglada Varela}, {Antoja}, {Baines}, {Baker}, {Balaguer-N{\'u}{\~n}ez},
  {Balbinot}, {Balog}, {Barache}, {Barbato}, {Barros}, {Barstow},
  {Bartolom{\'e}}, {Bassilana}, {Bauchet}, {Becciani}, {Bellazzini},
  {Berihuete}, {Bernet}, {Bertone}, {Bianchi}, {Binnenfeld}, {Blanco-Cuaresma},
  {Blazere}, {Boch}, {Bombrun}, {Bossini}, {Bouquillon}, {Bragaglia},
  {Bramante}, {Breedt}, {Bressan}, {Brouillet}, {Brugaletta}, {Bucciarelli},
  {Burlacu}, {Butkevich}, {Buzzi}, {Caffau}, {Cancelliere}, {Cantat-Gaudin},
  {Carballo}, {Carlucci}, {Carnerero}, {Carrasco}, {Casamiquela}, {Castellani},
  {Castro-Ginard}, {Chaoul}, {Charlot}, {Chemin}, {Chiaramida}, {Chiavassa},
  {Chornay}, {Comoretto}, {Contursi}, {Cooper}, {Cornez}, {Cowell}, {Crifo},
  {Cropper}, {Crosta}, {Crowley}, {Dafonte}, {Dapergolas}, {David}, {David},
  {de Laverny}, {De Luise}, \& {De March}}]{Gaia_DR3_2023}
{Gaia Collaboration}, {Vallenari}, A., {Brown}, A.~G.~A., {et~al.} 2023,
  \bibinfo{title}{{Gaia Data Release 3. Summary of the content and survey
  properties},} \aap, 674, A1, \dodoi{10.1051/0004-6361/202243940}

\bibitem[{N. {Gehrels} {et~al.}(2004){Gehrels}, {Chincarini}, {Giommi},
  {Mason}, {Nousek}, {Wells}, {White}, {Barthelmy}, {Burrows}, {Cominsky},
  {Hurley}, {Marshall}, {M{\'e}sz{\'a}ros}, {Roming}, {Angelini}, {Barbier},
  {Belloni}, {Campana}, {Caraveo}, {Chester}, {Citterio}, {Cline}, {Cropper},
  {Cummings}, {Dean}, {Feigelson}, {Fenimore}, {Frail}, {Fruchter}, {Garmire},
  {Gendreau}, {Ghisellini}, {Greiner}, {Hill}, {Hunsberger}, {Krimm},
  {Kulkarni}, {Kumar}, {Lebrun}, {Lloyd-Ronning}, {Markwardt}, {Mattson},
  {Mushotzky}, {Norris}, {Osborne}, {Paczynski}, {Palmer}, {Park}, {Parsons},
  {Paul}, {Rees}, {Reynolds}, {Rhoads}, {Sasseen}, {Schaefer}, {Short},
  {Smale}, {Smith}, {Stella}, {Tagliaferri}, {Takahashi}, {Tashiro},
  {Townsley}, {Tueller}, {Turner}, {Vietri}, {Voges}, {Ward}, {Willingale},
  {Zerbi}, \& {Zhang}}]{Gehrels_etal_2004}
{Gehrels}, N., {Chincarini}, G., {Giommi}, P., {et~al.} 2004,
  \bibinfo{title}{{The Swift Gamma-Ray Burst Mission},} ApJ, 611, 1005,
  \dodoi{10.1086/422091}

\bibitem[{S. {Gezari}(2021){Gezari}}]{Gezari_2021_tderev}
{Gezari}, S. 2021, \bibinfo{title}{{Tidal Disruption Events},} \araa, 59, 21,
  \dodoi{10.1146/annurev-astro-111720-030029}

\bibitem[{M.~J. {Graham} {et~al.}(2019){Graham}, {Kulkarni}, {Bellm}, {Adams},
  {Barbarino}, {Blagorodnova}, {Bodewits}, {Bolin}, {Brady}, {Cenko}, {Chang},
  {Coughlin}, {De}, {Eadie}, {Farnham}, {Feindt}, {Franckowiak}, {Fremling},
  {Gezari}, {Ghosh}, {Goldstein}, {Golkhou}, {Goobar}, {Ho}, {Huppenkothen},
  {Ivezi{\'c}}, {Jones}, {Juric}, {Kaplan}, {Kasliwal}, {Kelley}, {Kupfer},
  {Lee}, {Lin}, {Lunnan}, {Mahabal}, {Miller}, {Ngeow}, {Nugent}, {Ofek},
  {Prince}, {Rauch}, {van Roestel}, {Schulze}, {Singer}, {Sollerman}, {Taddia},
  {Yan}, {Ye}, {Yu}, {Barlow}, {Bauer}, {Beck}, {Belicki}, {Biswas}, {Brinnel},
  {Brooke}, {Bue}, {Bulla}, {Burruss}, {Connolly}, {Cromer}, {Cunningham},
  {Dekany}, {Delacroix}, {Desai}, {Duev}, {Feeney}, {Flynn}, {Frederick},
  {Gal-Yam}, {Giomi}, {Groom}, {Hacopians}, {Hale}, {Helou}, {Henning},
  {Hover}, {Hillenbrand}, {Howell}, {Hung}, {Imel}, {Ip}, {Jackson}, {Kaspi},
  {Kaye}, {Kowalski}, {Kramer}, {Kuhn}, {Landry}, {Laher}, {Mao}, {Masci},
  {Monkewitz}, {Murphy}, {Nordin}, {Patterson}, {Penprase}, {Porter},
  {Rebbapragada}, {Reiley}, {Riddle}, {Rigault}, {Rodriguez}, {Rusholme}, {van
  Santen}, {Shupe}, {Smith}, {Soumagnac}, {Stein}, {Surace}, {Szkody}, {Terek},
  {Van Sistine}, {van Velzen}, {Vestrand}, {Walters}, {Ward}, {Zhang}, \&
  {Zolkower}}]{Graham_2019}
{Graham}, M.~J., {Kulkarni}, S.~R., {Bellm}, E.~C., {et~al.} 2019,
  \bibinfo{title}{{The Zwicky Transient Facility: Science Objectives},} \pasp,
  131, 078001, \dodoi{10.1088/1538-3873/ab006c}

\bibitem[{O. {Graur} {et~al.}(2018){Graur}, {French}, {Zahid}, {Guillochon},
  {Mandel}, {Auchettl}, \& {Zabludoff}}]{Graur2018}
{Graur}, O., {French}, K.~D., {Zahid}, H.~J., {et~al.} 2018, \bibinfo{title}{{A
  Dependence of the Tidal Disruption Event Rate on Global Stellar Surface Mass
  Density and Stellar Velocity Dispersion},} \apj, 853, 39,
  \dodoi{10.3847/1538-4357/aaa3fd}

\bibitem[{J. {Guillochon} {et~al.}(2014){Guillochon}, {Manukian}, \&
  {Ramirez-Ruiz}}]{Guillochon_etal_2014}
{Guillochon}, J., {Manukian}, H., \& {Ramirez-Ruiz}, E. 2014,
  \bibinfo{title}{{PS1-10jh: The Disruption of a Main-sequence Star of
  Near-solar Composition},} \apj, 783, 23, \dodoi{10.1088/0004-637X/783/1/23}

\bibitem[{J. {Guillochon} {et~al.}(2018){Guillochon}, {Nicholl}, {Villar},
  {Mockler}, {Narayan}, {Mandel}, {Berger}, \& {Williams}}]{Guillochon2018}
{Guillochon}, J., {Nicholl}, M., {Villar}, V.~A., {et~al.} 2018,
  \bibinfo{title}{{MOSFiT: Modular Open Source Fitter for Transients},} \apjs,
  236, 6, \dodoi{10.3847/1538-4365/aab761}

\bibitem[{J. {Guillochon} {\&} E. {Ramirez-Ruiz}(2013){Guillochon} \&
  {Ramirez-Ruiz}}]{Guillochon2013}
{Guillochon}, J., \& {Ramirez-Ruiz}, E. 2013, \bibinfo{title}{{Hydrodynamical
  Simulations to Determine the Feeding Rate of Black Holes by the Tidal
  Disruption of Stars: The Importance of the Impact Parameter and Stellar
  Structure},} \apj, 767, 25, \dodoi{10.1088/0004-637X/767/1/25}

\bibitem[{E. {Hammerstein} {et~al.}(2023){Hammerstein}, {van Velzen}, {Gezari},
  {Cenko}, {Yao}, {Ward}, {Frederick}, {Villanueva}, {Somalwar}, {Graham},
  {Kulkarni}, {Stern}, {Andreoni}, {Bellm}, {Dekany}, {Dhawan}, {Drake},
  {Fremling}, {Gatkine}, {Groom}, {Ho}, {Kasliwal}, {Karambelkar}, {Kool},
  {Masci}, {Medford}, {Perley}, {Purdum}, {van Roestel}, {Sharma}, {Sollerman},
  {Taggart}, \& {Yan}}]{Hammerstein_2023_TDE}
{Hammerstein}, E., {van Velzen}, S., {Gezari}, S., {et~al.} 2023,
  \bibinfo{title}{{The Final Season Reimagined: 30 Tidal Disruption Events from
  the ZTF-I Survey},} \apj, 942, 9, \dodoi{10.3847/1538-4357/aca283}

\bibitem[{E. {Hammerstein} {et~al.}(2026){Hammerstein}, {Chornock}, {Somalwar},
  {Margutti}, {Mockler}, {Aspegren}, {Sfaradi}, {LeBaron}, {Carney},
  {Filippenko}, {Nayana}, {Andreoni}, {Brink}, {Brown}, {Burgasser}, {Cenko},
  {Gezari}, {Huang}, {Kasliwal}, {Miller}, {Mintz}, {Rose}, {Senchyna},
  {Simon}, {Softich}, {Stein}, {Yao}, {Zheng}, {Dekany}, {Graham}, {Laher},
  {Purdum}, {Rusholme}, {Sollerman}, \& {van der Walt}}]{Hammerstein2026}
{Hammerstein}, E., {Chornock}, R., {Somalwar}, J., {et~al.} 2026,
  \bibinfo{title}{{First Pre-peak Ultraviolet Spectrum of a Tidal Disruption
  Event: A Fast Outflow Revealed Prior to Maximum Light in TDE2025aarm},} arXiv
  e-prints, arXiv:2609.28460, \dodoi{10.48550/arXiv.2609.28460}

\bibitem[{J.~G. {Hills}(1975){Hills}}]{Hills_1975}
{Hills}, J.~G. 1975, \bibinfo{title}{{Possible power source of Seyfert galaxies
  and QSOs},} \nat, 254, 295, \dodoi{10.1038/254295a0}

\bibitem[{J.~P. {Huchra} {et~al.}(2012){Huchra}, {Macri}, {Masters}, {Jarrett},
  {Berlind}, {Calkins}, {Crook}, {Cutri}, {Erdo{\v{g}}du}, {Falco}, \&
  et~al.}]{Huchra_2012}
{Huchra}, J.~P., {Macri}, L.~M., {Masters}, K.~L., {et~al.} 2012,
  \bibinfo{title}{{The 2MASS Redshift Survey{\textemdash}Description and Data
  Release},} \apjs, 199, 26, \dodoi{10.1088/0067-0049/199/2/26}

\bibitem[{T. {Hung} {et~al.}(2017){Hung}, {Gezari}, {Blagorodnova}, {Roth},
  {Cenko}, {Kulkarni}, {Horesh}, {Arcavi}, {McCully}, {Yan}, {Lunnan},
  {Fremling}, {Cao}, {Nugent}, \& {Wozniak}}]{Hung_2017_tdelw}
{Hung}, T., {Gezari}, S., {Blagorodnova}, N., {et~al.} 2017,
  \bibinfo{title}{{Revisiting Optical Tidal Disruption Events with iPTF16axa},}
  \apj, 842, 29, \dodoi{10.3847/1538-4357/aa7337}

\bibitem[{{\v{Z}}. {Ivezi{\'c}} {et~al.}(2019{\natexlab{a}}){Ivezi{\'c}},
  {Kahn}, {Tyson}, {Abel}, {Acosta}, {Allsman}, {Alonso}, {AlSayyad},
  {Anderson}, {Andrew}, {Angel}, {Angeli}, {Ansari}, {Antilogus}, {Araujo},
  {Armstrong}, {Arndt}, {Astier}, {Aubourg}, {Auza}, {Axelrod}, {Bard}, {Barr},
  {Barrau}, {Bartlett}, {Bauer}, {Bauman}, {Baumont}, {Bechtol}, {Bechtol},
  {Becker}, {Becla}, {Beldica}, {Bellavia}, {Bianco}, {Biswas}, {Blanc},
  {Blazek}, {Blandford}, {Bloom}, {Bogart}, {Bond}, {Booth}, {Borgland},
  {Borne}, {Bosch}, {Boutigny}, {Brackett}, {Bradshaw}, {Brandt}, {Brown},
  {Bullock}, {Burchat}, {Burke}, {Cagnoli}, {Calabrese}, {Callahan}, {Callen},
  {Carlin}, {Carlson}, {Chandrasekharan}, {Charles-Emerson}, {Chesley}, {Cheu},
  {Chiang}, {Chiang}, {Chirino}, {Chow}, {Ciardi}, {Claver}, {Cohen-Tanugi},
  {Cockrum}, {Coles}, {Connolly}, {Cook}, {Cooray}, {Covey}, {Cribbs}, {Cui},
  {Cutri}, {Daly}, {Daniel}, {Daruich}, {Daubard}, {Daues}, {Dawson},
  {Delgado}, {Dellapenna}, {de Peyster}, {de Val-Borro}, {Digel}, {Doherty},
  {Dubois}, {Dubois-Felsmann}, {Durech}, {Economou}, {Eifler}, {Eracleous},
  {Emmons}, {Fausti Neto}, {Ferguson}, {Figueroa}, {Fisher-Levine}, {Focke},
  {Foss}, {Frank}, {Freemon}, {Gangler}, {Gawiser}, {Geary}, {Gee}, {Geha},
  {Gessner}, {Gibson}, {Gilmore}, {Glanzman}, {Glick}, {Goldina}, {Goldstein},
  {Goodenow}, {Graham}, {Gressler}, {Gris}, {Guy}, {Guyonnet}, {Haller},
  {Harris}, {Hascall}, {Haupt}, {Hernandez}, {Herrmann}, {Hileman}, {Hoblitt},
  {Hodgson}, {Hogan}, {Howard}, {Huang}, {Huffer}, {Ingraham}, {Innes},
  {Jacoby}, {Jain}, {Jammes}, {Jee}, {Jenness}, {Jernigan}, {Jevremovi{\'c}},
  {Johns}, {Johnson}, {Johnson}, {Jones}, {Juramy-Gilles}, {Juri{\'c}},
  {Kalirai}, {Kallivayalil}, {Kalmbach}, {Kantor}, {Karst}, {Kasliwal},
  {Kelly}, {Kessler}, {Kinnison}, {Kirkby}, {Knox}, {Kotov}, {Krabbendam},
  {Krughoff}, {Kub{\'a}nek}, {Kuczewski}, {Kulkarni}, {Ku}, {Kurita}, {Lage},
  {Lambert}, {Lange}, {Langton}, {Le Guillou}, {Levine}, {Liang}, {Lim},
  {Lintott}, {Long}, {Lopez}, {Lotz}, {Lupton}, {Lust}, {MacArthur}, {Mahabal},
  {Mandelbaum}, {Markiewicz}, {Marsh}, {Marshall}, {Marshall}, {May},
  {McKercher}, {McQueen}, {Meyers}, {Migliore}, {Miller}, \&
  {Mills}}]{2019ApJ...873..111I}
{Ivezi{\'c}}, {\v{Z}}., {Kahn}, S.~M., {Tyson}, J.~A., {et~al.}
  2019{\natexlab{a}}, \bibinfo{title}{{LSST: From Science Drivers to Reference
  Design and Anticipated Data Products},} \apj, 873, 111,
  \dodoi{10.3847/1538-4357/ab042c}

\bibitem[{Y.-F. {Jiang} {et~al.}(2016){Jiang}, {Guillochon}, \&
  {Loeb}}]{Jiang_etal_2016_stream_Stream}
{Jiang}, Y.-F., {Guillochon}, J., \& {Loeb}, A. 2016, \bibinfo{title}{{Prompt
  Radiation and Mass Outflows from the Stream-Stream Collisions of Tidal
  Disruption Events},} \apj, 830, 125, \dodoi{10.3847/0004-637X/830/2/125}

\bibitem[{C.~C. {Jin} {et~al.}(2025){Jin}, {Li}, {Jiang}, {Dai}, {Cheng},
  {Zhu}, {Yang}, {Rau}, {Baldini}, {Wang}, {Zhou}, {Yuan}, {Zhang}, {Shu},
  {Shen}, {Wang}, {Wen}, {Wu}, {Wang}, {Thomsen}, {Zhang}, {Zhang}, {Coleiro},
  {Eyles-Ferris}, {Fang}, {Ho}, {Hu}, {Jin}, {Li}, {Liu}, {Liu}, {Liu}, {Liu},
  {Lu}, {Merloni}, {Qiao}, {Saxton}, {Soria}, {Wang}, {Xue}, {Yang}, {Zhang},
  {Zhang}, {Cai}, {Chen}, {Chen}, {Chen}, {Chen}, {Chen}, {Chen}, {Chen},
  {Cordier}, {Cui}, {Cui}, {Dai}, {Ding}, {Fan}, {Fan}, {Feng}, {Garcia},
  {Guan}, {Han}, {Hou}, {Hu}, {Huang}, {Huo}, {Jia}, {Jia}, {Jiang}, {Jin},
  {Kong}, {Kuulkers}, {Lei}, {Li}, {Li}, {Li}, {Li}, {Li}, {Li}, {Lian},
  {Ling}, {Liu}, {Liu}, {Liu}, {Liu}, {Liu}, {Lu}, {Luo}, {Ma}, {Mao}, {Mu},
  {Nandra}, {O'Brien}, {Pan}, {Pan}, {Qin}, {Rea}, {Sanders}, {Song}, {Sun},
  {Sun}, {Sun}, {Tan}, {Tang}, {Tao}, {Wang}, {Wang}, {Wang}, {Wang}, {Wang},
  {Wang}, {Wang}, {Wu}, {Wu}, {Xu}, {Xu}, {Xu}, {Xu}, {Xu}, {Xue}, {Xue},
  {Xue}, {Yan}, {Yang}, {Yang}, {Zhang}, {Zhang}, {Zhang}, {Zhang}, {Zhang},
  {Zhang}, {Zhang}, {Zhao}, {Zhao}, {Zhao}, {Zhao}, {Zheng}, {Zhu}, {Zhu},
  {Zhu}, \& {Zou}}]{Jin_2025_EP24}
{Jin}, C.~C., {Li}, D.~Y., {Jiang}, N., {et~al.} 2025, \bibinfo{title}{{An
  Intermediate-mass Black Hole Lurking in A Galactic Halo Caught Alive during
  Outburst},} arXiv e-prints, arXiv:2501.09580,
  \dodoi{10.48550/arXiv.2501.09580}

\bibitem[{D.~O. {Jones} {et~al.}(2021){Jones}, {Foley}, {Narayan}, {Hjorth},
  {Huber}, {Aleo}, {Alexander}, {Angus}, {Auchettl}, {Baldassare}, \&
  et~al.}]{yse2021}
{Jones}, D.~O., {Foley}, R.~J., {Narayan}, G., {et~al.} 2021,
  \bibinfo{title}{{The Young Supernova Experiment: Survey Goals, Overview, and
  Operations},} \apj, 908, 143, \dodoi{10.3847/1538-4357/abd7f5}

\bibitem[{M. {Karmen} {et~al.}(2026){Karmen}, {Gezari}, {Norman}, \&
  {Guolo}}]{2026arXiv260204947K}
{Karmen}, M., {Gezari}, S., {Norman}, C., \& {Guolo}, M. 2026,
  \bibinfo{title}{{Tidal disruption event rates across cosmic time: forecasts
  for LSST, Roman, and JWST and their constraints on the supermassive black
  hole mass function},} arXiv e-prints, arXiv:2602.04947,
  \dodoi{10.48550/arXiv.2602.04947}

\bibitem[{C.~S. {Kochanek} {et~al.}(2017){Kochanek}, {Shappee}, {Stanek},
  {Holoien}, {Thompson}, {Prieto}, {Dong}, {Shields}, {Will}, {Britt},
  {Perzanowski}, \& {Pojma{\'n}ski}}]{2017PASP..129j4502K}
{Kochanek}, C.~S., {Shappee}, B.~J., {Stanek}, K.~Z., {et~al.} 2017,
  \bibinfo{title}{{The All-Sky Automated Survey for Supernovae (ASAS-SN) Light
  Curve Server v1.0},} \pasp, 129, 104502, \dodoi{10.1088/1538-3873/aa80d9}

\bibitem[{S. {Komossa}(2012){Komossa}}]{Komossa_BHrecoil_2012}
{Komossa}, S. 2012, \bibinfo{title}{{Recoiling Black Holes: Electromagnetic
  Signatures, Candidates, and Astrophysical Implications},} Advances in
  Astronomy, 2012, 364973, \dodoi{10.1155/2012/364973}

\bibitem[{J. {Kormendy} {\&} L.~C. {Ho}(2013){Kormendy} \&
  {Ho}}]{Kormendy_2013_Msigma}
{Kormendy}, J., \& {Ho}, L.~C. 2013, \bibinfo{title}{{Coevolution (Or Not) of
  Supermassive Black Holes and Host Galaxies},} \araa, 51, 511,
  \dodoi{10.1146/annurev-astro-082708-101811}

\bibitem[{J. {Kormendy} {\&} R.~C. {Kennicutt}(2004){Kormendy} \&
  {Kennicutt}}]{Kormendy_2004_bulge}
{Kormendy}, J., \& {Kennicutt}, Jr., R.~C. 2004, \bibinfo{title}{{Secular
  Evolution and the Formation of Pseudobulges in Disk Galaxies},} \araa, 42,
  603, \dodoi{10.1146/annurev.astro.42.053102.134024}

\bibitem[{P. {Kroupa}(2001){Kroupa}}]{Kroupa2001}
{Kroupa}, P. 2001, \bibinfo{title}{{On the variation of the initial mass
  function},} \mnras, 322, 231, \dodoi{10.1046/j.1365-8711.2001.04022.x}

\bibitem[{J. {Law-Smith} {et~al.}(2017){Law-Smith}, {Ramirez-Ruiz}, {Ellison},
  \& {Foley}}]{Law-Smith2017_hosts}
{Law-Smith}, J., {Ramirez-Ruiz}, E., {Ellison}, S.~L., \& {Foley}, R.~J. 2017,
  \bibinfo{title}{{Tidal Disruption Event Host Galaxies in the Context of the
  Local Galaxy Population},} \apj, 850, 22, \dodoi{10.3847/1538-4357/aa94c7}

\bibitem[{G. {Leloudas} {et~al.}(2019){Leloudas}, {Dai}, {Arcavi}, {Vreeswijk},
  {Mockler}, {Roy}, {Malesani}, {Schulze}, {Wevers}, {Fraser}, {Ramirez-Ruiz},
  {Auchettl}, {Burke}, {Cannizzaro}, {Charalampopoulos}, {Chen}, {Cikota},
  {Della Valle}, {Galbany}, {Gromadzki}, {Heintz}, {Hiramatsu}, {Jonker},
  {Kostrzewa-Rutkowska}, {Maguire}, {Mandel}, {Nicholl}, {Onori}, {Roth},
  {Smartt}, {Wyrzykowski}, \& {Young}}]{Leloudas_etal_2019}
{Leloudas}, G., {Dai}, L., {Arcavi}, I., {et~al.} 2019, \bibinfo{title}{{The
  Spectral Evolution of AT 2018dyb and the Presence of Metal Lines in Tidal
  Disruption Events},} \apj, 887, 218, \dodoi{10.3847/1538-4357/ab5792}

\bibitem[{W. {Li} {et~al.}(2026){Li}, {Christy}, {Alexander}, {Sfaradi},
  {Huang}, {Jiang}, {Laskar}, {Mummery}, {Franz}, {Goodwin}, {Golay},
  {Margutti}, {Chornock}, {Zhu}, {van Velzen}, {Cendes}, {Lu}, \&
  {Lynch}}]{2026RNAAS..10..153L}
{Li}, W., {Christy}, C.~T., {Alexander}, K.~D., {et~al.} 2026,
  \bibinfo{title}{{VLA Observations Confirm AT 2023mfm as an Off-nuclear Tidal
  Disruption Event},} Research Notes of the American Astronomical Society, 10,
  153, \dodoi{10.3847/2515-5172/ae7a6a}

\bibitem[{D. {Lin} {et~al.}(2018){Lin}, {Strader}, {Carrasco}, {Page},
  {Romanowsky}, {Homan}, {Irwin}, {Remillard}, {Godet}, {Webb}, {Baumgardt},
  {Wijnands}, {Barret}, {Duc}, {Brodie}, \& {Gwyn}}]{Lin_2018_J215}
{Lin}, D., {Strader}, J., {Carrasco}, E.~R., {et~al.} 2018, \bibinfo{title}{{A
  luminous X-ray outburst from an intermediate-mass black hole in an off-centre
  star cluster},} Nature Astronomy, 2, 656, \dodoi{10.1038/s41550-018-0493-1}

\bibitem[{D. {Lin} {et~al.}(2020){Lin}, {Strader}, {Romanowsky}, {Irwin},
  {Godet}, {Barret}, {Webb}, {Homan}, \& {Remillard}}]{Lin_2020_J215}
{Lin}, D., {Strader}, J., {Romanowsky}, A.~J., {et~al.} 2020,
  \bibinfo{title}{{Multiwavelength Follow-up of the Hyperluminous
  Intermediate-mass Black Hole Candidate 3XMM J215022.4-055108},} \apjl, 892,
  L25, \dodoi{10.3847/2041-8213/ab745b}

\bibitem[{A. {Loeb} {\&} A. {Ulmer}(1997){Loeb} \& {Ulmer}}]{Loeb_Ulmer_1997}
{Loeb}, A., \& {Ulmer}, A. 1997, \bibinfo{title}{{Optical Appearance of the
  Debris of a Star Disrupted by a Massive Black Hole},} \apj, 489, 573,
  \dodoi{10.1086/304814}

\bibitem[{W. {Lu} {\&} C. {Bonnerot}(2020){Lu} \& {Bonnerot}}]{Lu_Wenbin_2020}
{Lu}, W., \& {Bonnerot}, C. 2020, \bibinfo{title}{{Self-intersection of the
  fallback stream in tidal disruption events},} \mnras, 492, 686,
  \dodoi{10.1093/mnras/stz3405}

\bibitem[{W.~P. {Maksym} {et~al.}(2013){Maksym}, {Ulmer}, {Eracleous},
  {Guennou}, \& {Ho}}]{2013MNRAS.435.1904M}
{Maksym}, W.~P., {Ulmer}, M.~P., {Eracleous}, M.~C., {Guennou}, L., \& {Ho},
  L.~C. 2013, \bibinfo{title}{{A tidal flare candidate in Abell 1795},} \mnras,
  435, 1904, \dodoi{10.1093/mnras/stt1379}

\bibitem[{D.~C. Martin {et~al.}(2005)Martin, Fanson, Schiminovich, Morrissey,
  Friedman, Barlow, Conrow, Grange, Jelinsky, Milliard, Siegmund, Bianchi,
  Byun, Donas, Forster, Heckman, Lee, Madore, Malina, Neff, Rich, Small,
  Surber, Szalay, Welsh, \& Wyder}]{martin2005}
Martin, D.~C., Fanson, J., Schiminovich, D., {et~al.} 2005, \bibinfo{title}{The
  {Galaxy} {Evolution} {Explorer}: {A} {Space} {Ultraviolet} {Survey}
  {Mission},} The Astrophysical Journal, 619, L1, \dodoi{10.1086/426387}

\bibitem[{F.~J. {Masci} {et~al.}(2019){Masci}, {Laher}, {Rusholme}, {Shupe},
  {Groom}, {Surace}, {Jackson}, {Monkewitz}, {Beck}, {Flynn}, {Terek},
  {Landry}, {Hacopians}, {Desai}, {Howell}, {Brooke}, {Imel}, {Wachter}, {Ye},
  {Lin}, {Cenko}, {Cunningham}, {Rebbapragada}, {Bue}, {Miller}, {Mahabal},
  {Bellm}, {Patterson}, {Juri{\'c}}, {Golkhou}, {Ofek}, {Walters}, {Graham},
  {Kasliwal}, {Dekany}, {Kupfer}, {Burdge}, {Cannella}, {Barlow}, {Van
  Sistine}, {Giomi}, {Fremling}, {Blagorodnova}, {Levitan}, {Riddle}, {Smith},
  {Helou}, {Prince}, \& {Kulkarni}}]{masci2019}
{Masci}, F.~J., {Laher}, R.~R., {Rusholme}, B., {et~al.} 2019,
  \bibinfo{title}{{The Zwicky Transient Facility: Data Processing, Products,
  and Archive},} \pasp, 131, 018003, \dodoi{10.1088/1538-3873/aae8ac}

\bibitem[{T. {Matsumoto} {\&} T. {Piran}(2026){Matsumoto} \&
  {Piran}}]{matsumoto_and_piran2026}
{Matsumoto}, T., \& {Piran}, T. 2026, \bibinfo{title}{{On the Faint Early-time
  Radio and X-Ray Emissions in TDE2025aarm},} \apjl, 1007, L16,
  \dodoi{10.3847/2041-8213/ae8cf9}

\bibitem[{N.~J. {McConnell} {\&} C.-P. {Ma}(2013){McConnell} \&
  {Ma}}]{McConnell_2013_Msigma}
{McConnell}, N.~J., \& {Ma}, C.-P. 2013, \bibinfo{title}{{Revisiting the
  Scaling Relations of Black Hole Masses and Host Galaxy Properties},} \apj,
  764, 184, \dodoi{10.1088/0004-637X/764/2/184}

\bibitem[{R.~M. {McDermid} {et~al.}(2006){McDermid}, {Emsellem}, {Shapiro},
  {Bacon}, {Bureau}, {Cappellari}, {Davies}, {de Zeeuw}, {Falc{\'o}n-Barroso},
  {Krajnovi{\'c}}, \& et~al.}]{SAURON8_2006}
{McDermid}, R.~M., {Emsellem}, E., {Shapiro}, K.~L., {et~al.} 2006,
  \bibinfo{title}{{The SAURON project - VIII. OASIS/CFHT integral-field
  spectroscopy of elliptical and lenticular galaxy centres},} \mnras, 373, 906,
  \dodoi{10.1111/j.1365-2966.2006.11065.x}

\bibitem[{R.~M. {McDermid} {et~al.}(2015){McDermid}, {Alatalo}, {Blitz},
  {Bournaud}, {Bureau}, {Cappellari}, {Crocker}, {Davies}, {Davis}, {de Zeeuw},
  \& et~al.}]{McDermid2015}
{McDermid}, R.~M., {Alatalo}, K., {Blitz}, L., {et~al.} 2015,
  \bibinfo{title}{{The ATLAS$^{3D}$ Project - XXX. Star formation histories and
  stellar population scaling relations of early-type galaxies},} \mnras, 448,
  3484, \dodoi{10.1093/mnras/stv105}

\bibitem[{B.~D. {Metzger} {\&} N.~C. {Stone}(2016){Metzger} \&
  {Stone}}]{metzger16_reprocessing}
{Metzger}, B.~D., \& {Stone}, N.~C. 2016, \bibinfo{title}{{A bright year for
  tidal disruptions},} \mnras, 461, 948, \dodoi{10.1093/mnras/stw1394}

\bibitem[{J.~S. Miller {\&} R.~P.~S. Stone(1994)Miller \&
  Stone}]{MillerStone1994}
Miller, J.~S., \& Stone, R. P.~S. 1994, Lick Observatory Technical Report 66,
  Tech. Rep.~66, University of California.
\newblock \url{https://mthamilton.ucolick.org/techdocs/LOTR/LOTR66.pdf}

\bibitem[{B. {Mockler} {et~al.}(2019){Mockler}, {Guillochon}, \&
  {Ramirez-Ruiz}}]{Mockler2019}
{Mockler}, B., {Guillochon}, J., \& {Ramirez-Ruiz}, E. 2019,
  \bibinfo{title}{{Weighing Black Holes Using Tidal Disruption Events},} \apj,
  872, 151, \dodoi{10.3847/1538-4357/ab010f}

\bibitem[{B. {Mockler} {et~al.}(2026){Mockler}, {Khatami}, {Kasen}, {Huang}, \&
  {Piro}}]{2026ApJ..1005L...6M}
{Mockler}, B., {Khatami}, D., {Kasen}, D., {Huang}, X., \& {Piro}, A.~L. 2026,
  \bibinfo{title}{{The Light Curve of Wind-reprocessed Tidal Disruption
  Events},} \apjl, 1005, L6, \dodoi{10.3847/2041-8213/ae7c6b}

\bibitem[{P. Morrissey {et~al.}(2007)Morrissey, Conrow, Barlow, Small, Seibert,
  Wyder, Budavári, Arnouts, Friedman, Forster, Martin, Neff, Schiminovich,
  Bianchi, Donas, Heckman, Lee, Madore, Milliard, Rich, Szalay, Welsh, \&
  Yi}]{morrissey2007}
Morrissey, P., Conrow, T., Barlow, T.~A., {et~al.} 2007, \bibinfo{title}{The
  {Calibration} and {Data} {Products} of {GALEX},} The Astrophysical Journal
  Supplement Series, 173, 682, \dodoi{10.1086/520512}

\bibitem[{P. {Morrissey} {et~al.}(2018){Morrissey}, {Matuszewski}, {Martin},
  {Neill}, {Epps}, {Fucik}, {Weber}, {Darvish}, {Adkins}, {Allen}, {Bartos},
  {Belicki}, {Cabak}, {Callahan}, {Cowley}, {Crabill}, {Deich}, {Delecroix},
  {Doppman}, {Hilyard}, {James}, {Kaye}, {Kokorowski}, {Kwok}, {Lanclos},
  {Milner}, {Moore}, {O'Sullivan}, {Parihar}, {Park}, {Phillips}, {Rizzi},
  {Rockosi}, {Rodriguez}, {Salaun}, {Seaman}, {Sheikh}, {Weiss}, \&
  {Zarzaca}}]{Morrissey_2018_KCWI}
{Morrissey}, P., {Matuszewski}, M., {Martin}, D.~C., {et~al.} 2018,
  \bibinfo{title}{{The Keck Cosmic Web Imager Integral Field Spectrograph},}
  \apj, 864, 93, \dodoi{10.3847/1538-4357/aad597}

\bibitem[{N. {Neumayer} {et~al.}(2020){Neumayer}, {Seth}, \&
  {B{\"o}ker}}]{Neumayer_2020_NSCrev}
{Neumayer}, N., {Seth}, A., \& {B{\"o}ker}, T. 2020, \bibinfo{title}{{Nuclear
  star clusters},} \aapr, 28, 4, \dodoi{10.1007/s00159-020-00125-0}

\bibitem[{M. {Nicholl} {et~al.}(2020){Nicholl}, {Wevers}, {Oates}, {Alexander},
  {Leloudas}, {Onori}, {Jerkstrand}, {Gomez}, {Campana}, {Arcavi},
  {Charalampopoulos}, {Gromadzki}, {Ihanec}, {Jonker}, {Lawrence}, {Mandel},
  {Schulze}, {Short}, {Burke}, {McCully}, {Hiramatsu}, {Howell}, {Pellegrino},
  {Abbot}, {Anderson}, {Berger}, {Blanchard}, {Cannizzaro}, {Chen},
  {Dennefeld}, {Galbany}, {Gonz{\'a}lez-Gait{\'a}n}, {Hosseinzadeh}, {Inserra},
  {Irani}, {Kuin}, {M{\"u}ller-Bravo}, {Pineda}, {Ross}, {Roy}, {Smartt},
  {Smith}, {Tucker}, {Wyrzykowski}, \& {Young}}]{Nicholl2020}
{Nicholl}, M., {Wevers}, T., {Oates}, S.~R., {et~al.} 2020, \bibinfo{title}{{An
  outflow powers the optical rise of the nearby, fast-evolving tidal disruption
  event AT2019qiz},} \mnras, 499, 482, \dodoi{10.1093/mnras/staa2824}

\bibitem[{D. {O'Neill} {et~al.}(2025){O'Neill}, {Ackley}, {Dyer}, {Lyman},
  {Ulaczyk}, {Steeghs}, {Galloway}, {Dhillon}, {O'Brien}, {Ramsay}, {Noysena},
  {Kotak}, {Breton}, {Casares}, {Nuttall}, {Godson}, {Killestein}, {Kumar}, \&
  {Pursiainen}}]{oneill2025}
{O'Neill}, D., {Ackley}, K., {Dyer}, M., {et~al.} 2025, \bibinfo{title}{{GOTO
  Transient Discovery Report for 2025-10-17},} Transient Name Server Discovery
  Report, 2025-4156, 1

\bibitem[{K.~C. {Patra} {et~al.}(2025){Patra}, {Foley}, {Earl}, {Davis},
  {Ramirez-Ruiz}, {Villar}, {Gomez}, {French}, {Taggart}, {Arunachalam},
  {Macias}, {Kaur}, \& {Tinyanont}}]{patra2025jwstkeckobservationsoffnuclear}
{Patra}, K.~C., {Foley}, R.~J., {Earl}, N., {et~al.} 2025,
  \bibinfo{title}{{JWST and Keck Observations of the Off-Nuclear TDE AT
  2024tvd: A Massive Nuclear Star Cluster and Minor-Merger Origin for its Black
  Hole},} arXiv e-prints, arXiv:2510.12572, \dodoi{10.48550/arXiv.2510.12572}

\bibitem[{K.~C. {Patra} {et~al.}(2026){Patra}, {Liepold}, {Earl}, {Foley},
  {Ma}, {Gomez}, {Davis}, {Ramirez-Ruiz}, {French}, {Walsh}, {Kaur}, {Taggart},
  {Candanoza}, {Villar}, {Arunachalam}, {Macias}, \&
  {Tinyanont}}]{2026arXiv260416093P}
{Patra}, K.~C., {Liepold}, E.~R., {Earl}, N., {et~al.} 2026,
  \bibinfo{title}{{JWST and Keck observations of the off-nuclear tidal
  disruption event TDE 2025abcr: An evolving reprocessing layer},} arXiv
  e-prints, arXiv:2604.16093, \dodoi{10.48550/arXiv.2604.16093}

\bibitem[{H. {Pfister} {et~al.}(2020){Pfister}, {Volonteri}, {Dai}, \&
  {Colpi}}]{Pfister_2020_tderate_highz}
{Pfister}, H., {Volonteri}, M., {Dai}, J.~L., \& {Colpi}, M. 2020,
  \bibinfo{title}{{Enhancement of the tidal disruption event rate in galaxies
  with a nuclear star cluster: from dwarfs to ellipticals},} \mnras, 497, 2276,
  \dodoi{10.1093/mnras/staa1962}

\bibitem[{T. {Piran} {et~al.}(2015){Piran}, {Svirski}, {Krolik}, {Cheng}, \&
  {Shiokawa}}]{Piran_etal_2015}
{Piran}, T., {Svirski}, G., {Krolik}, J., {Cheng}, R.~M., \& {Shiokawa}, H.
  2015, \bibinfo{title}{{‧Disk Formation Versus Disk
  Accretion{\textemdash}What Powers Tidal Disruption Events?},} \apj, 806, 164,
  \dodoi{10.1088/0004-637X/806/2/164}

\bibitem[{J. {Prochaska} {et~al.}(2020){Prochaska}, {Hennawi}, {Westfall},
  {Cooke}, {Wang}, {Hsyu}, {Davies}, {Farina}, \& {Pelliccia}}]{prochaska2020}
{Prochaska}, J., {Hennawi}, J., {Westfall}, K., {et~al.} 2020,
  \bibinfo{title}{{PypeIt: The Python Spectroscopic Data Reduction Pipeline},}
  The Journal of Open Source Software, 5, 2308, \dodoi{10.21105/joss.02308}

\bibitem[{J.~X. {Prochaska} {et~al.}(2020){Prochaska}, {Hennawi}, {Cooke},
  {Westfall}, {Wang}, {EmAstro}, {Tiffanyhsyu}, {Wasserman}, {Villaume},
  {Marijana777}, {Schindler}, {Young}, {Simha}, {Wilde}, {Tejos}, {Isbell},
  {Fl{\"o}rs}, {Sandford}, {Vasovi{\'c}}, {Betts}, \& {Holden}}]{pypeit:zenodo}
{Prochaska}, J.~X., {Hennawi}, J., {Cooke}, R., {et~al.} 2020, {pypeit/PypeIt:
  Release 1.0.0}, v1.0.0 Zenodo, \dodoi{10.5281/zenodo.3743493}

\bibitem[{M.~J. {Rees}(1988){Rees}}]{Rees_1988}
{Rees}, M.~J. 1988, \bibinfo{title}{{Tidal disruption of stars by black holes
  of {}10$^{6}$-{}10$^{8}$ solar masses in nearby galaxies},} \nat, 333, 523,
  \dodoi{10.1038/333523a0}

\bibitem[{A. {Rest} {et~al.}(2005){Rest}, {Stubbs}, {Becker}, {Miknaitis},
  {Miceli}, {Covarrubias}, {Hawley}, {Smith}, {Suntzeff}, {Olsen}, {Prieto},
  {Hiriart}, {Welch}, {Cook}, {Nikolaev}, {Huber}, {Prochtor}, {Clocchiatti},
  {Minniti}, {Garg}, {Challis}, {Keller}, \& {Schmidt}}]{Rest05}
{Rest}, A., {Stubbs}, C., {Becker}, A.~C., {et~al.} 2005,
  \bibinfo{title}{{Testing LMC Microlensing Scenarios: The Discrimination Power
  of the SuperMACHO Microlensing Survey},} \apj, 634, 1103,
  \dodoi{10.1086/497060}

\bibitem[{A. {Rest} {et~al.}(2014){Rest}, {Scolnic}, {Foley}, {Huber},
  {Chornock}, {Narayan}, {Tonry}, {Berger}, {Soderberg}, {Stubbs}, {Riess},
  {Kirshner}, {Smartt}, {Schlafly}, {Rodney}, {Botticella}, {Brout}, {Challis},
  {Czekala}, {Drout}, {Hudson}, {Kotak}, {Leibler}, {Lunnan}, {Marion},
  {McCrum}, {Milisavljevic}, {Pastorello}, {Sanders}, {Smith}, {Stafford},
  {Thilker}, {Valenti}, {Wood-Vasey}, {Zheng}, {Burgett}, {Chambers},
  {Denneau}, {Draper}, {Flewelling}, {Hodapp}, {Kaiser}, {Kudritzki},
  {Magnier}, {Metcalfe}, {Price}, {Sweeney}, {Wainscoat}, \& {Waters}}]{Rest14}
{Rest}, A., {Scolnic}, D., {Foley}, R.~J., {et~al.} 2014,
  \bibinfo{title}{{Cosmological Constraints from Measurements of Type Ia
  Supernovae Discovered during the First 1.5 yr of the Pan-STARRS1 Survey},}
  \apj, 795, 44, \dodoi{10.1088/0004-637X/795/1/44}

\bibitem[{A. {Ricarte} {et~al.}(2021){Ricarte}, {Tremmel}, {Natarajan}, \&
  {Quinn}}]{Ricarte_2021_wandBHA}
{Ricarte}, A., {Tremmel}, M., {Natarajan}, P., \& {Quinn}, T. 2021,
  \bibinfo{title}{{Unveiling the Population of Wandering Black Holes via
  Electromagnetic Signatures},} \apjl, 916, L18,
  \dodoi{10.3847/2041-8213/ac1170}

\bibitem[{C. {Rodrigo} {\&} E. {Solano}(2020){Rodrigo} \&
  {Solano}}]{Rodrigo_2020_SVO}
{Rodrigo}, C., \& {Solano}, E. 2020, \bibinfo{title}{{The SVO Filter Profile
  Service},} in XIV.0 Scientific Meeting (virtual) of the Spanish Astronomical
  Society, 182

\bibitem[{C. {Rodrigo} {et~al.}(2012){Rodrigo}, {Solano}, \&
  {Bayo}}]{Rodrigo_2012_SVO}
{Rodrigo}, C., {Solano}, E., \& {Bayo}, A. 2012, {SVO Filter Profile Service
  Version 1.0},, IVOA Working Draft 15 October 2012
  \dodoi{10.5479/ADS/bib/2012ivoa.rept.1015R}

\bibitem[{C. {Rodrigo} {et~al.}(2024){Rodrigo}, {Cruz}, {Aguilar}, {Aller},
  {Solano}, {G{\'a}lvez-Ortiz}, {Jim{\'e}nez-Esteban}, {Mas-Buitrago}, {Bayo},
  {Cort{\'e}s-Contreras}, \& et~al.}]{Rodrigo_2024_SVO}
{Rodrigo}, C., {Cruz}, P., {Aguilar}, J.~F., {et~al.} 2024,
  \bibinfo{title}{{Photometric segregation of dwarf and giant FGK stars using
  the SVO Filter Profile Service and photometric tools},} \aap, 689, A93,
  \dodoi{10.1051/0004-6361/202449998}

\bibitem[{P.~W.~A. {Roming} {et~al.}(2005){Roming}, {Kennedy}, {Mason},
  {Nousek}, {Ahr}, {Bingham}, {Broos}, {Carter}, {Hancock}, {Huckle},
  {Hunsberger}, {Kawakami}, {Killough}, {Koch}, {McLelland}, {Smith}, {Smith},
  {Soto}, {Boyd}, {Breeveld}, {Holland}, {Ivanushkina}, {Pryzby}, {Still}, \&
  {Stock}}]{Roming_etal_2005}
{Roming}, P.~W.~A., {Kennedy}, T.~E., {Mason}, K.~O., {et~al.} 2005,
  \bibinfo{title}{{The Swift Ultra-Violet/Optical Telescope},} Space Science
  Reviews, 120, 95, \dodoi{10.1007/s11214-005-5095-4}

\bibitem[{N. {Roth} {\&} D. {Kasen}(2018){Roth} \& {Kasen}}]{Roth2018}
{Roth}, N., \& {Kasen}, D. 2018, \bibinfo{title}{{What Sets the Line Profiles
  in Tidal Disruption Events?},} \apj, 855, 54,
  \dodoi{10.3847/1538-4357/aaaec6}

\bibitem[{N. {Roth} {et~al.}(2016){Roth}, {Kasen}, {Guillochon}, \&
  {Ramirez-Ruiz}}]{Roth_2016_TDEs}
{Roth}, N., {Kasen}, D., {Guillochon}, J., \& {Ramirez-Ruiz}, E. 2016,
  \bibinfo{title}{{The X-Ray through Optical Fluxes and Line Strengths of Tidal
  Disruption Events},} \apj, 827, 3, \dodoi{10.3847/0004-637X/827/1/3}

\bibitem[{P.~L. {Schechter} {et~al.}(1993){Schechter}, {Mateo}, \&
  {Saha}}]{Schechter_1993}
{Schechter}, P.~L., {Mateo}, M., \& {Saha}, A. 1993, \bibinfo{title}{{DoPHOT, A
  CCD Photometry Program: Description and Tests},} \pasp, 105, 1342,
  \dodoi{10.1086/133316}

\bibitem[{E.~F. {Schlafly} {\&} D.~P. {Finkbeiner}(2011){Schlafly} \&
  {Finkbeiner}}]{Schlafly2011}
{Schlafly}, E.~F., \& {Finkbeiner}, D.~P. 2011, \bibinfo{title}{{Measuring
  Reddening with Sloan Digital Sky Survey Stellar Spectra and Recalibrating
  SFD},} \apj, 737, 103, \dodoi{10.1088/0004-637X/737/2/103}

\bibitem[{D. {Scolnic} {et~al.}(2015){Scolnic}, {Casertano}, {Riess}, {Rest},
  {Schlafly}, {Foley}, {Finkbeiner}, {Tang}, {Burgett}, {Chambers}, \&
  et~al.}]{supercal}
{Scolnic}, D., {Casertano}, S., {Riess}, A., {et~al.} 2015,
  \bibinfo{title}{{Supercal: Cross-calibration of Multiple Photometric Systems
  to Improve Cosmological Measurements with Type Ia Supernovae},} \apj, 815,
  117, \dodoi{10.1088/0004-637X/815/2/117}

\bibitem[{I. {Sfaradi} {et~al.}(2026){Sfaradi}, {Chornock}, {Yao},
  {Hammerstein}, {Somalwar}, {Margutti}, {Sears}, {Stein}, {LeBaron},
  {Goodwin}, {van Velzen}, {Graham}, {Alexander}, {Nayana A.}, {Berger},
  {Carney}, {Cendes}, {Christy}, {Golay}, {Lu}, {Miller-Jones}, {Ward},
  {Wiston}, {Chen}, {Kasliwal}, {Masci}, \& {Sollerman}}]{2026arXiv260935998S}
{Sfaradi}, I., {Chornock}, R., {Yao}, Y., {et~al.} 2026, \bibinfo{title}{{An
  Off-Nuclear Tidal Disruption Event Discovered At Late Times: The Case Of TDE
  2023mfm},} arXiv e-prints, arXiv:2609.35998,
  \dodoi{10.48550/arXiv.2609.35998}

\bibitem[{B.~J. {Shappee} {et~al.}(2014){Shappee}, {Prieto}, {Grupe},
  {Kochanek}, {Stanek}, {De Rosa}, {Mathur}, {Zu}, {Peterson}, {Pogge},
  {Komossa}, {Im}, {Jencson}, {Holoien}, {Basu}, {Beacom}, {Szczygie{\l}},
  {Brimacombe}, {Adams}, {Campillay}, {Choi}, {Contreras}, {Dietrich},
  {Dubberley}, {Elphick}, {Foale}, {Giustini}, {Gonzalez}, {Hawkins}, {Howell},
  {Hsiao}, {Koss}, {Leighly}, {Morrell}, {Mudd}, {Mullins}, {Nugent},
  {Parrent}, {Phillips}, {Pojmanski}, {Rosing}, {Ross}, {Sand}, {Terndrup},
  {Valenti}, {Walker}, \& {Yoon}}]{Shappee_etal_2014}
{Shappee}, B.~J., {Prieto}, J.~L., {Grupe}, D., {et~al.} 2014,
  \bibinfo{title}{{The Man behind the Curtain: X-Rays Drive the UV through NIR
  Variability in the 2013 Active Galactic Nucleus Outburst in NGC 2617},} ApJ,
  788, 48, \dodoi{10.1088/0004-637X/788/1/48}

\bibitem[{H. {Shiokawa} {et~al.}(2015){Shiokawa}, {Krolik}, {Cheng}, {Piran},
  \& {Noble}}]{Shiokawa_etal_2015}
{Shiokawa}, H., {Krolik}, J.~H., {Cheng}, R.~M., {Piran}, T., \& {Noble}, S.~C.
  2015, \bibinfo{title}{{General Relativistic Hydrodynamic Simulation of
  Accretion Flow from a Stellar Tidal Disruption},} \apj, 804, 85,
  \dodoi{10.1088/0004-637X/804/2/85}

\bibitem[{P. {Short} {et~al.}(2020){Short}, {Nicholl}, {Lawrence}, {Gomez},
  {Arcavi}, {Wevers}, {Leloudas}, {Schulze}, {Anderson}, {Berger}, {Blanchard},
  {Burke}, {Segura}, {Charalampopoulos}, {Chornock}, {Galbany}, {Gromadzki},
  {Herzog}, {Hiramatsu}, {Horne}, {Hosseinzadeh}, {Howell}, {Ihanec},
  {Inserra}, {Kankare}, {Maguire}, {McCully}, {M{\"u}ller Bravo}, {Onori},
  {Sollerman}, \& {Young}}]{Short_etal_2020}
{Short}, P., {Nicholl}, M., {Lawrence}, A., {et~al.} 2020, \bibinfo{title}{{The
  tidal disruption event AT 2018hyz - I. Double-peaked emission lines and a
  flat Balmer decrement},} \mnras, 498, 4119, \dodoi{10.1093/mnras/staa2065}

\bibitem[{M.~R. {Siebert} {et~al.}(2020){Siebert}, {Dimitriadis}, {Polin}, \&
  {Foley}}]{ucsc_spec_pipe}
{Siebert}, M.~R., {Dimitriadis}, G., {Polin}, A., \& {Foley}, R.~J. 2020,
  \bibinfo{title}{{Strong Calcium Emission Indicates that the
  Ultraviolet-flashing SN Ia 2019yvq Was the Result of a Sub-Chandrasekar-mass
  Double-detonation Explosion},} \apjl, 900, L27,
  \dodoi{10.3847/2041-8213/abae6e}

\bibitem[{J.~M. {Silverman} {et~al.}(2012){Silverman}, {Foley}, {Filippenko},
  {Ganeshalingam}, {Barth}, {Chornock}, {Griffith}, {Kong}, {Lee}, {Leonard},
  {Matheson}, {Miller}, {Steele}, {Barris}, {Bloom}, {Cobb}, {Coil},
  {Desroches}, {Gates}, {Ho}, {Jha}, {Kandrashoff}, {Li}, {Mandel}, {Modjaz},
  {Moore}, {Mostardi}, {Papenkova}, {Park}, {Perley}, {Poznanski}, {Reuter},
  {Scala}, {Serduke}, {Shields}, {Swift}, {Tonry}, {Van Dyk}, {Wang}, \&
  {Wong}}]{Silverman_2012}
{Silverman}, J.~M., {Foley}, R.~J., {Filippenko}, A.~V., {et~al.} 2012,
  \bibinfo{title}{{Berkeley Supernova Ia Program - I. Observations, data
  reduction and spectroscopic sample of 582 low-redshift Type Ia supernovae},}
  \mnras, 425, 1789, \dodoi{10.1111/j.1365-2966.2012.21270.x}

\bibitem[{A. {Simongini} {et~al.}(2026){Simongini}, {Kherlakian},
  {L{\'o}pez-Oramas}, {Becerra}, \& {Cerasole}}]{Simongini2026}
{Simongini}, A., {Kherlakian}, M., {L{\'o}pez-Oramas}, A., {Becerra}, J., \&
  {Cerasole}, D. 2026, \bibinfo{title}{{Early emission characterization of TDE
  2025aarm},} arXiv e-prints, arXiv:2603.20123,
  \dodoi{10.48550/arXiv.2603.20123}

\bibitem[{M.~P. {Smith} {et~al.}(2006){Smith}, {Nordsieck}, {Burgh},
  {Percival}, {Williams}, {O’Donohue}, {O’Connor}, \&
  {Schier}}]{2006SPIE.6269E..2AS}
{Smith}, M.~P., {Nordsieck}, K.~H., {Burgh}, E.~B., {et~al.} 2006,
  \bibinfo{title}{{The prime focus imaging spectrograph for the Southern
  African Large Telescope: structural and mechanical design and
  commissioning},} in \procspie, Vol. 6269, Society of Photo-Optical
  Instrumentation Engineers (SPIE) Conference Series, 62692A,
  \dodoi{10.1117/12.672415}

\bibitem[{J.~S. {Speagle}(2020){Speagle}}]{Speagle2020}
{Speagle}, J.~S. 2020, \bibinfo{title}{{DYNESTY: a dynamic nested sampling
  package for estimating Bayesian posteriors and evidences},} \mnras, 493,
  3132, \dodoi{10.1093/mnras/staa278}

\bibitem[{M. Stalevski {et~al.}(2012)Stalevski, Fritz, Baes, Nakos, \&
  Popovic}]{stalevski_3d_2012}
Stalevski, M., Fritz, J., Baes, M., Nakos, T., \& Popovic, L.~C. 2012,
  \bibinfo{title}{{3D} radiative transfer modelling of the dusty tori around
  active galactic nuclei as a clumpy two-phase medium,} Monthly Notices of the
  Royal Astronomical Society, 420, 2756,
  \dodoi{10.1111/j.1365-2966.2011.19775.x}

\bibitem[{M. Stalevski {et~al.}(2016)Stalevski, Ricci, Ueda, Lira, Fritz, \&
  Baes}]{stalevski_dust_2016}
Stalevski, M., Ricci, C., Ueda, Y., {et~al.} 2016, \bibinfo{title}{The dust
  covering factor in active galactic nuclei,} Monthly Notices of the Royal
  Astronomical Society, 458, 2288, \dodoi{10.1093/mnras/stw444}

\bibitem[{D. {Steeghs} {et~al.}(2022){Steeghs}, {Galloway}, {Ackley}, {Dyer},
  {Lyman}, {Ulaczyk}, {Cutter}, {Mong}, {Dhillon}, {O'Brien}, {Ramsay},
  {Poshyachinda}, {Kotak}, {Nuttall}, {Pall{\'e}}, {Breton}, {Pollacco},
  {Thrane}, {Aukkaravittayapun}, {Awiphan}, {Burhanudin}, {Chote}, {Chrimes},
  {Daw}, {Duffy}, {Eyles-Ferris}, {Gompertz}, {Heikkil{\"a}}, {Irawati},
  {Kennedy}, {Killestein}, {Kuncarayakti}, {Levan}, {Littlefair},
  {Makrygianni}, {Marsh}, {Mata-Sanchez}, {Mattila}, {Maund}, {McCormac},
  {Mkrtichian}, {Mullaney}, {Noysena}, {Patel}, {Rol}, {Sawangwit}, {Stanway},
  {Starling}, {Str{\o}m}, {Tooke}, {West}, {White}, \&
  {Wiersema}}]{steeghs2022}
{Steeghs}, D., {Galloway}, D.~K., {Ackley}, K., {et~al.} 2022,
  \bibinfo{title}{{The Gravitational-wave Optical Transient Observer (GOTO):
  prototype performance and prospects for transient science},} \mnras, 511,
  2405, \dodoi{10.1093/mnras/stac013}

\bibitem[{R. {Stein} {et~al.}(2026){Stein}, {Carney}, {Ward}, {Margutti},
  {Hall}, {Sfaradi}, {Andreoni}, {Charalampopoulos}, {Chornock}, {Gezari},
  {Mo}, {Yao}, {Anumarlapudi}, {Bellm}, {Bloom}, {Busmann}, {Caiazzo}, {Cenko},
  {Graham}, {Groom}, {Gruen}, {Hammerstein}, {Kaiser}, {Kasliwal}, {O'Connor},
  {Palmese}, {Purdum}, {Rastinejad}, {Riddle}, {Rusholme}, {Sollerman},
  {Somalwar}, \& {Veilleux}}]{2026arXiv260210180S}
{Stein}, R., {Carney}, J., {Ward}, C., {et~al.} 2026, \bibinfo{title}{{TDE
  2025abcr: A Tidal Disruption Event in the Outskirts of a Massive Galaxy},}
  \apjl, 1006, L57, \dodoi{10.3847/2041-8213/ae77f3}

\bibitem[{E. {Steinberg} {\&} N.~C. {Stone}(2024){Steinberg} \&
  {Stone}}]{steinberg_and_stone_2024}
{Steinberg}, E., \& {Stone}, N.~C. 2024, \bibinfo{title}{{Stream-disk shocks as
  the origins of peak light in tidal disruption events},} \nat, 625, 463,
  \dodoi{10.1038/s41586-023-06875-y}

\bibitem[{N.~C. {Stone} {\&} B.~D. {Metzger}(2016){Stone} \&
  {Metzger}}]{Stone_2016_TDE_MBH}
{Stone}, N.~C., \& {Metzger}, B.~D. 2016, \bibinfo{title}{{Rates of stellar
  tidal disruption as probes of the supermassive black hole mass function},}
  \mnras, 455, 859, \dodoi{10.1093/mnras/stv2281}

\bibitem[{L.~E. {Strubbe} {\&} E. {Quataert}(2009){Strubbe} \&
  {Quataert}}]{Strubbe_etal_2009}
{Strubbe}, L.~E., \& {Quataert}, E. 2009, \bibinfo{title}{{Optical flares from
  the tidal disruption of stars by massive black holes},} \mnras, 400, 2070,
  \dodoi{10.1111/j.1365-2966.2009.15599.x}

\bibitem[{H.~I. Teplitz {et~al.}(2018)Teplitz, Howell, Desai, \& {IRSA
  Team}}]{teplitz2018}
Teplitz, H.~I., Howell, J., Desai, V., \& {IRSA Team}. 2018, The {NASA}/{IPAC}
  {Infrared} {Science} {Archive}.
\newblock \url{https://ui.adsabs.harvard.edu/abs/2018cwla.conf...25T}

\bibitem[{S. {Tinyanont} {et~al.}(2024){Tinyanont}, {Foley}, {Taggart},
  {Davis}, {LeBaron}, {Andrews}, {Bustamante-Rosell}, {Camacho-Neves},
  {Chornock}, {Coulter}, {Galbany}, {Jha}, {Kilpatrick}, {Kwok}, {Larison},
  {Pierel}, {Siebert}, {Aldering}, {Auchettl}, {Bloom}, {Dhawan}, {Filippenko},
  {French}, {Gagliano}, {Grayling}, {Howell}, {Jacobson-Gal{\'a}n}, {Jones},
  {Le Saux}, {Macias}, {Mandel}, {McCully}, {Padilla Gonzalez}, {Rest}, {Rho},
  {Rojas-Bravo}, {Skrutskie}, {Thorp}, {Wang}, \& {Ward}}]{Tinyanont2024}
{Tinyanont}, S., {Foley}, R.~J., {Taggart}, K., {et~al.} 2024,
  \bibinfo{title}{{Keck Infrared Transient Survey. I. Survey Description and
  Data Release 1},} \pasp, 136, 014201, \dodoi{10.1088/1538-3873/ad1b39}

\bibitem[{M. {Tremmel} {et~al.}(2018){Tremmel}, {Governato}, {Volonteri},
  {Pontzen}, \& {Quinn}}]{Tremmel_2018_wandMBH}
{Tremmel}, M., {Governato}, F., {Volonteri}, M., {Pontzen}, A., \& {Quinn},
  T.~R. 2018, \bibinfo{title}{{Wandering Supermassive Black Holes in
  Milky-Way-mass Halos},} \apjl, 857, L22, \dodoi{10.3847/2041-8213/aabc0a}

\bibitem[{T.~P.~R. {van der Laan} {et~al.}(2011){van der Laan}, {Schinnerer},
  {Boone}, {Garc{\'\i}a-Burillo}, {Combes}, {Haan}, {Leon}, {Hunt}, \&
  {Baker}}]{NUGA_2011}
{van der Laan}, T.~P.~R., {Schinnerer}, E., {Boone}, F., {et~al.} 2011,
  \bibinfo{title}{{Molecular gas in NUclei of GAlaxies (NUGA). XV. Molecular
  gas kinematics in the inner 3 kpc of NGC 6951},} \aap, 529, A45,
  \dodoi{10.1051/0004-6361/201014488}

\bibitem[{S. {van Velzen} {et~al.}(2016){van Velzen}, {Mendez}, {Krolik}, \&
  {Gorjian}}]{vanvelzen_2016_TDedust}
{van Velzen}, S., {Mendez}, A.~J., {Krolik}, J.~H., \& {Gorjian}, V. 2016,
  \bibinfo{title}{{Discovery of Transient Infrared Emission from Dust Heated by
  Stellar Tidal Disruption Flares},} \apj, 829, 19,
  \dodoi{10.3847/0004-637X/829/1/19}

\bibitem[{S. {van Velzen} {et~al.}(2021){van Velzen}, {Gezari}, {Hammerstein},
  {Roth}, {Frederick}, {Ward}, {Hung}, {Cenko}, {Stein}, {Perley}, {Taggart},
  {Foley}, {Sollerman}, {Blagorodnova}, {Andreoni}, {Bellm}, {Brinnel}, {De},
  {Dekany}, {Feeney}, {Fremling}, {Giomi}, {Golkhou}, {Graham}, {Ho},
  {Kasliwal}, {Kilpatrick}, {Kulkarni}, {Kupfer}, {Laher}, {Mahabal}, {Masci},
  {Miller}, {Nordin}, {Riddle}, {Rusholme}, {van Santen}, {Sharma}, {Shupe}, \&
  {Soumagnac}}]{vanvelzen_2021_TDEclass}
{van Velzen}, S., {Gezari}, S., {Hammerstein}, E., {et~al.} 2021,
  \bibinfo{title}{{Seventeen Tidal Disruption Events from the First Half of ZTF
  Survey Observations: Entering a New Era of Population Studies},} \apj, 908,
  4, \dodoi{10.3847/1538-4357/abc258}

\bibitem[{A. {Vazdekis} {et~al.}(2016){Vazdekis}, {Koleva}, {Ricciardelli},
  {R{\"o}ck}, \& {Falc{\'o}n-Barroso}}]{Vazdekis_2016_emiles}
{Vazdekis}, A., {Koleva}, M., {Ricciardelli}, E., {R{\"o}ck}, B., \&
  {Falc{\'o}n-Barroso}, J. 2016, \bibinfo{title}{{UV-extended E-MILES stellar
  population models: young components in massive early-type galaxies},} \mnras,
  463, 3409, \dodoi{10.1093/mnras/stw2231}

\bibitem[{M. {Volonteri} {\&} R. {Perna}(2005){Volonteri} \&
  {Perna}}]{Volonteri_Perna_2005_ejectMBH}
{Volonteri}, M., \& {Perna}, R. 2005, \bibinfo{title}{{Dynamical evolution of
  intermediate-mass black holes and their observable signatures in the nearby
  Universe},} \mnras, 358, 913, \dodoi{10.1111/j.1365-2966.2005.08832.x}

\bibitem[{J.~C. {Wilson} {et~al.}(2004){Wilson}, {Henderson}, {Herter},
  {Matthews}, {Skrutskie}, {Adams}, {Moon}, {Smith}, {Gautier}, {Ressler},
  {Soifer}, {Lin}, {Howard}, {LaMarr}, {Stolberg}, \& {Zink}}]{Wilson2004}
{Wilson}, J.~C., {Henderson}, C.~P., {Herter}, T.~L., {et~al.} 2004,
  \bibinfo{title}{{Mass producing an efficient NIR spectrograph},} in Society
  of Photo-Optical Instrumentation Engineers (SPIE) Conference Series, Vol.
  5492, Ground-based Instrumentation for Astronomy, ed. A.~F.~M. {Moorwood} \&
  M.~{Iye}, 1295--1305, \dodoi{10.1117/12.550925}

\bibitem[{E.~L. Wright {et~al.}(2010)Wright, Eisenhardt, Mainzer, Ressler,
  Cutri, Jarrett, Kirkpatrick, Padgett, McMillan, Skrutskie, Stanford, Cohen,
  Walker, Mather, Leisawitz, Gautier, McLean, Benford, Lonsdale, Blain, Mendez,
  Irace, Duval, Liu, Royer, Heinrichsen, Howard, Shannon, Kendall, Walsh,
  Larsen, Cardon, Schick, Schwalm, Abid, Fabinsky, Naes, \&
  Tsai}]{wrightetal2010}
Wright, E.~L., Eisenhardt, P. R.~M., Mainzer, A.~K., {et~al.} 2010,
  \bibinfo{title}{The {{Wide-field Infrared Survey Explorer}} ({{WISE}}):
  {{Mission Description}} and {{Initial On-orbit Performance}},} The
  Astronomical Journal, 140, 1868, \dodoi{10.1088/0004-6256/140/6/1868}

\bibitem[{G. Yang {et~al.}(2020)Yang, Boquien, Buat, Burgarella, Ciesla, Duras,
  Stalevski, Brandt, \& Papovich}]{yang_x-cigale_2020}
Yang, G., Boquien, M., Buat, V., {et~al.} 2020, \bibinfo{title}{X-{CIGALE}:
  fitting {AGN}/galaxy {SEDs} from {X}-ray to infrared,}
  \dodoi{10.48550/ARXIV.2001.08263}

\bibitem[{G. Yang {et~al.}(2022)Yang, Boquien, Brandt, Buat, Burgarella,
  Ciesla, Lehmer, Małek, Mountrichas, Papovich, Pons, Stalevski, Theulé, \&
  Zhu}]{yang_fitting_2022}
Yang, G., Boquien, M., Brandt, W.~N., {et~al.} 2022, \bibinfo{title}{Fitting
  {AGN}/{Galaxy} {X}-{Ray}-to-radio {SEDs} with {CIGALE} and {Improvement} of
  the {Code},} The Astrophysical Journal, 927, 192,
  \dodoi{10.3847/1538-4357/ac4971}

\bibitem[{Y. {Yao} {et~al.}(2023){Yao}, {Ravi}, {Gezari}, {van Velzen}, {Lu},
  {Schulze}, {Somalwar}, {Kulkarni}, {Hammerstein}, {Nicholl}, {Graham},
  {Perley}, {Cenko}, {Stein}, {Ricarte}, {Chadayammuri}, {Quataert}, {Bellm},
  {Bloom}, {Dekany}, {Drake}, {Groom}, {Mahabal}, {Prince}, {Riddle},
  {Rusholme}, {Sharma}, {Sollerman}, \& {Yan}}]{Yao_Yuhan_2023_TDEs}
{Yao}, Y., {Ravi}, V., {Gezari}, S., {et~al.} 2023, \bibinfo{title}{{Tidal
  Disruption Event Demographics with the Zwicky Transient Facility: Volumetric
  Rates, Luminosity Function, and Implications for the Local Black Hole Mass
  Function},} \apjl, 955, L6, \dodoi{10.3847/2041-8213/acf216}

\bibitem[{Y. {Yao} {et~al.}(2025){Yao}, {Chornock}, {Ward}, {Hammerstein},
  {Sfaradi}, {Margutti}, {Kelley}, {Lu}, {Liu}, {Wise}, {Sollerman},
  {Alexander}, {Bellm}, {Drake}, {Fremling}, {Gilfanov}, {Graham}, {Groom},
  {Hinds}, {Kulkarni}, {Miller}, {Miller-Jones}, {Nicholl}, {Perley}, {Purdum},
  {Ravi}, {Rich}, {Rehemtulla}, {Riddle}, {Smith}, {Stein}, {Sunyaev}, {van
  Velzen}, \& {Wold}}]{Yao_Yuhan_2025_24tvd}
{Yao}, Y., {Chornock}, R., {Ward}, C., {et~al.} 2025, \bibinfo{title}{{A
  Massive Black Hole 0.8 kpc from the Host Nucleus Revealed by the Offset Tidal
  Disruption Event AT2024tvd},} \apjl, 985, L48,
  \dodoi{10.3847/2041-8213/add7de}

\bibitem[{A. {Zenteno} {et~al.}(2025){Zenteno}, {Kluge}, {Kharkrang},
  {Hernandez-Lang}, {Damke}, {Saro}, {Monteiro-Oliveira}, {Carrasco},
  {Salvato}, {Comparat}, \& et~al.}]{zenteno25}
{Zenteno}, A., {Kluge}, M., {Kharkrang}, R., {et~al.} 2025,
  \bibinfo{title}{{The dynamical state of eROSITA clusters and its impact on
  the brightest cluster galaxy luminosity},} \aap, 698, A171,
  \dodoi{10.1051/0004-6361/202452440}

\bibitem[{S. {Zhong}(2025){Zhong}}]{Zhong2025}
{Zhong}, S. 2025, \bibinfo{title}{{Modeling the UV/Optical Light Curve of
  Re-brightening Tidal Disruption Events},} \apj, 983, 131,
  \dodoi{10.3847/1538-4357/adc005}

\end{thebibliography}
\bibliographystyle{aasjournalv7.1}

\begin{appendix}

\section{Additional Tables and Figures}
\label{sec:tables_figs}

\begin{figure}
\centering
\includegraphics[width=.9\columnwidth]{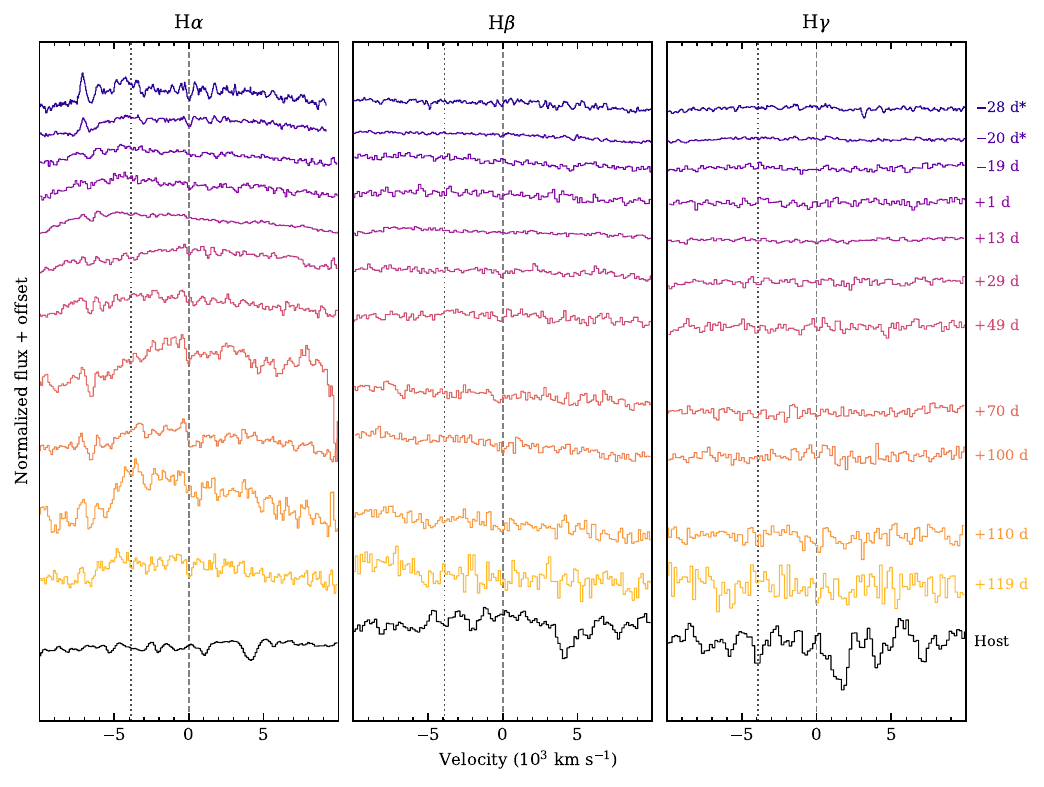}
\caption{H$\alpha$, H$\beta$, and H$\gamma$ regions of the host-subtracted Kast and SALT spectra of TDE~2025aarm and of the late-time host-galaxy spectrum used for the host subtraction (black, bottom), in velocity space. SALT spectra are marked with an asterisk; all others are from Kast. Each spectrum is labeled with its rest-frame phase, divided by a linear continuum fitted to line-free regions, and offset vertically. The host spectrum is stretched vertically by a factor of 3 for visibility. The dashed line marks zero velocity, and the dotted line marks $-3900$\,km\,s$^{-1}$, the velocity of the narrow absorption reported in X-Shooter spectra by \citet{Aamer2026}. We do not see a clear absorption feature at this velocity in any line, either in the TDE spectra or in the host spectrum.}
\label{fig:balmer}
\end{figure}

\begin{table}[ht!]
\centering
\caption{Log of spectroscopic observations of TDE~2025aarm.}
\label{tab:speclog}
\footnotesize
\setlength{\tabcolsep}{4pt}
\begin{tabular}{lccl}
\hline\hline
UT Date & MJD & Rest-frame phase (d) & Telescope/Instrument \\
\hline
2025-10-31 & 60980 & $-28$  & SALT/RSS \\
2025-11-09 & 60988 & $-20$  & SALT/RSS \\
2025-11-10 & 60989 & $-19$  & Shane/Kast \\
2025-11-29 & 61008 & $0$    & Keck\,II/NIRES \\
2025-11-30 & 61009 & $+1$   & Shane/Kast \\
2025-12-13 & 61022 & $+13$  & Shane/Kast \\
2025-12-29 & 61038 & $+29$  & Shane/Kast \\
2026-01-07 & 61047 & $+38$  & Keck\,II/NIRES \\
2026-01-18 & 61058 & $+49$  & Shane/Kast \\
2026-02-08 & 61079 & $+70$  & Shane/Kast \\
2026-03-06 & 61105 & $+96$  & Keck\,II/NIRES \\
2026-03-11 & 61110 & $+100$ & Shane/Kast \\
2026-03-21 & 61120 & $+110$ & Shane/Kast \\
2026-03-30 & 61129 & $+119$ & Shane/Kast \\
2026-09-10 & 61293 & $+281$ & Shane/Kast$^{a}$ \\
2026-10-15 & 61328 & $+315$ & Keck\,II/KCWI$^{b}$ \\
\hline
\end{tabular}
\tablecomments{Phases are in the rest frame relative to the $g$-band peak (MJD 61008.4). $^{a}$Host-galaxy spectrum, used as the template for the host subtraction of the Kast and SALT spectra. $^{b}$Integral-field spectroscopy of the host galaxy.}
\end{table}

\begin{table}[ht!]
\centering
\caption{Priors for the MOSFiT \texttt{tde} model.}
\label{tab:mosfit_priors}
\footnotesize
\setlength{\tabcolsep}{4pt}
\begin{tabular}{lll}
\hline\hline
Parameter & Range & Prior \\
\hline
$M_{\rm BH}$ ($M_\odot$) & $5\times10^{4}$--$5\times10^{8}$ & Log-flat \\
$M_\star$ ($M_\odot$) & 0.01--30 & Kroupa IMF$^{a}$ \\
$b$ (scaled impact parameter) & 0--2 & Flat \\
$\epsilon$ (efficiency) & $10^{-4}$--0.4 & Log-flat \\
$T_{\rm viscous}$ (days) & $10^{-3}$--$10^{2}$ & Log-flat \\
$R_{\rm ph,0}$ & $10^{-4}$--$10^{4}$ & Log-flat \\
$l_{\rm ph}$ & 0--2 & Flat \\
$t_{\rm exp}$ (days)$^{b}$ & $-500$--0 & Flat \\
$\sigma$ & $10^{-3}$--$10^{2}$ & Log-flat \\
\hline
\end{tabular}
\tablecomments{The Milky Way extinction, the host-galaxy column density (computed from the adopted host $E(B-V)$), and the luminosity distance are fixed (Sections~\ref{sec:introduction} and \ref{sec:observations}). $^{a}$\citet{Kroupa2001}, truncated to the range shown. $^{b}$Disruption time relative to the first observation.}
\end{table}

\begin{figure*}
    \centering
    \includegraphics[width=.9\textwidth]{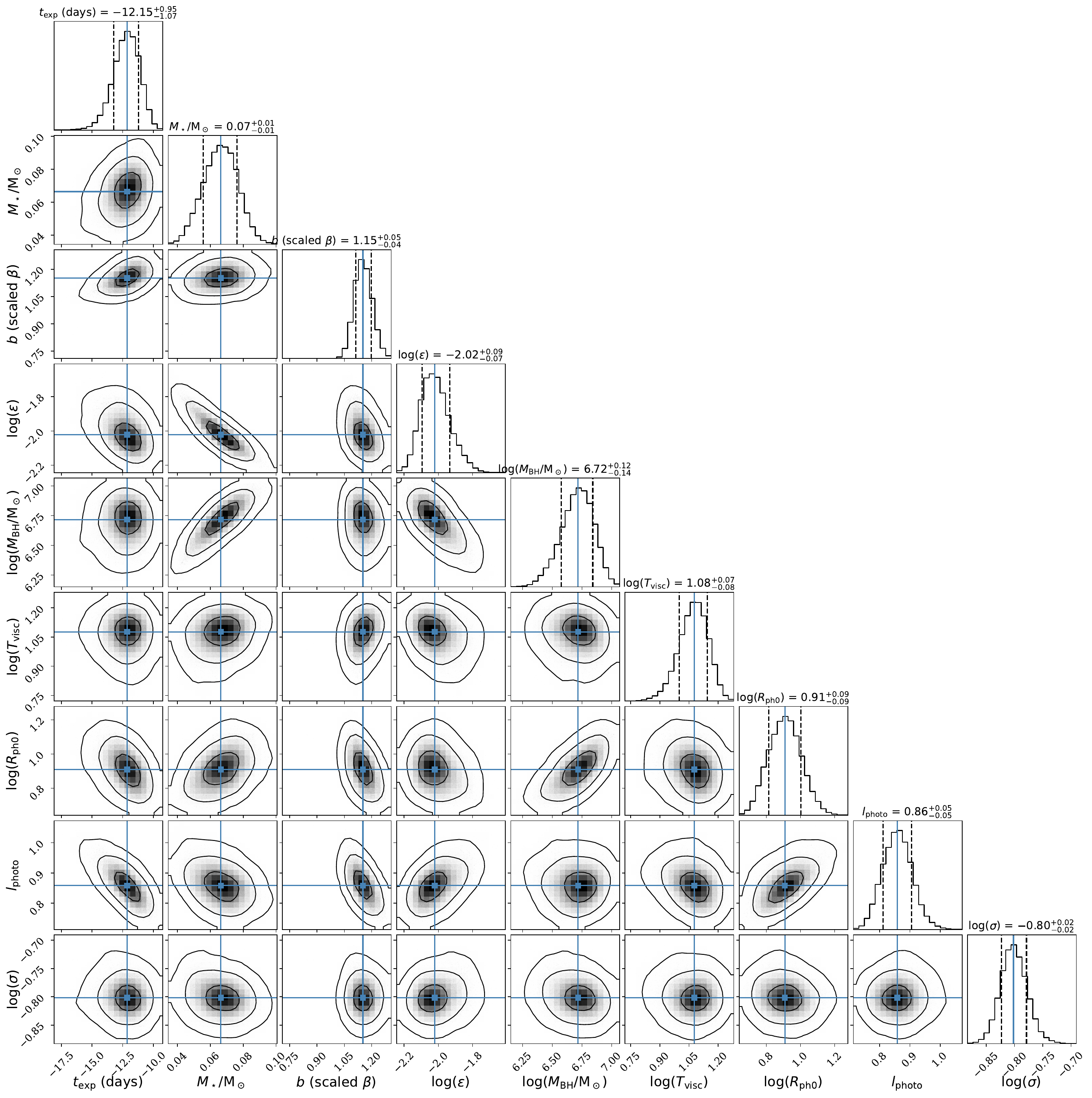}
    \caption{Posterior distributions of the \texttt{MOSFiT} \texttt{tde} model parameters for TDE~2025aarm. Uncertainties are statistical only and do not include the systematic uncertainties of the model \citep{Mockler2019}.}
    \label{fig:mosfitcorner}
\end{figure*}

\begin{table}[ht!]
    \centering
    \caption{Blackbody parameters for the primary epochs of TDE~2025aarm.}
    \label{tab:bb}
    \footnotesize
    \setlength{\tabcolsep}{4pt}
    \renewcommand{\arraystretch}{1.2}
    \begin{tabular}{ccccc}
        \hline\hline
        Date & Rest-frame phase & $T_{\rm BB}$ & $L_{\rm BB}$ & $R_{\rm BB}$ \\
        MJD & day & $10^{3}$\,K & $10^{43}$\,erg\,s$^{-1}$ & $10^{14}$\,cm \\
        \hline
        60979.79 & $-28.2$ & $23.9^{+2.0}_{-1.3}$ & $3.09^{+0.41}_{-0.30}$ & $3.65^{+0.27}_{-0.36}$ \\
        60983.35 & $-24.7$ & $24.1^{+1.6}_{-1.3}$ & $3.69^{+0.51}_{-0.40}$ & $3.93^{+0.24}_{-0.25}$ \\
        60984.14 & $-23.9$ & $23.9^{+2.3}_{-1.6}$ & $3.55^{+0.55}_{-0.38}$ & $3.89^{+0.36}_{-0.42}$ \\
        60986.89 & $-21.2$ & $25.0^{+1.1}_{-1.0}$ & $4.58^{+0.49}_{-0.40}$ & $4.05^{+0.14}_{-0.15}$ \\
        60989.80 & $-18.4$ & $22.5^{+0.8}_{-0.8}$ & $3.71^{+0.29}_{-0.26}$ & $4.50^{+0.17}_{-0.16}$ \\
        60999.48 & $-8.8$ & $20.0^{+1.0}_{-0.9}$ & $3.25^{+0.26}_{-0.23}$ & $5.35^{+0.37}_{-0.35}$ \\
        61004.45 & $-3.9$ & $19.6^{+0.6}_{-0.6}$ & $3.15^{+0.20}_{-0.18}$ & $5.47^{+0.17}_{-0.16}$ \\
        61008.06 & $-0.3$ & $18.4^{+0.7}_{-0.6}$ & $2.87^{+0.18}_{-0.16}$ & $5.91^{+0.29}_{-0.30}$ \\
        61020.37 & $+11.8$ & $17.2^{+0.8}_{-0.7}$ & $2.39^{+0.20}_{-0.18}$ & $6.21^{+0.35}_{-0.32}$ \\
        61023.46 & $+14.9$ & $17.5^{+0.7}_{-0.6}$ & $2.46^{+0.17}_{-0.15}$ & $6.04^{+0.30}_{-0.29}$ \\
        61026.82 & $+18.2$ & $17.5^{+0.4}_{-0.4}$ & $2.24^{+0.11}_{-0.10}$ & $5.77^{+0.15}_{-0.15}$ \\
        61028.35 & $+19.7$ & $16.9^{+0.6}_{-0.5}$ & $2.07^{+0.12}_{-0.10}$ & $5.99^{+0.27}_{-0.26}$ \\
        61033.19 & $+24.5$ & $17.7^{+0.5}_{-0.4}$ & $2.14^{+0.11}_{-0.10}$ & $5.54^{+0.15}_{-0.16}$ \\
        61038.99 & $+30.2$ & $17.8^{+0.5}_{-0.4}$ & $2.07^{+0.11}_{-0.10}$ & $5.40^{+0.15}_{-0.15}$ \\
        61043.86 & $+35.0$ & $17.9^{+0.5}_{-0.5}$ & $1.94^{+0.12}_{-0.11}$ & $5.13^{+0.17}_{-0.18}$ \\
        61058.66 & $+49.6$ & $16.7^{+0.8}_{-0.7}$ & $1.18^{+0.08}_{-0.07}$ & $4.59^{+0.30}_{-0.29}$ \\
        61073.57 & $+64.3$ & $16.9^{+0.7}_{-0.6}$ & $0.81^{+0.05}_{-0.05}$ & $3.73^{+0.22}_{-0.21}$ \\
        61078.51 & $+69.2$ & $17.0^{+0.6}_{-0.5}$ & $0.77^{+0.05}_{-0.04}$ & $3.62^{+0.14}_{-0.14}$ \\
        \hline
    \end{tabular}
    \tablecomments{Phases are given in the rest frame relative to the $g$-band peak at MJD 61008.4. Uncertainties are 68\% statistical intervals. Extinction uncertainties contribute an additional 3--5\% in $T_{\rm BB}$ and 10--17\% in $L_{\rm BB}$, and the distance uncertainty contributes 14\% in $L_{\rm BB}$ and 7\% in $R_{\rm BB}$.}
\end{table}

\section{Host-galaxy subtraction from optical and infrared spectra}

\twocolumngrid
\subsection{From optical Kast and SALT spectra}
\label{sec:optical_host_subtraction}

Each Kast/SALT spectrum was first registered to the template spectrum by minimizing the residuals around the Ca~H\&K, G-band, and Mg~$b$ absorption features while allowing for a small wavelength offset. We model the observed spectrum at epoch $i$ as 
\[
F_i(\lambda)=R_i(\lambda)\left[F_{\mathrm{TDE},i}(\lambda)+Q(\lambda)F_{\mathrm{host}}(\lambda)\right], 
\]
where $F_{\mathrm{host}}(\lambda)$ is the host template, $Q(\lambda)$ places the template on an absolute flux scale and is common to all epochs, and $R_i(\lambda)$ describes the wavelength-dependent throughput and slit losses of epoch $i$ relative to the template. The host amplitude $a_i(\lambda)\equiv R_i(\lambda)Q(\lambda)$ was measured independently in four host-dominated absorption regions (Ca~H\&K, G band, Mg~$b$, and the Ca~\textsc{ii} near-infrared triplet, at observed wavelengths of approximately 3975, 4350, 5225, and 8725~\AA), in each case fitting the scaled template together with a quadratic polynomial representing the locally smooth TDE continuum. The four amplitude measurements were fitted with a power law, $a_i(\lambda)\propto\lambda^{p_i}$.
The TDE spectrum was then obtained as
\[
F_{\mathrm{TDE},i}(\lambda)=\frac{Q(\lambda)}{a_i(\lambda)}\left[F_i(\lambda)-a_i(\lambda)F_{\mathrm{host}}(\lambda)\right],
\]
so that the throughput correction implied by the host absorption features is applied equally to the TDE and host light. The calibration was parameterized as $Q(\lambda)=Q_0(\lambda/5500\,\text{\AA})^{s}$. 
For each epoch with ZTF $g$- and $r$-band difference-imaging photometry within 3~days, the fluxes at the time of the spectrum were obtained by linear interpolation in flux between the nearest measurements, and subsequently 
$Q_0$ and $s$ were determined such that synthetic photometry of $F_{\mathrm{TDE},i}$ reproduces both measured fluxes. 
For the three March 2026 spectra, which lack contemporaneous photometry, we adopted the median calibration derived from those epochs. The 2026 March 30 spectrum was obtained at an airmass of ${\sim}2.1$, where differential slit losses between the point-like transient and the extended host may not be fully captured by the host-feature correction; its continuum shape and absolute flux scale are therefore less certain than those of the other epochs. The final spectra and their uncertainties were shifted to the host rest frame.

\subsection{From NIRES spectra}
\label{sec:nires_host_subtraction}

\begin{deluxetable*}{lccc}
  \tablecaption{UV--optical--NIR SED fit to TDE~2025aarm \label{tab:nir_basti}}
  \tablehead{\colhead{Quantity} & \colhead{$+0$\,d} & \colhead{$+38$\,d} & \colhead{$+96$\,d}}
  \startdata
  \multicolumn{4}{c}{Shared parameters} \\
  \hline
  Host $t_\star$ (Gyr)            & \multicolumn{3}{c}{$5.94^{+0.08}_{-1.29}$} \\
  Host [M/H]                      & \multicolumn{3}{c}{$+0.34^{+0.03}_{-0.03}$} \\
  $E(B-V)_{\rm host}$             & \multicolumn{3}{c}{$0.025\pm0.004$} \\
  $E(B-V)_{\rm MW}$               & \multicolumn{3}{c}{$0.075\pm0.006$} \\
  \hline
  \multicolumn{4}{c}{Per-epoch parameters} \\
  \hline
  $T$ (kK)                        & $18.8^{+1.4}_{-1.0}$ & $16.7\pm0.9$ & $77^{+112}_{-60}$\tablenotemark{a} \\
  $\log R/{\rm cm}$               & $14.77^{+0.03}_{-0.03}$ & $14.74^{+0.05}_{-0.03}$ & $14.05^{+0.46}_{-0.24}$\tablenotemark{a} \\
  $\log L_{\rm BB}/{\rm erg\,s^{-1}}$ & $43.46^{+0.07}_{-0.05}$ & $43.21\pm0.04$ & $44.5^{+1.1}_{-1.7}$\tablenotemark{a} \\
  Throughput $s$                  & $1.04^{+0.14}_{-0.16}$ & $1.60\pm0.14$ & $0.97\pm0.15$ \\
  $\sigma_{\rm sys}$ (mag)        & $0.16^{+0.06}_{-0.04}$ & $0.16^{+0.13}_{-0.04}$ & $0.19^{+0.13}_{-0.14}$ \\
  TDE fraction, $J$ (1.25\,$\mu$m) & $0.150\pm0.016$ & $0.165^{+0.012}_{-0.013}$ & $0.050^{+0.020}_{-0.009}$ \\
  TDE fraction, 2.2\,$\mu$m        & $0.066\pm0.008$ & $0.076^{+0.007}_{-0.006}$ & $0.182\pm0.008$ \\
  $f_{\rm d}(2.2\,\mu{\rm m})$    & \nodata & \nodata & $7.4^{+2.0}_{-3.0}$ \\
  $T_{\rm d}$ (K)                 & \nodata & \nodata & $560^{+21}_{-19}$ \\
  $\log L_{\rm d}/{\rm erg\,s^{-1}}$ & \nodata & \nodata & $43.03^{+0.12}_{-0.13}$ \\
  \enddata
  \tablecomments{Posterior medians with 68\% credible intervals. TDE fractions are relative to the observed
  NIRES continuum.}
  \tablenotetext{a}{Poorly constrained: only DECam $g$, $i$, $z$ photometry is available at this epoch.}

\end{deluxetable*}

Each NIRES spectrum, in its native flux units, is modeled as
\begin{equation}
  M(\lambda) = P(\lambda)\,\big[\,A_{\rm h}\,S_\lambda(t_\star,[{\rm M/H}]) + s\,F^{\rm TDE}_\lambda\,\big],
  \label{eq:nires_model}
\end{equation}
\begin{equation}
  P(\lambda)=\exp\!\big[c_1L_1(x)+c_2L_2(x)\big].
  \label{eq:nires_calib}
\end{equation}

$S_\lambda$ is an E-MILES single stellar population \citep{Vazdekis_2016_emiles} with  BaSTI isochrones
and a unimodal initial mass function (IMF) of slope 1.3. We interpolate it bilinearly in stellar population age $\log t_\star$ (1--14\,Gyr) and
in metallicity [M/H] ($-2.3$ to $+0.4$). It is shifted to $z=0.01368$ and
broadened in velocity space by a Gaussian of width
$(\sigma_\star^2+\sigma_{\rm inst}^2-\sigma_{\rm tpl}^2)^{1/2}$. Here
$\sigma_{\rm inst}=47$\,km\,s$^{-1}$ is the NIRES resolution ($R\approx2700$), and
$\sigma_{\rm tpl}=60$\,km\,s$^{-1}$ is the resolution of the IRTF-based NIR part of E-MILES.
The stellar velocity dispersion ($\sigma_\star=88$--101\,km\,s$^{-1}$) and a small velocity
offset, which absorbs wavelength-calibration differences between nights, are fixed for each epoch
from preliminary fits of the individual bands. $A_{\rm h}$ is the host flux in the extraction
aperture. It is free at each epoch, because seeing and slit placement change the fraction of the
extended host light that enters the slit.

$P(\lambda)$ is a smooth multiplicative distortion. $L_{1,2}$ are the first two Legendre
polynomials in $\ln\lambda$, rescaled to $[-1,1]$ over observed 0.96--2.42\,$\mu$m, with priors
$c_{1,2}{\sim}\mathcal{N}(0,0.3)$. Because $P$ multiplies host and TDE alike, it absorbs residual
telluric and flux-calibration errors and the broad-band mismatch between the true host continuum
and the template. The TDE fraction of the total observed is therefore set by the line dilution, and by the
intrinsic NIR colors of the stellar template.

$F^{\rm TDE}_\lambda$ is the TDE model spectrum, constrained at each epoch by the contemporaneous
UV--optical photometry. It is fitted simultaneously with the spectrum and described in Section~\ref{sec:sed_analysis}. 
The factor $s$ converts physical flux to NIRES units: it is the fraction of
the point-source light that enters the slit, relative to that of the flux standard. A standard was
observed on each night and the TDE was centered in the slit, so we expect $s\simeq1$, and we adopt
$\log_{10}s{\sim}\mathcal{N}(0,0.3)$. With this prior, the photometry
constrains the amount of non-stellar light, but not its spectral shape across the NIRES band. 
We fit all three epochs simultaneously, with one stellar population ($t_\star$, [M/H]). 
The host
normalization $A_{\rm h}$, the calibration coefficients $c_{1,2}$ and the throughput $s$ are free
at each epoch. With the template common to all epochs, the only way the model can change the
non-stellar fraction from one night to the next is through changes in the depths of the absorption
features. We adopt Gaussian host priors from the SED fit of
\citet{Hammerstein2026}: $[{\rm M/H}]{\sim}\mathcal{N}(-0.09,0.10)$ and
$\log(t_\star/{\rm Gyr}){\sim}\mathcal{N}(0.74,0.10)$.

We fit the pixels in the three observed windows (observed 0.96--1.335, 1.475--1.785 and
1.97--2.42\,$\mu$m), with the following masked: the two prominent TDE emission complexes, rest 1.070--1.112\,$\mu$m (He\,{\sc i}\,$\lambda10830$ and Pa$\gamma$) and 2.070--2.250\,$\mu$m (Br$\gamma$ and He\,{\sc ii}\,$\lambda21891$); twelve narrow intervals where the telluric correction is poor; the noisiest 5\% of pixels in each window. We sample the joint posterior with \texttt{dynesty} \citep{Speagle2020}, using 800 live points.
The host-subtracted spectrum of each epoch is the observed spectrum minus the posterior median of
the host term, $P(\lambda)\,A_{\rm h}\,S_\lambda$, evaluated on the full NIRES wavelength grid
(Figure~\ref{fig:nir_spectra}).

The best-fit host galaxy model is an old, metal-rich population: $t_\star=5.94^{+0.08}_{-1.29}$\,Gyr,
[M/H]$\,=+0.34\pm0.03$. Starlight supplies most of
the NIR continuum in the slit. The TDE contributes $15.0^{+1.6}_{-1.6}\%$ and $6.6\pm0.8\%$ of the continuum at observed $J$ (1.25\,$\mu$m) and $K$ (2.2\,$\mu$m) at $0$\,d, and
$16.5^{+1.2}_{-1.3}\%$ and $7.6^{+0.7}_{-0.6}\%$ at $+38$\,d. At $+96$\,d its share falls to
$5.0^{+2.0}_{-0.9}\%$ at $J$ but rises to $18.2\pm0.8\%$ at $K$, where a red component appears (Section~\ref{sec:sed_analysis}).
These fractions are consistent with the template-free bound obtained by scaling the $+96$\,d
spectrum, which contains the least TDE light at $J$, to the other epochs: for $s=1$, the
non-stellar share at $0$ and $+38$\,d is at most $\approx18\%$ at $J$ and $\approx6\%$ at $K$.

To demonstrate the robustness of the host-galaxy subtraction we use the fact that the host galaxy does not change between epochs, so its starlight looks the same in every
spectrum. Only the TDE light changes. Any featureless light added by the TDE fills in the stellar absorption features and makes them shallower. Comparing the depths of these features between two epochs therefore measures how much more featureless light one epoch has than the other, without needing any stellar population model. We make this comparison in three wavelength windows with strong stellar absorption (observed):
1.50--1.63\,$\mu$m (second-overtone CO, Si\,{\sc i} and Mg\,{\sc i}), 2.29--2.345\,$\mu$m
(CO 2--0 and 3--1) and 2.345--2.41\,$\mu$m (CO 4--2 and 5--3). We also use the full
2.25--2.41\,$\mu$m range. In each window, we describe the spectrum of epoch $i$, $D_i$, using the
spectrum of epoch $j$, $D_j$, as a template:
\begin{equation}
  D_i(\lambda) = a\,(1+m_1x)\,D_j\big(\lambda[1+\delta v/c]\big) + b .
\end{equation}
The factor $a$ allows for a different amount of host light in the slit. The term $m_1x$, where
$x$ is the normalized wavelength across the window, allows for a small calibration tilt. The
velocity $\delta v$ corrects small wavelength offsets between nights. The constant $b$ is the
extra featureless light, so $b/D_i$ is the fraction of featureless light that epoch $i$ has in
excess of epoch $j$. We use the same pixel mask as in the forward model, and weight each pixel by
the noise of both spectra.

The results agree with the forward model. Compared with the
$0$\,d spectrum, the $+38$\,d spectrum has $+2.3\pm1.7\%$ more featureless light in the $K$-band
CO window and $+3.2\pm2.2\%$ more at 1.50--1.63\,$\mu$m; the forward model predicts $+1.6\%$ and
$+1.7\%$. The $+96$\,d spectrum has $+11\pm2\%$ more featureless $K$-band light than the $0$\,d
spectrum and $+9\pm2\%$ more than the $+38$\,d spectrum; the predictions are $+12\%$ and $+11\%$.
The changes in the TDE contribution between epochs are therefore recovered without any stellar
template. The test measures only differences, however: TDE light present in equal proportion at
two epochs cancels out. It therefore confirms the epoch-to-epoch changes in the host subtraction,
but not its absolute level.

\clearpage
\end{appendix}

\end{document}